%% file: main.tex
\documentclass{article}
\input{preamble}
\usepackage[
backend=biber,
style=alphabetic,
sorting=nyt
]{biblatex}
\AtBeginBibliography{\emergencystretch=1.5em\relax}
\bibliography{refs,local_refs}

\title{Slowdowns from Phase Coexistence for Quasi-local Quantum Gibbs Samplers}
\author{Adam Artymowicz\textsuperscript{1,2,}\thanks{\href{mailto:a8z@umd.edu}{\texttt{a8z@umd.edu}}}\qquad
    Michael Ragone\textsuperscript{3,}\thanks{\href{mailto:micragone@berkeley.edu}{\texttt{micragone@berkeley.edu}}}\qquad
    Samuel O. Scalet\textsuperscript{4,}\thanks{\href{mailto:sscalet@ucdavis.edu}{\texttt{sscalet@ucdavis.edu}}}\\[1.5ex]
    \parbox{0.95\textwidth}{\centering\small
        \textsuperscript{1}Joint Center for Quantum Information and Computer Science (QuICS),\\
        NIST/University of Maryland, College Park, MD 20742, USA\\[0.5ex]
        \textsuperscript{2}Joint Quantum Institute,\\
        NIST/University of Maryland, College Park, MD 20742, USA\\[0.5ex]
        \textsuperscript{3}Department of Mathematics, University of California, Berkeley\\[0.5ex]
        \textsuperscript{4}Department of Computer Science, University of California, Davis}}
\date{}
\begin{document}
\maketitle
\begin{abstract}

Dissipative quantum Gibbs sampling is a promising unified approach to the preparation of thermal states.
The runtime of such an algorithm is given by the sampler's mixing time, for which most results thus far have been limited to the single-phase regime.
We build a rigorous framework encompassing various static notions of phase coexistence and connect them to slow mixing of quasi-local dissipative samplers.
First, we analyze the infinite-volume limit of Gibbs states with periodic or open boundary conditions. If this limit is not a pure phase, then one can construct a local order parameter whose spatial average has a variance that remains bounded below for any system size.
This implies a closing of the spectral gap of an associated Lindbladian and a linear lower bound on the mixing time. Furthermore, if the set of extremal states appearing in the decomposition of the infinite-volume state is suitably disconnected, as happens in the case of discrete symmetry breaking, we show that the resulting averaged order parameter reveals a free-energy barrier that results in stretched-exponential mixing times. Finally, under a weaker notion of phase coexistence, we prove a ballistic lower bound on the mixing time that rules out rapid mixing.
We apply these structural results to several examples, including arbitrary bounded quantum perturbations of classical systems via quantum Pirogov-Sinai theory and the Heisenberg XXZ model in multiple regimes, yielding a number of new mixing-time lower bounds.
\end{abstract}
\newpage
\tableofcontents
\section{Introduction}

Thermal state preparation is expected to be an essential subroutine for a variety of quantum computations. 
Recent algorithms take inspiration from nature for their design, preparing thermal states by simulating the heat-bath dynamics of an open quantum system.
Currently, the most prominent family of such algorithms consists of Lindbladian Gibbs samplers: these simulate quasi-local Markovian dynamics that drive arbitrary states to thermal equilibrium and may be interpreted as quantum analogues of Markov chain Monte Carlo algorithms like Glauber or Metropolis-Hastings dynamics \cite{chen2023a,ding2025}.
The efficiency of these Gibbs samplers is characterized by the rate of convergence to equilibrium of the associated dissipative process. Thus, guarantees of efficient state preparation may be granted by bounds on the \textit{mixing time}, a worst-case estimate on the time to get close to the target thermal state in trace norm.

So far, the bulk of the work in the literature has focused on proving upper bounds on the mixing time (fast convergence guarantees). This has now been established for several classes of systems, including high temperature \cite{rouze_efficient_2025,rouze_optimal_2026,bakshi_algorithmic_2026,chen_size_2026,bergamaschi_fast_2026,bertoni_rapid_2026,kastoryano_commuting_2016,capel_commuting_2020,kochanowski_rapid_2025}, 1D systems \cite{bergamaschi2025,kim_rapid_2026,capel_modified_2026,chen_spectral_2026,gao_complete_2026,bardet_rapid_2023,bardet_entropy_2024}, perturbations of noninteracting systems \cite{tong_fast_2025,smid_polynomial_2025,smid2026rapidmixingquantumgibbs,rouze_shlosman_2026,slezak_polynomial_2026}, and systems satisfying quantum generalizations of the classical Dobrushin condition \cite{dobrushin68,bakshi_dobrushin_2026,stengele_css_2026,stengele_abelian_2026}. These examples all land in the \textit{uniqueness regime} -- a class of models which in many cases is amenable to efficient classical simulation~\cite{harrow,mann_efficient_2021,yin_sampling_2023,putterman_thermal_2026,chen_cumulant_2025,fawzi_subpolynomial_2023,scalet_faster_2024,achutha_simulation_2025,zlokapaSYK} and fails to include many interesting systems, notably models with phase transitions at low temperatures like quantum perturbations of the Ising model or anisotropic Heisenberg models in sufficiently high dimension.

On the other hand, lower bounds on the mixing time have also been established in some cases, most notably when macroscopic free-energy barriers appear in the Gibbs ensemble. In this case, bottleneck arguments give exponential mixing-time lower bounds. The paradigmatic example of such an argument is the classical case of Glauber dynamics on the Ising model on the square lattice with zero magnetic field and free boundary conditions. At sufficiently low temperatures, the model exhibits spontaneous $\Z_2$ symmetry breaking, where there are two extremal thermal states in the thermodynamic limit, corresponding to mostly spin up or mostly spin down. The finite-volume Gibbs state (which is unique) corresponds roughly to a mixture of these states~\cite{coquille_finite_2012}. The Lindbladians we consider are (quasi-)local, so going from one extremal state to another requires passing through configurations with near-zero magnetization. A macroscopic free-energy barrier between the spin-up and spin-down states makes these configurations exponentially unlikely, leading to an exponential slowdown in the mixing time~\cite{martinelli_two_1994}. 
It was recently shown that several quasi-local quantum Gibbs samplers likewise suffer from bottlenecks, for instance in the quantum Ising model with small transverse fields and quantum self-correcting codes \cite{gamarnik2024,rakovszky2024}.

However, these methods have not been successfully applied to prove slowdowns for systems with continuous symmetry breaking, which include the Heisenberg XXZ and XY antiferromagnets on the cubic lattice $\Z^3$, where physical arguments suggest polynomial mixing times rather than exponential~\cite{hohenberg_theory_1977,li_dynamics_2025}.
More generally, what has been missing so far is a systematic treatment of how and when symmetry breaking (discrete or continuous) implies a slowdown for a quantum Gibbs sampler. 

In fact, this question does not require the presence of symmetries at all. Instead, the relevant phenomenon is that of phase coexistence -- the presence of several competing phases that minimize the free energy. From this viewpoint, we formulate our main question:
\begin{center}
\emph{When does phase coexistence imply slowdowns of quasi-local Gibbs samplers?}
\end{center}

\paragraph{Overview of Main Results}
To rigorously describe phase coexistence, we use the language of quantum statistical mechanics in infinite volume \cite{bratteli1987a,bratteli2003}. In the absence of translation symmetry breaking,\footnote{We may in fact use this setup to describe some translation symmetry-broken states. As long as the lattice translation group $\mathbb{Z}^D$ is broken down to a subgroup of finite index, we can reduce to the case without translation symmetry breaking by redefining the unit cell. We do this, for example, for the Heisenberg antiferromagnet (\cref{ex:heis xxz antiferro}).} this language allows us to make precise two separate notions of phase coexistence, which we describe now.

In infinite volume, equilibrium states are those that satisfy the KMS condition with respect to a given Hamiltonian (\cref{{eqn:KMS}}). The set of translation-invariant KMS states at a given inverse temperature $\beta$ is a nonempty convex set denoted $\mathcal{G}^{\mathrm{TI}}_\beta$. A state is \textit{extremal} if it cannot be decomposed as a mixture of other states in $\mathcal{G}^{\mathrm{TI}}_\beta$ (this corresponds to the notion of a pure phase in thermodynamics). The set of translation-invariant KMS states is a \textit{simplex}: every point has a unique decomposition into extremal states. 
\begin{enumerate}
    \item Let the infinite-volume Gibbs state be defined as the limit of finite-volume equilibrium (Gibbs) states\footnote{This is in general not unique, but will be unique because of a local indistinguishability condition we will assume.}, with open or periodic boundary conditions. We say that a system exhibits \emph{finite-size phase coexistence} if the infinite-volume Gibbs state is non-extremal in $\mathcal{G}^{\mathrm{TI}}_\beta$. 
    \item Instead, one can simply require the existence of several KMS states at a given inverse temperature $\beta$. In this case, we will simply say the system exhibits \emph{phase coexistence}.
\end{enumerate}
The first notion is stronger, since the existence of a non-extremal state implies that $\mathcal{G}^{TI}_{\beta}$ is not a singleton. Our main results can be summarized as follows:

In the case of phase coexistence, we show using a Lieb--Robinson argument that any locally defined generator exhibits a diameter-law mixing time $\Omega(L)$ --  which we term a \textit{ballistic} lower bound (\cref{thm:ballisticIntro}). We phrase this for the explicit constructions of Gibbs samplers due to \cite{chen2023a,ding2025}.

In the case of finite-size phase coexistence, we construct a local order parameter: a normalized sum of local observables $O_L$ for every system size $L$ that satisfies $\angles{O_L}\to 0$ and ${\lim_L \angles{O_L^2} > 0}$. We~then show that any detailed-balanced generator mixes such an order parameter slowly, and the mixing time grows like the volume $L^D$ (\cref{thm:coexistenceGapIntro}). Finally, if the system satisfies a discrete version of finite-size phase coexistence, then we use concentration bounds to show that the order parameter’s measurement spectrum must assemble into peaks of finite probability mass separated by exponentially small valleys. A bottleneck argument \cite{rakovszky2024} then shows that the mixing time diverges as a stretched exponential in the length $e^{\Omega(L^{D/(D+1)})}$~(\cref{thm:discreteIntro}).

We present two main examples for our work inspired by discrete and continuous symmetry breaking, respectively.
In the discrete case, we consider results \cite{BKU}, which show that ground-state phase diagrams remain stable after introducing a small nonzero temperature and quantum interaction. Interestingly, these interactions may no longer obey any symmetry and hence bring us beyond the framework of discrete symmetry breaking. A concrete (symmetric) Hamiltonian satisfying these conditions is the XXZ Hamiltonian with parameters sufficiently close to the Ising model.
In the continuous case, we consider the XXZ model in the easy-plane regime, i.e., when the X/Y coefficient exceeds the Z coefficient in magnitude.
Our examples follow largely from known results on phase coexistence, with some additional estimates needed to establish local indistinguishability in the discrete case.
Our gap-closing result extends to the isotropic Heisenberg ferromagnet at low temperature by recent AI-generated results.

\begin{figure}
    \centering
    \input{figures/results-summary-flowchart}
    \caption{Overview of our results, depending on the assumptions. Finite-size coexistence means that the Gibbs state in finite volume becomes locally indistinguishable from a nontrivial mixture of extremal thermal states. In the discrete case, the mixture has finitely many components, each with exponential decay of correlations. The continuous case allows infinitely many components. The ballistic bound applies even when the boundary conditions select a single extremal limiting state.}
    \label{fig:results-summary-flowchart}
\end{figure}
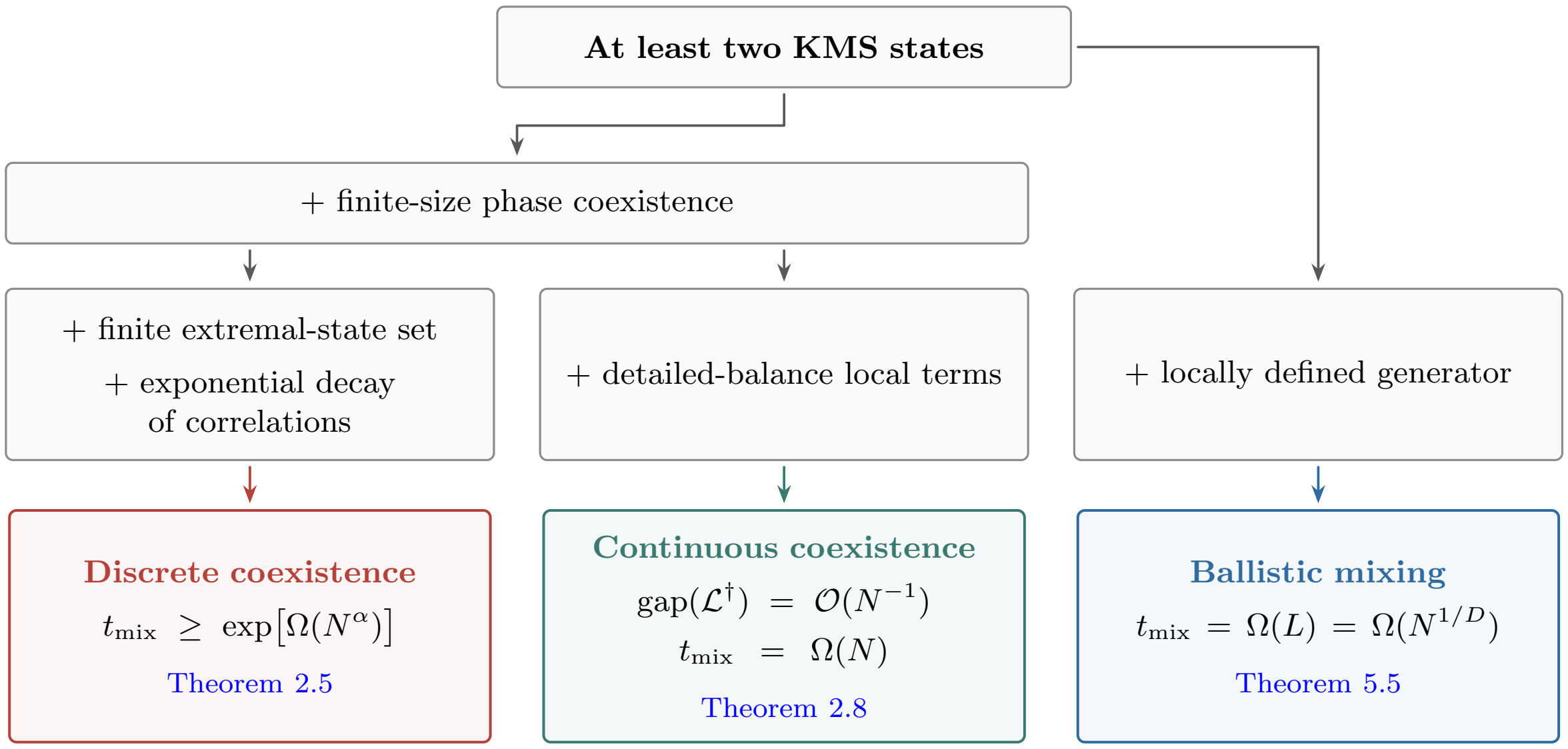

\section{Setup and main results}
\subsection{Preliminaries}
We begin by introducing the setting of quantum spin systems in infinite volume. Fix $D>0$. To each site $v\in \mathbb{Z}^D$ assign a local Hilbert space $\calH_v\cong\C^d$. For a finite subset $\Lambda\subset\Z^D$, we have the Hilbert space $\calH_\Lambda=\otimes_{v\in\Lambda} \calH_v$ and the observable algebra $\calA_\Lambda=B(\calH_\Lambda)$, which is a $C^*$-algebra with the usual Hermitian adjoint and operator norm. On the infinite lattice, we define the local algebra $\calA_\loc=\cup_{L\in\N}\calA_{[-L,L]^D}$ with the natural embedding that identifies $X\in \calA_\Lambda$ with $X\otimes\idty_{\Lambda'\setminus\Lambda}\in\calA_{\Lambda'}$ for $\Lambda\subset\Lambda'$. Its norm-closure with respect to the operator norm is the quasi-local algebra $\cA=\overline{\cA_\loc}$.
We denote the translation automorphism by $\calT_x:\calA\to\calA$, which maps operators from $\calA_{\Lambda}\subset\calA$ to operators in $\calA_{\Lambda+x}\subset\calA$ in the usual way.

A state is a positive linear functional $\omega: \calA\to\C$, normalized such that $\omega(\idty)=1$.
We say a state is translation-invariant if $\omega=\omega\circ\calT_x$ $\forall x\in\Z^D$. 
We say that a state $\omega$ has \emph{$f$-decay of correlations} if $f:\R\to\R$ decays at infinity and there exists a constant $\kappa_{\mathrm{cor}}\ge0$ such that, for all $X,Y\in\calA_{\loc}$ with supports $A=\supp(X)$ and $B=\supp(Y)$,
\begin{align}
    |\Cov_\omega(X,Y)|=|\omega(XY)-\omega(X)\omega(Y)|\le \|X\|\|Y\|e^{\kappa_{\mathrm{cor}}(|A|+|B|)}f(d(A,B)). \label{eqn:corr-decay}
\end{align}
We say that $\omega$ has exponential decay of correlations with rate $\xi>0$ if this holds with $f(x)=e^{-\xi x}$.

\paragraph{Interactions and densities.}
Let $\calP_0$ denote the set of finite subsets of $\mathbb{Z}^D$. The support of an element $X \in \calA$, denoted $\supp(X)$, is defined as the smallest $A \subset \mathbb{Z}^D$ such that $X\in \calA_{A}$.
A \emph{finite-range interaction} is a map $\Psi:\calP_0\to\calA_{\loc}$ such that $\Psi(A)^\dagger=\Psi(A)$ and $\supp(\Psi(A))\subseteq A$ for every $A\in\calP_0$. An interaction $\Psi$ is said to have range $r_\Psi$ and bounded strength $J_\Psi$:
\begin{itemize}
    \item $\Psi(A)=0$ if $\diam(A)>r_\Psi$,
    \item $\sup_{i\in\Lambda}\sum_{A\ni i} \|\Psi(A)\|\le J_\Psi$.
\end{itemize}
All our interactions will be translation-invariant: $\calT_x(\Psi(A))=\Psi(A+x)$ for all $x\in \mathbb{Z}^D$. A finite-range interaction can equivalently be written as a formal sum $\sum_{v\in \mathbb{Z}^D}\Psi_v$ by setting $\Psi_v := \sum_{\Lambda \in \calP_0 \ : \ v\in \Lambda}\frac{1}{|\Lambda|}\Psi(\Lambda)$ (we will tend to use the former notation for Hamiltonians and the latter for order parameters).

We reserve the symbol $\Phi$ for the interaction corresponding to the system's (translation-invariant) Hamiltonian. 
\begin{equation}
    H_\Lambda=\sum_{A\subset\Lambda}\Phi(A).
\end{equation}
This gives open (free) boundary conditions. For periodic boundary conditions on $\Lambda=[L]^D$ with $L>r_\Phi$, we define $H_\Lambda^\textrm{per}$ by summing all nonzero terms $\Phi(A)$ whose lexicographically first site lies in $\Lambda$, identifying sites modulo $L$.

\paragraph{Unitary dynamics.} The time evolution on a finite region $\Lambda$ is given for $t\in \R$ by
\begin{equation} \label{def:finite volume time evolution}
    \tau^\Lambda_t(X)=e^{itH_{\Lambda}}Xe^{-itH_{\Lambda}}, \hspace{5mm} X\in \cA_\Lambda.
\end{equation}
In infinite volume, Hamiltonian dynamics can be defined by the limit along increasing hypercubes $\Lambda=[-L,L]^D$~\cite{bratteli1987a}
\begin{equation}
    \tau_t(X)=\lim_{L\to\infty} e^{itH_\Lambda}Xe^{-itH_\Lambda}. \label{eqn:inf-vol-time-evolution}
\end{equation}
This yields a strongly continuous one-parameter group of $*$-automorphisms $\tau_t:\calA\to\calA$.

\paragraph{Thermal states.}
For a finite $\Lambda\subset \Z^D$, we define the thermal equilibrium (i.e., Gibbs) state on $\Lambda$ at inverse temperature $\beta \geq 0$ as
\begin{equation}
    \rho_\Lambda=\frac{\exp(-\beta H_\Lambda)}{Z_\beta}=\frac{\exp(-\beta H_\Lambda)}{\Tr[\exp(-\beta H_\Lambda)]}.
\end{equation}
We write $\rho_\Lambda(X) := \Tr(\rho_\Lambda X)$ for $X\in \cA_\Lambda$ (we will use $\sigma$ for a generic density matrix).
In finite volume, the function $z\mapsto\tau^\Lambda_z(X)=e^{izH_\Lambda}Xe^{-izH_\Lambda}$ is well defined and analytic for all $z\in\C$.
The finite-volume Gibbs state satisfies $\rho_\Lambda(XY)=\rho_\Lambda(Y\tau_{i\beta}^\Lambda(X))$.

In infinite volume, the evolution of a general observable need not admit such an analytic continuation.
It is proven in~\cite{bratteli1987a}, however, that the quasi-local algebra $\cA$ has a dense subalgebra $\cA_\tau$ of \emph{entire analytic elements}. For each $X\in\cA_\tau$, the map $z\mapsto\tau_z(X)$ is analytic on all of $\C$.

With this, we can introduce a central object of this work. A state $\omega$ on $\cA$ or $\cA_\Lambda$ is called a \emph{KMS state} (informally referred to as a thermal state) if it satisfies
\begin{equation}
    \omega(X Y)=\omega(Y\tau_{i\beta}(X))\qquad\forall X,Y\in\cA_\tau. \label{eqn:KMS}
\end{equation}
We denote the set of KMS states for a given interaction and temperature by $\calG_\beta$.
In the case of a finite system $\Lambda$, the KMS state is unique and is given by the density matrix $\rho_\Lambda$.

At this point, we recall some well-known facts about the structure of KMS states that are a main motivation for the assumptions in our work (see \cite{bratteli2003}):
\begin{enumerate}[label=\roman*)]
    \item For a given translation-invariant, finite-range interaction, $\calG_\beta \neq\emptyset$. This may be shown by observing that weak-$\ast$ limit points of finite-volume Gibbs states are KMS states and applying the Banach-Alaoglu theorem.
    \item The set of KMS states is a simplex.
    \item Extremal KMS states $\omega$ satisfy the clustering condition $\omega(X\calT_x(Y))-\omega(X)\omega(\calT_x(Y))\to0$ as $|x|\to\infty$ for fixed local observables $X,Y$.
    \item In one dimension, for every $\beta$, the KMS state is unique \cite{araki1975}.
    \item In all dimensions, for a given interaction, there exists a critical inverse temperature $\beta_c$ such that $\forall\beta\leq\beta_c$, the KMS state is unique.
\end{enumerate}

The last two points describe two common regimes in which mixing-time upper bounds are known \cite{rouze_optimal_2026,chen_spectral_2026} and in which uniqueness of the KMS state precludes the phase coexistence required by our slowdown results.

\paragraph{The Lindbladians}
We define a Lindbladian $\cL:\calA_\Lambda\to\calA_\Lambda$ in the Schr\"odinger picture as the generator of a semigroup $e^{t\calL}$ of completely positive, trace-preserving maps and write $\calL^\dagger$ for its Heisenberg-picture dual, $\Tr[X\calL[\sigma]]=\Tr[\calL^\dagger[X]\sigma]$, which satisfies $\calL^\dagger(\idty)=0$.
For a map $T:\cA_{\Lambda}\to\cA_{\Lambda}$, its completely bounded norm is $\|T\|_{\mathrm{cb}}=\sup_{n\ge1}\|T\otimes\mathrm{id}_{M_n}\|_{\infty\to\infty}$.
We consider Lindbladians with the following two properties.

\begin{definition}\label{def:quasiLocal}
    We say that $\calL$ is a quasi-local Lindbladian if it can be decomposed as
    \begin{equation}
    \calL(\cdot)=\sum_{u\in\Lambda}\calL_u(\cdot),\qquad\calL_u(\cdot)=\sum_{r>0}\calL_{u,r}(\cdot),
    \end{equation}
    where each $\calL_u$ is itself a Lindbladian, and each $\calL_{u,r}$ is supported on $B_r(u)$ and satisfies $\|\calL_{u,r}^\dagger\|_{\mathrm{cb}}\le J_\calL\exp(-\xi_\calL r)$ with constants $J_\calL,\xi_\calL>0$ independent of the system size.
    For every $u$ and $R\ge1$, the sum $\sum_{r=1}^R\calL_{u,r}$ must be a Lindbladian.
\end{definition}

\begin{definition}
    A state $\sigma_*$ is \emph{stationary} for a Lindbladian $\calL$ if
    \begin{equation}
        \calL[\sigma_*]=0.
    \end{equation}
    On a finite system $\Lambda$, we call $\calL$ a \emph{Gibbs sampler} if the Gibbs state $\rho_\Lambda$ is its unique stationary state.
\end{definition}
In Section~\ref{sec:noRapidMixing}, we compare finite-volume Gibbs samplers with infinite-volume generators that leave every KMS state stationary.

The quantity of interest is the time the dynamics needs to bring an arbitrary initial state close to the stationary state in trace norm.
\begin{definition}\label{def:mixingTime}
    Let $\calL$ be a Lindbladian with a unique stationary state $\sigma_*$. For $\eps>0$, the \emph{$\eps$-mixing time} is
    \begin{equation}
        t_{\mathrm{mix},\eps}=\inf\left\{t\ge0:\left\|e^{t\calL}[\sigma]-\sigma_*\right\|_1\le\eps\text{ for all states }\sigma\right\}.
    \end{equation}
\end{definition}

A common way of ensuring that a given state is stationary is to impose one of the following detailed-balance conditions.
\begin{definition}
    For $\alpha\in[0,1]$, we say a Lindbladian $\calL$ satisfies $\alpha$-detailed balance with respect to $\sigma_*>0$ if its dual $\calL^\dagger$ is self-adjoint with respect to the inner product
    \begin{equation}
        \langle X,Y\rangle_\alpha=\Tr[X^\dagger\sigma_*^\alpha Y\sigma_*^{1-\alpha}].
    \end{equation}
    The inner product (and, correspondingly, detailed balance) is called GNS in the case $\alpha=0$ and KMS in the case $\alpha=1/2$.
\end{definition}
Detailed balance implies stationarity. Indeed, for every $X$ we have
\begin{equation}
\Tr[X^\dagger\cL[\sigma_*]]=\Tr[(\calL^\dagger[X])^\dagger\sigma_*]=\langle\calL^\dagger[X],\idty \rangle_\alpha=\langle X,\calL^\dagger[\idty]\rangle_\alpha=0.
\end{equation}
The penultimate equality uses detailed balance. Since the equation holds for arbitrary $X$, $\calL[\sigma_*]=0$ follows.
When $\calL$ is $\alpha$-detailed balanced, the spectrum is necessarily real and nonpositive.
If $\sigma_*$ is the unique stationary state, the spectral gap is the distance from zero to the nearest nonzero eigenvalue and admits the following variational expression:
\begin{equation}\label{eq:variational char gap}
    \gap(\calL^\dagger)=\inf_{X\in\calB(\calH)\setminus\C\idty}
    \frac{-\langle X,\calL^\dagger[X]\rangle_\alpha}{\Var^{(\alpha)}(X)},
\end{equation}
where the $\alpha$-variance in the Gibbs state $\rho_\Lambda$ is defined by
\begin{equation}\label{eq:nonStandardVar}
    \begin{aligned}
    \Var_{\rho_\Lambda}^{(\alpha)}(X)&:=\langle X,X\rangle_\alpha-|\Tr[\rho_\Lambda X]|^2.
    \end{aligned}
\end{equation}
We omit the state subscript when it is clear from context and write $\Var(X):=\Var^{(0)}(X)$.

Small spectral gaps lead to long mixing times. By an elementary argument\footnote{Let $\gamma=\gap(\calL^\dagger)$ and choose $X$ with $\|X\| = 1$ and $\calL^\dagger[X] = -\gamma X$. WLOG, we can take $X$ to be Hermitian. Let $\sigma = |\psi\rangle\langle \psi|$, where $|\langle\psi|X|\psi\rangle| = \|X\|$. Then $\Tr(X\sigma_*)= 0$ because $\Tr(X\sigma_*) = \Tr(Xe^{t\calL}[\sigma_*]) = \Tr(e^{t\calL^\dagger}[X]\sigma_*) = e^{-\gamma t}\Tr(X\sigma_*)$ for all $t$. So $\|e^{t\calL}[\sigma] - \sigma_*\|_1 \ge |\Tr(X (e^{t\calL}[\sigma] - \sigma_*))|/\|X\| = e^{-\gamma t}$, which proves \cref{eqn:gap-mixingtime-bound}.} one shows that
\begin{equation}
    t_{\mathrm{mix}}(\eps)\geq \frac{1}{\gap(\calL^\dagger)} \log\paran{\frac{1}{\eps}}. \label{eqn:gap-mixingtime-bound}
\end{equation}

At this point, we omit construction details for Lindbladian families fulfilling the above, but it should be noted that they exist.
\cite{chen2023a} and later \cite{ding2025} constructed quasi-local families of Gibbs samplers, which satisfy KMS detailed balance. In these works, the focus lies on efficient implementations via block-encodings, but locality results follow relatively straightforwardly.
Depending on certain choices of filter function, the locality comes with exponential decay or sometimes slightly weaker stretched-exponential decay.
Within Sections~\ref{sec:orderPara} and~\ref{sec:MixFromOrder}, which treat the Lindbladian rather abstractly, we will assume exponential decay, but generalizations should be straightforward, albeit with somewhat weaker bounds on the mixing times.
In Section~\ref{sec:noRapidMixing}, we will extend the aforementioned constructions to infinite systems and discuss choices of filters and resulting slowdowns in detail.

\subsection{Outline of results}
In this subsection, we give an overview of our results and our proofs. We start by explaining our notion of order parameters, which is a core ingredient in our first two theorems.
In both of these, we assume that the finite-size states converge to a nontrivial mixture of KMS states, which yields statements about the distribution of our order parameter.

\paragraph{Constructing Order Parameters}
We give a rather minimal definition of our order parameters that ensures certain properties of their distributions in the Gibbs state.
The construction starts only from the set of KMS states $\calG_\beta$ at hand.
Our construction requires no symmetry of the Hamiltonian. The order parameters commonly used to detect spontaneous symmetry breaking can be seen as special cases.
In~\cref{subsec:ex from BKU} we introduce examples of Hamiltonians that do not require symmetry, which motivates our generalized definition. However, we are quick to point out that many of the primary examples are still given by models with symmetry breaking (see~\cref{sec:SSB}).

We start from two distinct translation-invariant KMS states that contribute to our mixture and begin by picking any observable that distinguishes the two, $\omega_1(O)\ne\omega_2(O)$.
Since the set of local observables forms a dense set in $\calA$, we can always choose $O$ strictly local.
Our constructions are then based on averaged translations of $O$,
\begin{equation}
    \overline M=\frac{1}{|S|}\sum_{v\in S}\calT_v(O).
\end{equation}
We will discuss several choices of the set of translations $S$ below.

We first consider the distribution of this observable in an extremal translation-invariant KMS state $\omega_i$:
\begin{itemize}
    \item Its expectation is equal to $\omega_i(O)$.
    \item We expect it to concentrate around its expectation due to clustering.
\end{itemize}
While the first holds immediately and exactly, quantitative concentration bounds require some more refined assumptions on the form of clustering.
The support of a product of translates of $O$ can grow with the number of copies. The concentration bound therefore depends both on how the correlation prefactor grows with support size and on how fast correlations decay with distance.

In the \emph{discrete case} of finitely many extremal KMS states $\omega_i$, we therefore introduce the assumption of exponential decay of correlations.\footnote{We allow an at most exponential prefactor in the support size of the observable.} Our analysis becomes simpler and the concentration sharper by introducing a \emph{sparsification}:
The set of translations $S$ is chosen to be a sublattice with a periodicity $\ell_1$. Scaling this parameter relative to the decay length of correlations, we can approximate the statistics of $\overline M$ by those of a sum of i.i.d. observables, and sharp concentration bounds become a consequence of Hoeffding bounds.
In a nontrivial mixture $\sum_i p_i\omega_i$ of KMS states, the distribution of $\overline M$ concentrates around the distinct values of $\omega_i(O)$. When the spacing $\ell_1$ is chosen appropriately, we will show that the peaks become separated by quasi-exponentially suppressed valleys.

In the \emph{continuous case}, on the other hand, we aim for weaker statements on the order parameter.
In particular, independently of the rate of clustering in the extremal states, establishing barrier regions in general is a hopeless endeavour.
For a continuum of KMS states, the expectation values $\omega_i(O)$ of a distinguishing observable $O$ may cover a contiguous interval.
Here, the relevant property of the order parameter is its \emph{variance}, which we lower bound by a constant without making use of any clustering properties:
\begin{equation}
    \Var(\overline{M})=\Omega(1),
\end{equation}
see \cref{lem:orderParameterCv2}.

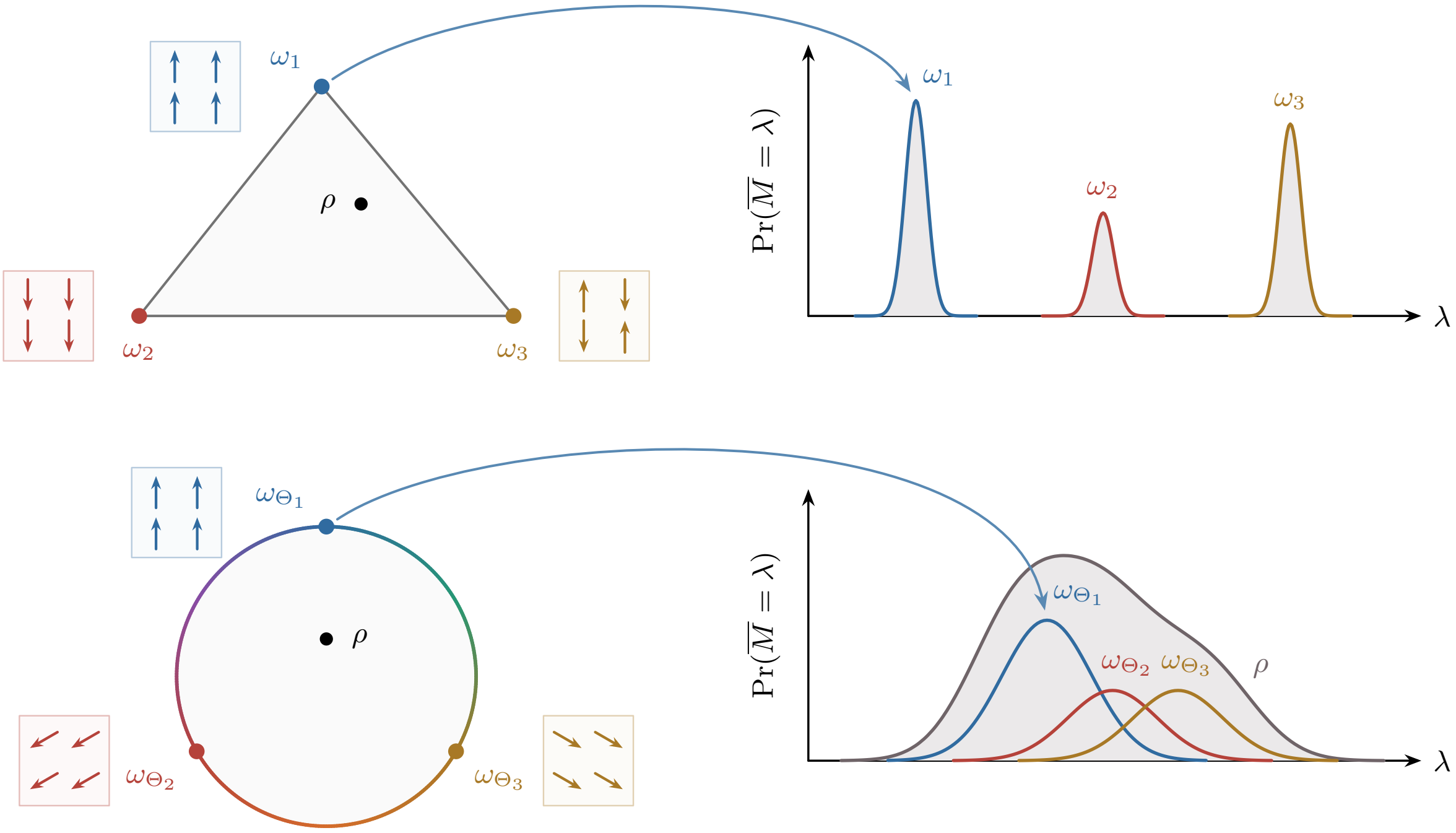
\begin{figure}
    \centering
    \input{figures/order-parameter-states}
    \caption{We assume a Gibbs state that is locally indistinguishable from a nontrivial mixture of finitely (top) or infinitely many (bottom) extremal KMS states.
    Top: The measurement spectrum of the order parameter contains finitely many peaks, each of which becomes narrow in the thermodynamic limit. Bottom: the Gibbs state is a weighted average over contributions from a continuum of extremal states, so the distribution of the order parameter (shaded) need not be peaked.}
    \label{fig:order-parameter-states}
\end{figure}

\paragraph{Stretched exponential slowdowns: the discrete case}
Having established the concentrated peaks in the distribution of the order parameter, we next establish the corresponding lower bound on the mixing time.
The approach is a so-called bottleneck theorem. See \cite{Levin2017} for a classical version of the argument.
For our setup, the approach mirrors a strategy put forward in \cite{rakovszky2024} and \cite{gamarnik2024}.
Choose an interval $B=[a,b]$ strictly between two adjacent peaks of the order parameter and let $A=(-\infty,a)$ and $C=(b,\infty)$. Writing $P_A$ for the spectral projection of $\overline M$ onto $A$, we take $\sigma_0=P_A\rho_\Lambda P_A/\Tr[\rho_\Lambda P_A]$ as our initial state.
Two properties make this state almost stationary.
\begin{itemize}
    \item The Gibbs state assigns very little weight to $B$. Together with stationarity of $\rho_\Lambda$, this bounds the contribution of terms involving $P_B$ to $\calL[\sigma_0]$.
    \item Quasi-locality of $\calL$ suppresses direct transitions from $A$ to $C$.
\end{itemize}
Together these bounds give
\begin{equation}
    \calL[\sigma_0]\approx 0.
\end{equation}

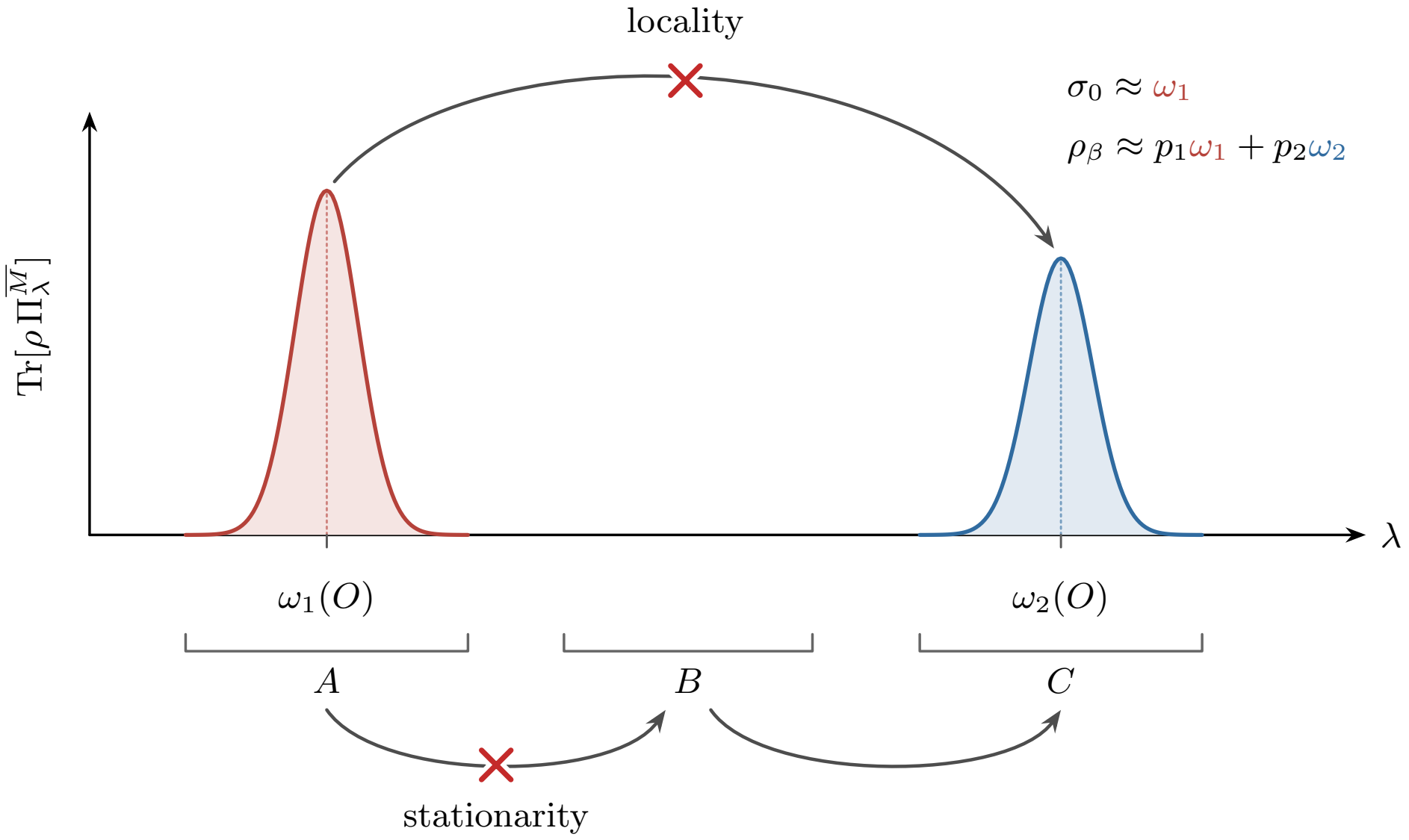
\begin{figure}
    \centering
    \input{figures/locality-stationarity}
    \caption{We construct an initial state that corresponds to a restriction of the true stationary state to a region $A$. It is distinct from the stationary state, which has significant weight in $C$. The constructed state is almost stationary because quasi-locality suppresses direct flow of probability mass from $A$ to $C$ and stationarity limits the weight of the time-evolved state in $B$.}
    \label{fig:locality-stationarity}
\end{figure}

If, in addition, the stationary state $\rho_\Lambda$ has nonvanishing weight outside of $AB$, $\sigma_0$ is far from $\rho_\Lambda$, and we obtain a lower bound on the mixing time.
We illustrate this principle in \cref{fig:locality-stationarity} and present the formal statement in \cref{lem:bottleneck}.

The quasi-locality argument mentioned above is based on the structure of $\overline M$. In particular, a local generator can only change the value of the order parameter by $1/|S|$ times the number of observables in its support.
This actually helps us optimize our proof: The sparsification of our order parameter came at a loss of copies and thereby weaker tail bounds, but it also means that fewer translates of the observable lie within a constant-sized support term.

We summarize the construction of order parameter conditions and the bottleneck proof route in our main theorem for the discrete case:

\begin{theorem}\label{thm:discreteIntro}
Let $\Phi$ be a translation-invariant finite-range interaction. Let
$\Lambda=[L]^D$ with either open or periodic boundary conditions, and assume
\begin{itemize}
    \item \emph{Local indistinguishability:} There exists a KMS state $\omega$ such that for every $\ell\in\N$, every $A\subseteq[\ell,L-\ell]^D$ and every $X\in\mathcal A_A$,
    \begin{equation}
    \left|\Tr[\rho_\Lambda X]-\omega(X)\right|\le C_{\mathrm{LI}}\|X\|e^{\kappa_{\mathrm{LI}}|A|}e^{-\xi_{\mathrm{LI}}\ell},
    \end{equation}
    for some constants $C_{\mathrm{LI}},\xi_{\mathrm{LI}}>0$ and $\kappa_{\mathrm{LI}}\ge0$ independent of $L$, $\ell$, $A$ and $X$.
    \item \emph{Discrete finite-size phase coexistence:} There exist $N\ge2$ distinct translation-invariant infinite-volume KMS states $\omega_1,\ldots,\omega_N$ for $\Phi$ satisfying exponential decay of correlations (\cref{eqn:corr-decay}) such that
    \begin{align}
        \omega = \sum_{i=1}^Np_i\omega_i
    \end{align}
    for some positive numbers $p_i$.
\end{itemize}
Then, for any family of uniformly quasi-local Gibbs samplers $\calL_\Lambda$ for $\rho_\Lambda$, i.e., $\calL_\Lambda[\rho_\Lambda]=0$, and $\eps$ smaller than some constant, the mixing time is superpolynomial in the system size,
\begin{equation}
    t_{\mathrm{mix},\eps}\ge\exp\left(\Omega\left(L^{\frac D{D+1}}\right)\right).
\end{equation}
\end{theorem}
\begin{remark}
     In our setting of quasi-local generators, the best mixing-time lower bound possible is $e^{\Omega(L)}$. Indeed, the generator\footnote{This Lindbladian is unlikely to have an efficient implementation as it is defined via the Gibbs state itself.}
\begin{equation}
    \calL_\Lambda[\sigma]=e^{-L}\bigl(\Tr[\sigma]\rho_\Lambda-\sigma\bigr)
\end{equation}
satisfies our quasi-locality assumption due to the scaling of the prefactor and mixes in time exponential in $L$. Note that this is specific to our setting of quasi-local Lindbladians. For instance, any strictly local Gibbs sampler for the Ising model in the symmetry-broken regime has a bottleneck that scales with the cost of large loops, resulting in a mixing-time lower bound $e^{\Omega(L^{D-1})}$ in contrast with the $e^{O(L)}$ example above.
\end{remark}

\begin{remark}
The standard framework that supplies examples is spontaneous symmetry breaking of a discrete symmetry. There the set of extremal KMS states is one-to-one with the symmetry group.
While it can be hard to provably rule out the existence of further KMS states, it is not essential for the theorem: As long as the local indistinguishability relates to a finite sum of KMS states, the theorem holds even in the presence of further KMS states that do not contribute.
\end{remark}

\paragraph{The closing of the gap: The continuous case}\label{sec:continuous}
We now drop the assumption of finitely many extremal KMS states, the standard example being a spontaneously broken continuous symmetry.
As explained above in the discussion of order parameters, we cannot hope for suppressed spectral projections of the order parameter anymore, but we do have access to its (standard) variance.
In fact, a discrete set of extremal KMS states remains a valid example, which can be relevant if the decay of correlations in the extremal states can not be proven.
Let us assume $\calL_u^\dagger$ satisfies $\alpha$-detailed balance for each site. This is standard for the constructions for noncommutative Hamiltonians such as CKG or DLL with $\alpha=1/2$ and for the Davies generator at any $\alpha$.
Our proof strategy consists of estimating the gap of the Lindbladian using the variational characterization in~\cref{eq:variational char gap}, closely analogous to a proof of slow mixing for strictly local classical Glauber dynamics in \cite{Alicki1985}.
Aiming at upper bounds on the gap (which correspond to lower bounds on the mixing time), choose $X=\overline M$ for the gap witness and obtain the scaling of the numerator and denominator separately.

For the numerator $-\langle X,\calL^\dagger[X]\rangle_\alpha$, we follow the argument in \cite{Alicki1985}. Each local term of $\calL^\dagger$ annihilates the identity and hence any operator supported outside that term's support.
Expanding $\overline M$ and $\calL$ into local terms and using detailed balance for each $\calL_u$, we obtain exponentially small contributions when either observable is far from the generator term.
Due to the two normalization constants of $\overline M$, this results in an $\mathcal O(1/|\Lambda|)$ scaling of the numerator (see \cref{lem:locally-bounded}).

For the denominator, the scaling of its standard variance has been discussed as the main property of the order parameter above.
However, except for the case of GNS detailed balance ($\alpha=0$), we need to relate this to the nonstandard variance in \cref{eq:nonStandardVar}.
While an upper bound is readily available for any observable, the lower bound we need may not hold for an arbitrary observable.
However, in \cref{prop:alpha-variance-bound}, we show the relation
\begin{equation}
    C \Var(\overline M)^{1+\gamma}\le\Var^{(\alpha)}(\overline M)\le\Var(\overline M),
\end{equation}
where $C$ and $\gamma$ are bounded in terms of the locality parameters of $M$ and the interaction. Thus, for a local (normalized) $\overline{M}$, we can conclude
\begin{equation}
    \Var(\overline{M})=\Omega(1)\qquad\Rightarrow\qquad \Var^{(\alpha)}(\overline M)=\Omega(1).
\end{equation}
Combining this with the discussion of the variance of the order parameter in the presence of continuous finite-size phase coexistence, we conclude:

\begin{theorem}\label{thm:coexistenceGapIntro}
    Let $\Phi$ be a translation-invariant finite-range interaction. Let $\Lambda=[L]^D$ with either open or closed periodic boundary conditions. Suppose
\begin{itemize}
    \item \emph{Local indistinguishability:} There exists a KMS state $\omega$ such that for every $A\subseteq[\ell,L-\ell]^D$ and every $X\in\mathcal A_A$,
    \begin{equation}
    \left|\Tr[\rho_\Lambda X]-\omega(X)\right|\le C_{\mathrm{LI}}\|X\|e^{\kappa_{\mathrm{LI}}|A|}f_{\mathrm{LI}}(\ell),
    \end{equation}
    for a nonincreasing function $f_{\mathrm{LI}}$ with $f_{\mathrm{LI}}(\ell)\to0$ as $\ell\to\infty$.
    \item \emph{Finite-size phase coexistence:} There exist translation-invariant KMS states $\omega_1\neq \omega_2$ such that $\omega = p\omega_1 + (1-p)\omega_2$ for some $0< p < 1$.

    \end{itemize}
    Then we have the following upper bound on the gap of any family of quasi-local Lindbladians $\calL_\Lambda=\sum_{u\in\Lambda}\calL_u$ with unique stationary state and each $\calL_u$ satisfying $\alpha$-detailed balance with respect to $\rho_\Lambda$:
\begin{equation}\label{coreq:gap of lindbladian for continuous KMS manifold}
    \gap(\calL_\Lambda^\dagger)=\calO(|\Lambda|^{-1}),
\end{equation}
and the mixing time scales as
\begin{equation}
    t_{\mathrm{mix},\eps}(\calL_\Lambda)\ge \frac{\log(1/\eps)}{\gap(\calL_\Lambda^\dagger)}
    =\Omega\!\left(|\Lambda|\log(1/\eps)\right).
\end{equation}
\end{theorem}

\paragraph{Ballistic mixing for multiple KMS states}
Finally, we present a result that relaxes the coexistence assumption of the preceding arguments, i.e., the result holds even if the finite-volume Gibbs states converge to an extremal KMS state. In this case, all properties of the order parameter construction may fail; for instance, the order parameter can collapse to a single expectation value with vanishing variance.

While the preceding arguments rely on the distribution of an observable in the Gibbs state, our strategy here is to compare the time evolution of two distinct initial states. To this end, we rely on Lieb--Robinson bounds and the structure of common KMS detailed-balance Lindbladian constructions.
We extend these standard constructions to the thermodynamic limit and replicate the detailed-balance proofs in this setup, which yields stationarity of \emph{any} KMS state.

More concretely, letting $\tau_t^\Lambda$ denote the finite-volume time dynamics (cf.~\cref{def:finite volume time evolution}), the jump operators of the Lindbladian are of the form \cite{ding2025}
\begin{equation}
    L_a^\Lambda=\int f(t)\tau^\Lambda_t(A_a)\,dt
\end{equation}
for a 1-local jump proposal $A_a$ at site $u$.
We have made the dependence on the system size explicit.
In addition, a coherent term $G_a^\Lambda$ is necessary to ensure KMS detailed balance, but we omit it from this introductory discussion. A closely analogous discussion holds for this term.
We write $L_a$ for the infinite-system version of $L_a^\Lambda$, where we replace $\tau^\Lambda$ by $\tau$.
The function $f$ needs to obey a certain symmetry condition to ensure KMS detailed balance, which is assumed but not relevant for the locality.
In order to ensure an efficient implementation, the standard route is to introduce a decay condition on $f$ (or a smoothness assumption on its Fourier transform).
This is the assumption we make too, and it comes with further consequences:
\begin{itemize}
    \item For jump proposals $A_a$ far from the boundary, the definition of jumps becomes almost independent of the finite-system choice (see \cref{lem:finiteJumpApproximation}),
    \begin{equation}
        \|L_a-L_a^\Lambda\|=\exp(-\Omega(d(u,\Lambda^c))).
    \end{equation}
    \item $L_a$ is quasi-local. This is an immediate consequence of the previous point. This implies Lieb--Robinson bounds for the dissipative evolution.
\end{itemize}
We can now go ahead and define a Lindbladian for each $A_a$ on the infinite system.
We also repeat the proof of detailed balance of the resulting Lindbladian employing only the KMS condition directly.
In particular, that proves that the Lindbladian $\calL_a$ defined in terms of $L_a$ and $G_a$ using $\tau$ obeys detailed balance and thereby stationarity for \emph{any} KMS state (see \cref{prop:infiniteSingleDB}):
\begin{equation}
    \omega\circ\calL_a^\dagger =0\qquad\forall \omega\in\calG_\beta.
\end{equation}

Our proof of ballistic mixing then goes in two steps by comparing the time evolution of two initial states defined as the restrictions of different KMS states $\omega_1$ and $\omega_2$ to $\calA_\Lambda$.
Let us denote by $\calL_{\Lambda_1}^{\Lambda_2}$ a Lindbladian which uses a set of jump proposals $A_a$ supported in $\Lambda_1$ and defines each term using the time evolution $\tau^{\Lambda_2}$. Then
\begin{itemize}
    \item For a given $t\propto L$, the generators of the finite-size dynamics on $\Lambda=[-L,L]^D$ outside the Lieb--Robinson light cone for $\calL$ can be neglected by the dissipative Lieb--Robinson bound:
    \begin{equation}
    e^{t(\calL_\Lambda^\Lambda)^\dagger}(O)\approx e^{t(\calL_{\Lambda_1}^\Lambda)^\dagger}(O)
    \end{equation}
    with $\Lambda_1$ a neighbourhood of the light cone.
    \item If this light cone is separated from the boundary, each of these generators is approximated by the infinite-system version:
    \begin{equation}
        e^{t(\calL_{\Lambda_1}^\Lambda)^\dagger}(O)\approx e^{t(\calL_{\Lambda_1}^{\Z^D})^\dagger}(O).
    \end{equation}
\end{itemize}
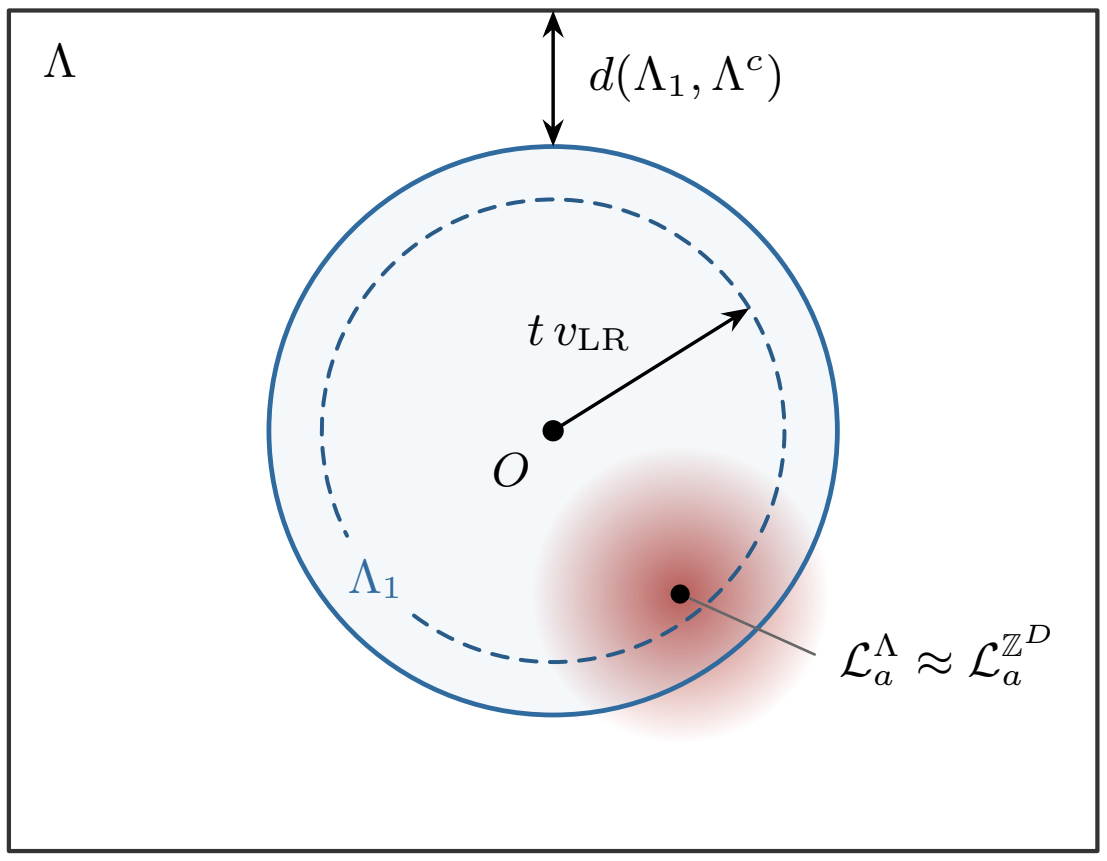
\begin{figure}
    \centering
    \input{figures/ballistic-mixing}
    \caption{The evolution of the observable $O$ can be well approximated by a truncated Lindbladian restricted to the dissipative Lieb--Robinson light cone $\Lambda_1$.
    Within $\Lambda_1$, each generator approximates its infinite-system version well by the decay of $f$ and a coherent Lieb--Robinson bound.}
    \label{fig:ballistic-mixing}
\end{figure}
Since our choices of initial states are both invariant under this infinite-system dynamics, we conclude that the time-evolved expectations are close to the initial values $\omega_1(O)$ and $\omega_2(O)$, and the system has not mixed to precision $|\omega_1(O)-\omega_2(O)|/3$.
We prove:
\begin{theorem}[Informal version of \cref{thm:linearMixingKMS}]\label{thm:ballisticIntro}
    Let $\Phi$ be a translation-invariant finite-range interaction on $\Z^D$ admitting at least two distinct $\beta$-KMS states at some $\beta>0$.
    For $\Lambda=[-L,L]^D$, let $\calL_\Lambda^\Lambda$ be the Gibbs sampler specified in \cref{sec:noRapidMixing}, with a unique stationary state $\rho_\Lambda$.
    There is an $\eps\in(0,1)$, independent of $L$, such that, for all sufficiently large $L$,
        \begin{equation}
            t_{\mathrm{mix},\eps}(\calL_\Lambda^\Lambda)\ge C L.
        \end{equation}
\end{theorem}
The full version of the theorem contains this linear or a quasi-linear lower bound in $L$, depending on the precise assumptions on the filter function $f$.

\subsection{Examples/applications}\label{sec:examples}

\subsubsection{Spontaneous Symmetry Breaking} \label{sec:SSB}
A wide class of models exhibiting phase coexistence arises through the mechanism of spontaneous symmetry breaking.
Physically, symmetry breaking occurs when an interaction has a symmetry, but at sufficiently low temperatures it becomes free-energetically favorable to violate this symmetry (``choosing a preferred direction''). This leads to the existence of thermal states which are shuffled around by the symmetry group. 
It is useful to separate symmetries into two main classes: discrete symmetries, which here correspond to finite groups, and continuous symmetries, which correspond to compact Lie groups. 
When considering the impact of symmetry breaking on static properties of models, the physics differs dramatically between these two cases, and indeed these differences propagate to the behavior of Gibbs samplers.
We will begin by providing the general formalism, pointing the reader to~\cite{simon_statistical_1993} for further details.

Let $G$ be a finite or compact Lie group. We wish to consider local, translation-invariant symmetries. So, we ask for $G$ to be a subgroup of the unitary operators on the local Hilbert space $\C^d$, and we let the symmetry act on local observables by the adjoint action $\Delta_g, g\in G$:
\begin{equation}
    \Delta_g(X
    ) := \paran{\bigotimes_{v\in \Lambda} g} X  \paran{\bigotimes_{v\in \Lambda} g^\dagger}, \qquad \text{where } X\in \calA_{\Lambda}. 
\end{equation} This extends to a strongly continuous representation from $G$ into the $\ast$-automorphisms of the quasi-local algebra, $\Delta: G\to \mathrm{Aut}(\calA)$. We say that $G$ is a \emph{symmetry} of the dynamics $\tau_t$ if $\tau_t \circ \Delta_g = \Delta_g \circ \tau_t$ for all $t\in \R$ and $g\in G$.
In practice, symmetries are often identified at the level of the interaction and then lift to symmetries of the dynamics.
It is not too hard to see that if $G$ is a symmetry, then, for any fixed $\beta$, the set of KMS states $\calG_\beta$ is invariant under the symmetry, i.e.,
\begin{equation}
    \calG_{\beta} = \{\omega \circ \Delta_g: \omega \in \calG_\beta, g\in G\}. 
\end{equation} We say the symmetry $G$ is \emph{unbroken} if each KMS state $\omega$ is invariant under $G$, i.e., $\omega \circ \Delta_g = \omega$ for all $g\in G$, and we say the symmetry is \emph{broken} if there exists an $\omega \in \calG_\beta$ for which $\omega \neq \omega \circ \Delta_g$ for some $g\in G$.\footnote{Note that for an observable $O$ to detect symmetry breaking, it must not be invariant under the symmetry, since one would have $\omega(O) = \omega(\Delta_g(O)) = (\omega\circ\Delta_g)(O)$ for all $g\in G$.
It is often useful to redefine $O$ by subtracting off the invariant part to obtain $O':= O - \int_G \Delta_g(O) \, dg$, where $dg$ is the normalized Haar measure on $G$. This $O'$ is now contained entirely in a representation of $G$ with no trivial components.}

\begin{example}[Heisenberg XXZ model, ferromagnetic region] 
    The spin-1/2 Heisenberg XXZ model is a nearest-neighbor interaction whose Hamiltonian on the hypercube $\Lambda = [L]^D$ takes the form
\begin{equation} \label{def:xxz}
    H_{\Lambda} = - J \sum_{\substack{i,j\in [L]^D \\ \abs{i-j}=1}} \delta(X_i X_j + Y_i Y_j) + Z_i Z_j, \qquad J>0, \quad -1<\delta<1,
\end{equation} where $X,Y,$ and $Z$ are the usual $2\times 2$ Pauli matrices. Ferromagnetism means the positivity of $J$.
There is a discrete $\Z_2$ symmetry given by spin flip:\footnote{There is also a $U(1)$ symmetry corresponding to $Z$-axis rotations (cf.~\cref{def:Ztot}). However, for the ferromagnet, this continuous symmetry is known to be unbroken for $\delta$ near 0, e.g., via~\cite{BKU}, and expected to be unbroken for all $-1<\delta<1$.} letting $X_{\mathrm{flip}} = \prod_{i\in [L]^D} X_i$, it is easy to see that $ X_{\mathrm{flip}} H_{\Lambda} X_{\mathrm{flip}} = H_{\Lambda}$.
When the lattice dimension $D\geq 2$, this symmetry is spontaneously broken for every anisotropy $\delta\in (-1,1)$: there is a critical inverse temperature $\beta_{\mathrm{crit}}$ such that for all $\beta>\beta_{\mathrm{crit}}$, there exist two KMS states $\omega_+\neq \omega_-$ which are exchanged by this $\Z_2$ symmetry~\cite[Theorem 6.2.48]{bratteli2003}.
\end{example}

Note that when $\delta=0$, this is precisely the Ising model.
It is thus fruitful to think of this model as a quantum perturbation of the Ising model.
As a special case of the next suite of examples (\cref{cor:quant perturbations of classical}), one finds that for a quasi-local Gibbs sampler $\calL$ corresponding to the XXZ model for sufficiently small anisotropy $|\delta|$, the mixing time scales as a stretched exponential in system size of the hypercube $\Lambda = [L]^D$, i.e., $
    t_{\textrm{mix},\eps}(\calL_\Lambda)=\exp\!\left(\Omega\!\left(L^{\frac{D}{D+1}}\right)\right)$.

\subsubsection{Quantum perturbations of classical phase diagrams} \label{subsec:ex from BKU}
We now discuss our main example of states described as the coexistence of a discrete, finite set of extremal KMS states.
The guiding examples remain the classical Ising model in two or more dimensions and its generalizations as treated by Pirogov-Sinai theory.
This theory starts from a parameterized Hamiltonian, which, for each parameter value, has one or several ground states.
As the parameter is varied, a first-order phase transition can happen, and at the transition point, several ground states coexist.
The central result of Pirogov-Sinai theory is to show that these ground states can be continued to low-temperature phases for sufficiently small temperatures.
The coexistence points of KMS states are then a continuous deformation of the corresponding classical ground-state coexistence.

In \cite{BKU} and the concurrent work \cite{datta1996}, these results are extended to quantum models. Here, the phase diagram of a classical model persists at sufficiently low positive temperatures and under sufficiently weak quantum interactions. 
Again, the resulting phase diagram is a perturbation of the classical phase diagram with phase coexistence guaranteed at certain parameter values due to continuity arguments.
In particular, periodic boundary conditions lead to an equal distribution over all stable phases.
For a concrete example, the 2D ferromagnetic Heisenberg XXZ model (\cref{def:xxz}) is a symmetric perturbation of the 2D Ising model for small $\delta$.
This is the setting that matches our result, and to that end, we describe the technical setup of \cite{BKU} in the following.
The conditions of Theorem~\ref{thm:discreteIntro}
are met almost verbatim by the results in the paper. However, due to a restriction to connected observables, we need a technical extension thereof, which we present in Appendix~\ref{app:BKU}.

We consider a translation-invariant classical (diagonal in the computational basis) Hamiltonian $H^{(0)}$ given by a finite-range potential $\Phi^{(0)}(\mu)$ that depends on a parameter $\mu\in\calU\subset\R^\nu$, where $\calU$ is an open set of parameters.
For a periodic configuration $g:\Z^D\to[d]$, define its energy per site by
\begin{equation}
    e(g;\mu)=\lim_{\Lambda\to\Z^D}\frac{1}{|\Lambda|}\sum_{x\in\Lambda}\Phi_x(g),
\end{equation}
where $\Phi_x(g)$ is the real-valued local energy determined by $g$ on $U(x)=B_{R_0}(x)$. By periodicity, the limit equals the average local energy over one period cell.
At fixed $\mu$, a periodic ground state minimizes $e(g;\mu)$ among all periodic configurations. Following \cite{BKU}, we assume that all classical ground states throughout $\calU$ belong to a finite set of periodic reference configurations $g^1,\ldots,g^r$.
By enlarging the unit cell to a common period cell of the reference configurations, we may assume that all $g^m$ are translation-invariant. We consider finite volumes compatible with this choice of unit cell.
Writing $e_m(\mu)=e(g^m;\mu)$, we say that $g^m$ is stable at $\mu$ if
\begin{equation}
    e_m(\mu)=e_0(\mu)=\min_n e_n(\mu).
\end{equation}
We further assume that the functions $e_m(\mu)$ are $C^1$ and that the derivative matrix $\bigl(\partial (e_m-e_r)/\partial\mu_i\bigr)_{m,i}$ has rank $r-1$ with uniform lower bounds on submatrices across $\calU$. Further, a point $\mu_0\in\calU$ with full coexistence is assumed, i.e., $e_m(\mu_0)=e_0(\mu_0)$ for all $m$.
In addition, we need a so-called Peierls condition, which states that for any configuration $s$ that coincides with none of the $g^m$ on $U(x)$, $\Phi_x(s)\ge e_0+\gamma_0$, where $\gamma_0$ is assumed to be uniform across $\mu$.
We also need uniformly bounded derivatives of $\Phi_x(s)$ with respect to $\mu_i$ for all $i$ and all configurations.

For $D\ge2$, consider the perturbed Hamiltonian $H_\Lambda=H^{(0)}_\Lambda+\lambda V_\Lambda$ with real coupling $\lambda$, where $V_\Lambda=\sum_{A\subset\Lambda}V_A$ is a translation-invariant, self-adjoint finite-range interaction of bounded strength, independent of $\mu$.

For each $q\in[r]$, let $\omega_{q,\Lambda}$ be the finite-volume state with boundary condition $g^q$ constructed in \cite{BKU}.
By \cite[Theorem 2.1]{BKU}, there are thresholds $\beta_0>0$ and $\lambda_0>0$, with $\lambda_0$ depending on the perturbation norm as in \cite[Eq.~(2.23)]{BKU}, such that, for $\beta\ge\beta_0$ and $|\lambda|\le\lambda_0$, there are continuously differentiable free-energy functions $f_q(\mu)$.
We call $q$ stable at $\mu$ if $a_q(\mu):=f_q(\mu)-\min_m f_m(\mu)=0$. For each stable $q$, the thermodynamic limit $\omega_q$ of $\omega_{q,\Lambda}$ exists.
By translation covariance of the phase construction, $\omega_q$ inherits the translation invariance of $g^q$ on the enlarged lattice.
The set of parameters $\mu$ for which $a_q(\mu)=0\;\forall q$ is a nonempty $\nu-(r-1)$-dimensional submanifold, which we call the full phase coexistence set.

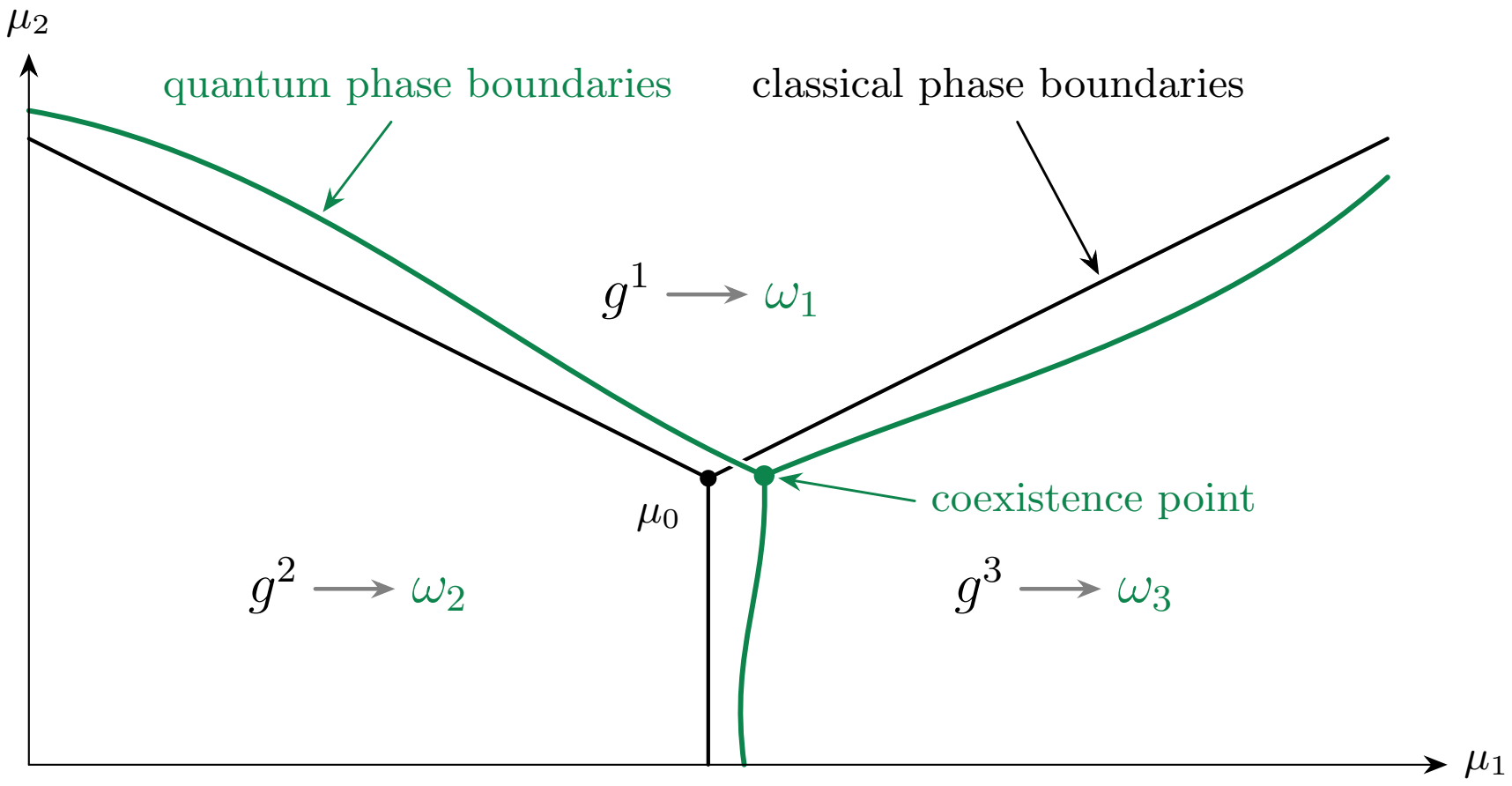
\begin{figure}
    \centering
    \input{figures/bku-phase-diagram}
    \caption{An illustration of the results of \cite{BKU}. We start from a family of classical Hamiltonians whose ground-state phase diagram is easily understood, including the parameters at which coexistence occurs. At low temperatures for small quantum perturbations, the quantum phase diagram is qualitatively similar to the classical one, and the crossing point between phases with corresponding phase coexistence is guaranteed.}
    \label{fig:bku-phase-diagram}
\end{figure}

Let us describe the picture that this result illustrates (and that we illustrate in \cref{fig:bku-phase-diagram}).
We start from a classical phase diagram, i.e., an assignment from each value in the parameter space $\calU$ to one or several ground states.
Far within the uniqueness regimes, the KMS state at a small finite temperature of the quantumly perturbed interaction is a perturbation of the classical ground states.
The free-energy function for each unique phase has a continuous continuation beyond the region where the configuration is a ground state. This differentiable structure guarantees crossing points of the free-energy density, which become KMS phase coexistence points.

We have the decay of correlations in the stable phases (extremal states):
\begin{theorem} \label{thm:bku exp decay corr}
    For a given $\mu$, let $q$ be stable. Then there exist constants $C,\kappa_{\mathrm{cor}},\xi>0$ such that, for all local observables $X,Y$ with supports $A=\supp(X)$ and $B=\supp(Y)$,
    \begin{equation}
    |\omega_q(X Y)-\omega_q(X)\omega_q(Y)|\le C\|X\|\|Y\| e^{\kappa_{\mathrm{cor}}(|A|+|B|)}e^{-\xi d(A,B)}.
    \end{equation}
\end{theorem}

We reprove this theorem in Proposition \ref{prop:claim} as \cite{BKU} excludes observables with disconnected support. 
Furthermore, the $\omega_q$ are distinct by \cite[Theorem 2.1 iv)]{BKU}.
Finally, we relate these states to the finite-size scaling of a Gibbs state with periodic boundary conditions.
Let $H_\Lambda^\textrm{per}$ be the periodic boundary condition Hamiltonian with the same potential as above for $\Lambda=[1,L]^D$.
Then, by \cite[Theorem 2.2]{BKU}, we have the following theorem, which establishes a \emph{nontrivial mixture} for periodic boundary conditions.
\begin{theorem} \label{thm:bku local indistinguish} There exists $\mu\in\calU$ in the full phase coexistence set such that, for the corresponding periodic Gibbs state $\rho_\Lambda=\exp(-\beta H_\Lambda^\textrm{per}(\mu))/Z^\Lambda$, the following bound holds with positive constants $C_{\mathrm{LI}}$, $\kappa_{\mathrm{LI}}$ and $\xi_{\mathrm{LI}}$ independent of $\Lambda$:
    \begin{equation}
        \left|\Tr[\rho_\Lambda X]-\frac1r\sum_{q=1}^r\omega_q(X)\right|\le C_{\mathrm{LI}}\|X\|e^{\kappa_{\mathrm{LI}}|A|}e^{-\xi_{\mathrm{LI}}d(\Lambda^c,A)}.
    \end{equation}
    Here $A=\supp(X)\subset\Lambda$, and the distance to $\Lambda^c$ is measured without periodic boundary conditions.
\end{theorem}
Here, the proof is verbatim the one in \cite{BKU}, but using the modified approach from Proposition~\ref{prop:claim}.
The role of the periodic boundary conditions is to ensure equal weights.
In general, a fixed boundary condition can collapse the limit into a single extremal state.
In the case where the ground-state degeneracy is due to a broken discrete symmetry group, finite-volume Gibbs states with open (symmetric) boundary conditions also converge to the equal mixture. However, the exact form of the local indistinguishability with exponential rate would require a separate proof.

We now apply our main theorem to the above conditions, which immediately yields:
\begin{corollary} \label{cor:quant perturbations of classical}
    In the above setup for a classical phase diagram with several ground states for sufficiently large $\beta$ and sufficiently small $\lambda$ at the phase coexistence point $\mu\in\calU$ described above, we have the following.
    For some $\eps>0$, the mixing time of any family of quasi-local Gibbs samplers $\calL_\Lambda$ scales as
    \begin{equation}
        t_{\textrm{mix},\eps}(\calL_\Lambda)=\exp\!\left(\Omega\!\left(L^{\frac{D}{D+1}}\right)\right)\,.
    \end{equation}
\end{corollary}

\subsubsection{Continuous symmetry breaking}
Up until this point, the finiteness of the collection of extremal KMS states played a key role.
We now turn to an example of a model in which a continuous symmetry is broken, giving rise to an infinite family of extremal KMS states.\footnote{An excellent modern account of antiferromagnetism in Heisenberg models (and its rich history) may be found in~\cite{tasaki2020physics}, although we mention that the definition of spontaneous symmetry breaking therein differs slightly from ours.}

\begin{example}[Heisenberg XXZ model, antiferromagnetic region] \label{ex:heis xxz antiferro}
Let $L$ be even. The antiferromagnetic spin-1/2 Heisenberg XXZ model is given on the hypercube $\Lambda = [L]^D$ by 
\begin{equation} 
    H_{\Lambda} = - J \sum_{\substack{i,j\in [L]^D \\ \abs{i-j}=1}} X_i X_j + Y_i Y_j + \gamma Z_i Z_j, \qquad J<0, \quad 0\leq \gamma \leq 1.
\end{equation} The endpoint $\gamma=0$ corresponds to the XY model, and the endpoint $\gamma=1$ corresponds to the isotropic antiferromagnet.
The pattern of symmetry breaking in this case is distinct from that of the ferromagnet, and one does not observe breaking of the spin-flip symmetry.
Observe that $H_{\Lambda}$ has a $U(1)$ symmetry, corresponding to rotations around the $Z$-axis, whose infinitesimal generator is
\begin{equation} \label{def:Ztot}
    Z_{\mathrm{tot}} = \sum_{i\in [L]^D} Z_i.
\end{equation}
When the lattice dimension $D\leq 2$, the Mermin-Wagner theorem~\cite{simon_statistical_1993} implies that this continuous symmetry is unbroken. 
When $D\geq 3$, this $U(1)$ symmetry is broken at low temperatures~\cite{kennedy_existence_1988, dyson_phase_1978}.\footnote{Note that for the isotropic case, the relevant symmetry group is the larger $SU(2)$.}
\end{example}

Symmetry breaking in this model is detected by the staggered (or \textit{N\'eel}) magnetization order parameter\footnote{The choice of order parameter varies in the literature, but ultimately what matters is that $\overline{M}$ is not invariant under $U(1)$.}
\begin{equation}
    \overline{M} := \frac{1}{L^D} \sum_{i\in [L]^D}(-1)^{\|i\|_1} X_i.
\end{equation}
The order parameter $\overline{M}$ indeed transforms nontrivially under the $U(1)$ symmetry, which may be seen by observing at the Lie algebra level that $[Z_{\mathrm{tot}}, \overline{M}]\neq 0$. 
Long-range order is exhibited by showing that, for $D\geq 3$ and at sufficiently low temperatures, the variance for the finite-volume Gibbs state (with periodic boundary conditions) scales as \cite[Theorem 3.2]{bjornberg_reflection_2022}\footnote{To match our convention to \cite{bjornberg_reflection_2022}, rotate the spins on the odd sublattice by $\pi$ about the $Z$-axis and set $(S^{(1)},S^{(2)},S^{(3)})=(Y,Z,X)/2$. This gives the normalized couplings $(J^{(1)},J^{(2)},J^{(3)})=(1,-\gamma,1)$ and maps $\overline{M}$ to $2L^{-D}\sum_{i\in\Lambda}S_i^{(3)}$.}
\begin{equation}
    \Var_{\rho_{\Lambda}}(\overline{M}) = \Tr (\rho_{\Lambda}\overline{M}^2 ) - \Tr(\rho_{\Lambda} \overline{M})^2 = \Omega(1) . 
\end{equation}
In this case, since we have already been provided with an order parameter, we need not check the conditions of~\cref{thm:coexistenceGapIntro} and may instead directly apply~\cref{prop:varianceGap} to obtain the spectral gap estimate
\begin{equation}
    \gap(\calL_\Lambda^\dagger) \leq \calO(L^{-D}).
\end{equation}

\begin{remark}
    The isotropic Heisenberg ferromagnet was recently shown to exhibit $SU(2)$ symmetry breaking at low temperatures in dimensions $D\geq 3$~\cite{openAI_ferromagnet}.
    For even periodic cubes in $D=3$ at sufficiently low temperatures,~\cite[Theorem~1.1, Eq.~(1.5)]{openAI_spherical_magnetization}\footnote{These spontaneous magnetization results, which confirm a famous conjecture in the mathematical physics community (see, e.g.,~\cite{simon_phase_2025}), were AI-generated and are not undergoing peer review. \cite{openAI_ferromagnet} is Lean-certified. \cite{openAI_spherical_magnetization} is not.} gives $\Var_{\rho_\Lambda}(\overline{M})=\Omega(1)$ for $O=Z$. Thus, the same spectral gap estimate follows from~\cref{prop:varianceGap}.
\end{remark}

\subsection{Related Works}

The concurrent works~\cite{gamarnik2024,rakovszky2024} serve as significant inspiration for this work.
Indeed, beyond the introduction of quantum notions of bottlenecks, they also demonstrate exponentially slow mixing at low temperatures for the 2D transverse-field Ising model with small transverse field, classical models which are known to exhibit slow mixing, and a class of good quantum code Hamiltonians which build upon the seminal work on the 4D toric code~\cite{alicki_thermal_2010}.
These works lifted the physical picture of free-energy landscapes from classical prior work \cite{thomas_bound_1989,borgs_tight_2012,Levin2017} to the quantum setting, but deal in terms of explicit examples, while we provide a more general theory of this type of slowdown from the viewpoint of phase coexistence.
While \cite{Alicki1985} showed a closing of the gap in classical models, we are not aware of a quantum generalization of this result.
\cite{Wilming_2017} studied the effect of certain order parameters, but instead of gaps, their quantitative mixing-time lower bounds are based on a Lieb--Robinson argument distinct from ours (and are not applied to KMS detailed-balance generators as \cite{Wilming_2017} predates these constructions). An analogous classical idea has been proposed in \cite{dyer_mixing_2004}.

While results on phase coexistence in lattice systems are  scarce, \cite{basso, raikovich} established the closing of the gap in the all-to-all Heisenberg model for critical and low temperatures.
While the all-to-all (mean-field) model is incompatible with our lattice setup, the slowdown is equally caused by a continuous symmetry breaking. In the phase coexistence regime, they show that $\gap(\calL_{\Lambda})=\Theta(|\Lambda|^{-1})$; this result is tight, and so it may inspire the conjecture that \cref{thm:coexistenceGapIntro} cannot be improved.
Another mean-field result is \cite{huang2026slowmixinggibbssampling}, which establishes exponentially slow mixing in a weak quantum perturbation of the Curie-Weiss model. The proof incorporates a similar bottleneck strategy to \cite{gamarnik2024}.

In a different vein of work, there are several results ensuring fast or rapid mixing for a variety of Lindblad-based Gibbs samplers as listed in the introduction.
Necessarily, such results appear in regimes where phase transitions are known to be absent. 
Uniqueness of KMS states, however, need not imply fast mixing: physically, there may be macroscopic free-energy barriers between states which are local (but not global) minimizers of the free energy. A standard example is the 2D Ising model at criticality~\cite[Theorem 4.1]{lubetzky_critical_2012}. Another insightful case is the Davies generator for the mean-field interchange model, a generalization of the Heisenberg model for local dimension $d\geq 3$. In a range of temperatures near a first-order phase transition where the thermodynamic limiting thermal state is known to be unique, the Gibbs sampler has a spectral gap vanishing exponentially in system size~\cite{escobar}.

\section{Constructions of order parameters}\label{sec:orderPara}

In this section, we construct an explicit order parameter for systems exhibiting finite-size phase coexistence under suitable local indistinguishability assumptions. We prove two versions of this result. The first, in \cref{sec:orderPara-discrete}, assumes discrete finite-size phase coexistence, where the limiting Gibbs state decomposes into finitely many extremal states with exponential decay of correlations. In this setting, the order parameter we construct has an exponentially peaked measurement spectrum, which will be used to prove a stretched-exponential lower bound on the mixing time in \cref{sec:MixFromOrder-discrete}. In \cref{sec:orderPara-cts}, we prove the continuous version, which does not require the limiting Gibbs state to decompose into finitely many extremal states. The resulting order parameter exhibits a nonvanishing variance, which we use in \cref{sec:MixFromOrder-cts} to prove polynomially slow mixing.

\subsection{Discrete finite-size phase coexistence}\label{sec:orderPara-discrete}
As outlined in the introduction, our order parameter is based on a local observable $O$, which distinguishes two KMS states, and constructed as an average of translations thereof, formally for any $\ell_M,\ell_1,\ell_2\in \N$
\begin{equation}\label{eq:OrderParaDiscrete}
    \overline{M}=\frac{1}{\ell_M^D}\sum_{v\in[{\ell_M}]^D}\calT_{\ell_1v+\ell_2\vec 1}(O),
\end{equation}
where $\vec 1\in\Z^D$ is the vector with all components equal to $1$.
We place this order parameter on the lattice $\Lambda=[L]^D$ with $L\geq\ell_1\ell_M+2\ell_2$.
Hence, $\ell_1$ describes the sparsification, i.e., the distance of the translates of $O$, while $\ell_2$ describes the distance from the boundary, all up to the constant $\diam(O)$. $\ell_M^D$ gives the number of copies. We assume throughout that $\ell_1>\diam(O)$ and that all translated supports fit in $\Lambda$.

\begin{figure}
    \centering
    \input{figures/sparsified-order-parameter}
    \caption{Sparsified order parameter on a finite system.}
    \label{fig:sparsified-order-parameter}
\end{figure}
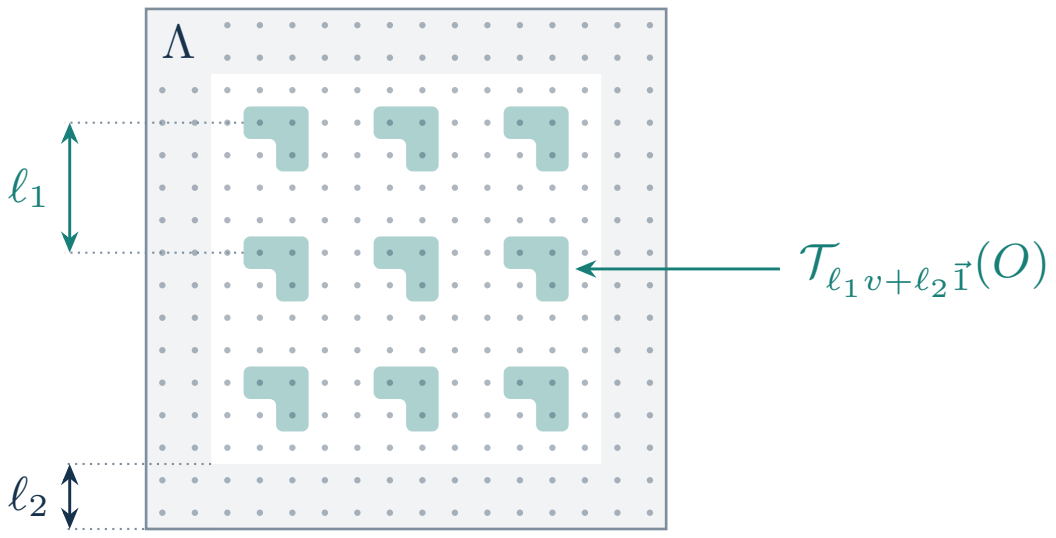

We begin with a lemma that states that, in a state with exponential clustering of correlations, the measurement statistics of a sparse spatial average of a local operator are clustered around the mean.
Since we are working with a translation-invariant state on the infinite system, we can drop $\ell_2$ for the moment.
\begin{lemma}\label{lem:concentration}
    Let $\omega$ be a translation-invariant state that satisfies exponential decay of correlations with rate $\xi$. Then, for every self-adjoint $O\in\calA_{\loc}$, the order parameter from \cref{eq:OrderParaDiscrete} obeys the concentration inequality
   
\begin{equation}
     \omega\left(\Pi^{\overline{M}}_I\right)\ge 1- \exp\left(-\Omega\left({\ell_M^D}\right)\right)-{\ell_M^D}\exp\!\bigl(\kappa_{\mathrm{cor}}(1+\ell_M^D)|\supp(O)|-\Omega(\ell_1)\bigr),
\end{equation}
where $I=[\omega(O)-\eps,\omega(O)+\eps]$ and $\Pi^{\overline{M}}_I$ is the spectral projection of $\overline{M}$ onto the interval $I$. The constants involved in the $\Omega$ notation depend on $\eps,\xi$, and $O$.

\end{lemma}
\begin{proof}
    The proof first relates the measurement statistics of the order parameter to those of a sum of classical i.i.d. variables.
    Since $\ell_1>\diam(O)$, the translates $\calT_{\ell_1 v}(O)$ have disjoint supports and hence mutually commute.
    Hence, the spectral projections of $\overline{M}$ become sums of  products of the spectral projections of $O$.
    \begin{equation}
        O=\sum_{i=1}^{d_O} \lambda_i \Pi^O_{\lambda_i},
    \end{equation}
    where $\lambda_i$, $1\le i\le d_O$, are the eigenvalues of $O$.

Let $v_1,\ldots,v_{{\ell_M^D}}$ be an enumeration of $[{\ell_M}]^D$. We use the decay of correlations to approximate the characteristic function of $\overline{M}$ by the one that results from independent samples of $O$. For all $s\in\R$,
\begin{align}
    &\left|\omega\left(e^{is\overline{M}}\right)-\prod_{v\in[{\ell_M}]^D}\omega(\exp(is
    \calT_{\ell_1 v}(O)/{\ell_M^D}))\right|\\
    &\quad\le\sum_{j=1}^{{\ell_M^D}}\left|\omega\left(\exp\left(is\sum_{k=1}^{j}\calT_{\ell_1v_k}(O)/{\ell_M^D}\right)\right)\prod_{k=j+1}^{{\ell_M^D}}\omega(\exp(is
    \calT_{\ell_1 v_k}(O)/{\ell_M^D}))\right.\\
    &\left.\qquad-\omega\left(\exp\left(is\sum_{k=1}^{j-1}\calT_{\ell_1v_k}(O)/{\ell_M^D}\right)\right)\prod_{k=j}^{{\ell_M^D}}\omega(\exp(is
    \calT_{\ell_1 v_k}(O)/{\ell_M^D}))\right|\\
    &\le\sum_{j=1}^{{\ell_M^D}}\left|\omega\left(\exp\left(is\sum_{k=1}^{j}\calT_{\ell_1v_k}(O)/{\ell_M^D}\right)\right)-\omega\left(\exp\left(is\sum_{k=1}^{j-1}\calT_{\ell_1v_k}(O)/{\ell_M^D}\right)\right)\omega(\exp(is
    \calT_{\ell_1 v_j}(O)/{\ell_M^D}))\right|\\
    &\le\sum_{j=1}^{{\ell_M^D}}\exp\!\bigl(\kappa_{\mathrm{cor}}j|\supp(O)|-\xi(\ell_1-\diam(O))\bigr)=:\delta,\label{eq:decorrLast}
\end{align}
where we used a telescoping sum and the decay of correlations between the $j$-th translate and the product of the preceding $j-1$ translates, whose supports have distance at least $\ell_1-\diam(O)$. By monotonicity of the exponential, $\delta\le {\ell_M^D}\exp\!\bigl(\kappa_{\mathrm{cor}}(1+\ell_M^D)|\supp(O)|-\xi(\ell_1-\diam(O))\bigr)$.
The right-hand side 
\begin{equation}
\prod_{v\in[{\ell_M}]^D}\omega(\exp(is\calT_{\ell_1 v}(O)/{\ell_M^D}))= \mathbb E\left[e^{is \overline{X}}\right]
    \end{equation}
    is identical with the characteristic function of a sum of classical i.i.d. variables $\overline{X}=\frac1{{\ell_M^D}}\sum_{i=1}^{{\ell_M^D}} X_i$, and each $X_i$ is an independent random variable taking values in $\spec(O)$ with law
    \begin{equation}
        P(X_i=\lambda_j)=\omega\left(\Pi^O_{\lambda_j}\right),
    \end{equation}
    i.e., a classical version of $O$ in $\omega$. 
    Now we define an interval $I' = [\omega(O)-\eps/2,\omega(O)+ \eps/2]$ and let $\chi_{I}, \chi_{I'}$ denote indicator functions on their respective intervals. By a standard argument using convolution with a mollifier, one may construct a smooth cutoff function $g:\R\to\R$ such that $\chi_{I'}\le g\le \chi_{I}$ and the $L^1$ norm of its Fourier transform satisfies $\|\hat{g}\|_{L^1}\leq C\eps^{-1}$, i.e., it is upper bounded by a constant independent of $\delta$.
    We denote the Fourier transforms by
    \begin{align}
        \hat\mu_{\overline{M}}(s)&=\omega\left(e^{is\overline{M}}\right),\\
        \hat\mu_{\overline{X}}(s)&=\mathbb E\left[e^{is\overline{X}}\right],\\
        \hat g(s) &=\frac1{2\pi}\int_\R e^{-isx} g(x)\,dx
    \end{align}
    and use the Fourier inversion formula for $g,\hat g\in L^1$.
    \begin{equation}\label{eq:concentrationFromChar}
        \begin{aligned}
        \omega\!\left(\Pi^{\overline{M}}_I\right)
        &\ge \omega(g(\overline{M}))=\int_\R \hat g(s)\hat \mu_{\overline{M}}(s)\,ds\\
        &\ge\int_\R \hat g(s)\hat\mu_{\overline{X}}(s)\,ds-\delta\|\hat g\|_{L^1}\\
        &\ge P(\overline{X}\in I')-\delta\|\hat g\|_{L^1}.
        \end{aligned}
    \end{equation}
    Finally, we apply the Hoeffding bound to the i.i.d. variables $X_i$ to estimate the probability of large deviations.
    \begin{equation}\label{eq:hoeffding}
    P(\overline{X}\not\in I')=P\left(|\overline{X}-\omega(O)|>\eps/2\right)\le 2\exp\left(-\frac{{\ell_M^D}\eps^2}{16\|O\|^2}\right).
    \end{equation}
    The lemma follows by plugging Eqs.~\eqref{eq:hoeffding} and~\eqref{eq:decorrLast} into~\eqref{eq:concentrationFromChar}.

\end{proof}

While the previous Lemma concerns a single extremal KMS state, we now relate this result to the finite-size Gibbs state.
The assumptions of local indistinguishability to a nontrivial mixture formally establish the free-energy landscape depicted in the top of \cref{fig:order-parameter-states}.

\begin{lemma}\label{lem:orderParameterD}
    Let $\Phi$ be a translation-invariant finite-range interaction and let $\Lambda=[L]^D$ with either open or periodic boundary conditions. Assume
\begin{itemize}
    \item \emph{Local indistinguishability:} There exists a KMS state $\omega$ such that for every $\ell\in\N$, every $A\subseteq[\ell,L-\ell]^D$ and every $X\in\mathcal A_A$,
    \begin{equation}
    \left|\Tr[\rho_\Lambda X]-\omega(X)\right|\le C_{\mathrm{LI}}\|X\|e^{\kappa_{\mathrm{LI}}|A|}e^{-\xi_{\mathrm{LI}}\ell},
    \end{equation}
    for some constants $C_{\mathrm{LI}},\xi_{\mathrm{LI}}>0$ and $\kappa_{\mathrm{LI}}\ge0$ independent of $L$, $\ell$, $A$ and $X$.
    \item \emph{Discrete finite-size phase coexistence:} There exist $N\ge2$ distinct translation-invariant KMS states $\omega_1,...,\omega_N$ satisfying exponential decay of correlations (\cref{eqn:corr-decay}) such that
    \begin{align}
        \omega = \sum_{i=1}^Np_i\omega_i
    \end{align} for some positive numbers $p_1,...,p_N$.
    
    \end{itemize}
Then, for all $\ell_1,\ell_2\in\N$ with $\ell_1$ sufficiently large and ${\ell_M=\left\lfloor\frac{L-2\ell_2}{\ell_1}\right\rfloor}$, there exist disjoint intervals $A, B, C$ such that the spectral projections of $\overline{M}$ of the form \cref{eq:OrderParaDiscrete} satisfy
\begin{align}
    \Tr\!\left[\rho_\Lambda\Pi^{\overline{M}}_B\right]&\le\exp\left(-\Omega\left({\ell_M^D}\right)\right)+{\ell_M^D}\exp\!\bigl(\kappa_{\mathrm{cor}}\mathcal O(\ell_M^D)-\Omega(\ell_1)\bigr)\\&\qquad+C_{\mathrm{LI}}\exp\!\bigl(\kappa_{\mathrm{LI}}|\supp(O)|\ell_M^D-\xi_{\mathrm{LI}}(\ell_2-\diam(O))\bigr).
\end{align}
If $\ell_M\to\infty$ and $\min\{\ell_1,\ell_2\}\ge c\ell_M^D$ for a sufficiently large constant $c$ independent of $L$, then
\begin{equation}\label{eq:orderParameterSideWeights}
    \Tr\!\left[\rho_\Lambda\Pi^{\overline{M}}_A\right],\Tr\!\left[\rho_\Lambda\Pi^{\overline{M}}_C\right]=\Omega(1).
\end{equation}
\end{lemma}
\begin{proof}
    We define a strictly local observable $O$ that distinguishes at least two KMS states ($\omega_1(O)\neq\omega_2(O)$). Since the $\omega_i$ are translation-invariant, we may replace $O$ by a translate and assume $0\in\supp(O)$. Without loss of generality, by reordering the states, we assume that $\omega_1(O)<\omega_2(O)$ with no expectation in between, i.e., $\omega_i(O)\not\in (\omega_1(O),\omega_2(O))$.
    We define $a=\omega_1(O)+\frac{\omega_2(O)-\omega_1(O)}{3}$ and $b=\omega_2(O)-\frac{\omega_2(O)-\omega_1(O)}{3}$.
    The intervals are given as $A=(-\infty,a), B=[a,b], C=(b,\infty)$.

Recall the construction of our order parameter
\begin{equation}\label{eq:sparsifiedMD}
    \overline{M}=\frac1{{\ell_M^D}}\sum_{v\in[{\ell_M}]^D} \calT_{\ell_2\vec1+\ell_1v}(O).
\end{equation}
For $\ell_2$ sufficiently large, set $\ell=\ell_2-\diam(O)$. Since $0\in\supp(O)$ and $\ell_1\ell_M\le L-2\ell_2$, each translate in the sum is supported in $[\ell,L-\ell]^D$, and hence so is $\overline{M}$.

Now we apply the concentration bound from Lemma~\ref{lem:concentration} to the extremal KMS states (since these are translation-invariant, the constant shift does not change the result). In particular, we use $\eps=\frac{\omega_2(O)-\omega_1(O)}{6}$, which is a constant in our proof, such that $[\omega_1(O)-\eps,\omega_1(O)+\eps]\subset A$ and $[\omega_2(O)-\eps,\omega_2(O)+\eps]\subset C$. For the weight of $\omega_1$ in $A$, this gives
\begin{align}
\omega_1\left(\Pi^{\overline{M}}_A\right)&\ge\omega_1\left(\Pi^{\overline{M}}_{[\omega_1(O)-\eps,\omega_1(O)+\eps]}\right)\\
&\ge 1-\exp\left(-\Omega\left({\ell_M^D}\right)\right)-{\ell_M^D}\exp\!\bigl(\kappa_{\mathrm{cor}}(1+\ell_M^D)|\supp(O)|-\Omega(\ell_1)\bigr),
\end{align}
and, using local indistinguishability,
\begin{align}
    \Tr\!\left[\rho_\Lambda \Pi^{\overline{M}}_A\right]&\ge p_1\omega_1\left(\Pi^{\overline{M}}_A\right)-C_{\mathrm{LI}}\exp\!\bigl(\kappa_{\mathrm{LI}}|\supp(O)|\ell_M^D-\xi_{\mathrm{LI}}(\ell_2-\diam(O))\bigr)\\
    &\ge p_1\left(1-\exp\left(-\Omega\left({\ell_M^D}\right)\right)-{\ell_M^D}\exp\!\bigl(\kappa_{\mathrm{cor}}(1+\ell_M^D)|\supp(O)|-\Omega(\ell_1)\bigr)\right)\\&\qquad-C_{\mathrm{LI}}\exp\!\bigl(\kappa_{\mathrm{LI}}|\supp(O)|\ell_M^D-\xi_{\mathrm{LI}}(\ell_2-\diam(O))\bigr).
\end{align}
The same bound holds for $\Tr\!\left[\rho_\Lambda \Pi^{\overline{M}}_C\right]$ with $p_2$ in place of $p_1$. The support prefactors grow at most exponentially in $\ell_M^D$. Thus, if $\min\{\ell_1,\ell_2\}\ge c\ell_M^D$ with $c$ sufficiently large, all three errors vanish as $\ell_M\to\infty$, proving Equation~\eqref{eq:orderParameterSideWeights}.

For the region $B$, we note that, choosing the same $\eps$, $d(\omega_i(O),B)\ge2\eps$ by the above choice of ordering.
Hence,
\begin{align}
    \omega_i\left(\Pi^{\overline{M}}_B\right)&\le1-\omega_i\left(\Pi^{\overline{M}}_{[\omega_i(O)-\eps,\omega_i(O)+\eps]}\right)\\
    &\le\exp\left(-\Omega\left({\ell_M^D}\right)\right)+{\ell_M^D}\exp\!\bigl(\kappa_{\mathrm{cor}}(1+\ell_M^D)|\supp(O)|-\Omega(\ell_1)\bigr).
\end{align}
And by local indistinguishability,
\begin{align}
    \Tr\!\left[\rho_\Lambda\Pi^{\overline{M}}_B\right]&\le\sum_{i=1}^N p_i\omega_i(\Pi^{\overline{M}}_B)+C_{\mathrm{LI}}\exp\!\bigl(\kappa_{\mathrm{LI}}|\supp(O)|\ell_M^D-\xi_{\mathrm{LI}}(\ell_2-\diam(O))\bigr)\\
    &\le\exp\left(-\Omega\left({\ell_M^D}\right)\right)+{\ell_M^D}\exp\!\bigl(\kappa_{\mathrm{cor}}(1+\ell_M^D)|\supp(O)|-\Omega(\ell_1)\bigr)\\&\qquad+C_{\mathrm{LI}}\exp\!\bigl(\kappa_{\mathrm{LI}}|\supp(O)|\ell_M^D-\xi_{\mathrm{LI}}(\ell_2-\diam(O))\bigr).
\end{align}
    
\end{proof}

\subsection{Continuous finite-size phase coexistence}\label{sec:orderPara-cts}
We now move our attention to the continuous case with the goal of lower bounding the variance of an order parameter.
We no longer assume or rely on the decay of correlations in this section.
Hence, the sparsification that led to approximate independence is no longer needed.
Instead, we introduce a more standard dense order parameter. For a fixed strictly local observable $O$ and $\Lambda=[L]^D$, set
\begin{equation}\label{eq:OrderParaContinuous}
    \Lambda'=[\lfloor L/4\rfloor+1,L-\lfloor L/4\rfloor]^D,\qquad
    M=\sum_{x\in\Lambda'}\calT_x(O),\qquad
    \overline{M}=\frac{M}{|\Lambda|}.
\end{equation}
For sufficiently large $L$, all translates in the sum are supported in $\Lambda$.

\begin{lemma}\label{lem:orderParameterCv2}
    Let $\Phi$ be a translation-invariant finite-range interaction. Let $\Lambda=[L]^D$ with either open or closed periodic boundary conditions. Suppose
\begin{itemize}
    \item \emph{Local indistinguishability:} There exists a KMS state $\omega$ such that for every $A\subseteq[\ell,L-\ell]^D$ and every $X\in\mathcal A_A$,
    \begin{equation}
    \left|\Tr[\rho_\Lambda X]-\omega(X)\right|\le C_{\mathrm{LI}}\|X\|e^{\kappa_{\mathrm{LI}}|A|}f_{\mathrm{LI}}(\ell),
    \end{equation}
    for a nonincreasing function $f_{\mathrm{LI}}$ with $f_{\mathrm{LI}}(\ell)\to0$ as $\ell\to\infty$.
    \item \emph{Finite-size phase coexistence:} There exist translation-invariant KMS states $\omega_1\neq \omega_2$ such that $\omega = p\omega_1 + (1-p)\omega_2$ for some $0< p < 1$.

    \end{itemize}
Then there exists a bounded-strength local operator $M=\sum_{i\in\Lambda}M_i$ on $\Lambda$ whose spatial average $\overline{M}=M/|\Lambda|$ satisfies
\begin{equation}
    \Var_{\rho_\Lambda}(\overline{M})
    =\Tr(\rho_\Lambda\overline{M}^2)-\Tr(\rho_\Lambda\overline{M})^2=\Omega(1).
\end{equation}
\end{lemma}
\begin{proof}
Let $O$ be a self-adjoint, strictly local observable with $0\in\supp(O)$, $\|O\|=1$ and $m_1:=\omega_1(O)\neq\omega_2(O)=:m_2$.
Take $M$ as in \eqref{eq:OrderParaContinuous}, with $M_x=\calT_x(O)$ for $x\in\Lambda'$ and $M_x=0$ otherwise.
By translation invariance, $\omega_a(\overline{M})=(|\Lambda'|/|\Lambda|)m_a$. Then
\begin{align}
    \Var_{\omega}(\overline{M}) &= p\Var_{\omega_1}(\overline{M}) + (1-p)\Var_{\omega_2}(\overline{M}) + p(1-p)\bigl(\omega_1(\overline{M})-\omega_2(\overline{M})\bigr)^2\\
    &\ge p(1-p)\left(\frac{|\Lambda'|}{|\Lambda|}\right)^2(m_1-m_2)^2. \label{eqn:var-omega}
\end{align}
Each $\supp(M_x)$ lies at distance at least $\ell=\lfloor L/4\rfloor-\diam(O)$ from $\Lambda^c$, so local indistinguishability gives
\begin{align}
    |\Var_{\rho_\Lambda}(\overline{M}) - \Var_{\omega}(\overline{M})| &\le \frac{1}{|\Lambda|^2}\sum_{x,y\in\Lambda'}|\Cov_{\rho_{\Lambda}}(M_x,M_y) - \Cov_{\omega}(M_x,M_y)|\\
    &\le C_{\mathrm{LI}}\bigl(e^{2\kappa_{\mathrm{LI}}s}+2e^{\kappa_{\mathrm{LI}}s}\bigr)f_{\mathrm{LI}}(\ell),
\end{align}
where $s=|\supp(O)|$. Since $\ell\to\infty$ and $|\Lambda'|/|\Lambda|\to 2^{-D}$, \eqref{eqn:var-omega} gives, for all sufficiently large $L$,
\begin{equation}
    \Var_{\rho_\Lambda}(\overline{M})
    > \frac{1}{2}p(1-p)2^{-2D}(m_1-m_2)^2.
\end{equation}
\end{proof}

\section{Mixing times from order parameters}\label{sec:MixFromOrder}
Based on the features of the distributions of order parameters, we prove two types of slowdown in this section.
They correspond to the Lemmas just shown in the discrete and continuous cases of finite-size phase coexistence, and connecting them yields our main results.
\subsection{Discrete finite-size phase coexistence}\label{sec:MixFromOrder-discrete}
Our order parameter gives rise to a decomposition of the Hilbert space in terms of its spectral projections.
In particular, choosing an observable whose expectation differs for different choices of extremal KMS states, we obtain a distribution of the order parameter in the Gibbs state, which features peaks around these different expectation values and exponentially suppressed valleys in between. We note a close analogy to the works \cite{rakovszky2024,placke2025,placke2024,zhou2025a}, where these valleys, arising in a different context, are referred to as \emph{free-energy barriers}.
The following lemma is an adaptation of the bottleneck theorem in \cite{rakovszky2024} to the continuous-time case and our order parameter construction. See also \cite{gamarnik2024}, where a bottleneck theorem for continuous time is proven at the cost of slightly different assumptions on the initial state.

Recall our definition of a sparsified order parameter.
Let $O\in\calA_{\loc}$ be self-adjoint with $0\in\supp(O)$, let $\ell_1>\diam(O)$ and $\ell_2,\ell_M\in\N$, and suppose that the observable
\begin{equation}\label{eq:sparsifiedM}
{\overline{M}=\frac1{\ell_M^D}\sum_{v\in[\ell_M]^D}\calT_{\ell_2\vec1+\ell_1v}(O)}
\end{equation}
is supported in $\Lambda$. {For $v\in[\ell_M]^D$, write $O_v=\calT_{\ell_2\vec1+\ell_1v}(O)$.} Write $\Pi^{\overline{M}}_I$ for the spectral projection of $\overline{M}$ on the interval $I\subset\R$. The following lemma shows that if the measurement statistics of $\overline{M}$ have an exponentially suppressed region, then the dynamics of $\cL$ must exhibit an exponential slowdown:
\begin{lemma}\label{lem:bottleneck}

For intervals $A=(-\infty,a)$, $B=[a,b]$, $C=(b,\infty)$, we have the following lower bound on the $\eps$-mixing time of any quasi-local $\calL$ on $\Lambda$ with stationary state $\sigma_*$:
\begin{equation}
    t_{\mathrm{mix},\eps}\ge\frac{1-e^{-\xi_\calL}}{|\Lambda|J_\calL}\,\Tr\!\left[\Pi^{\overline{M}}_{A}\sigma_*\right]\frac{\Tr\!\left[\Pi^{\overline{M}}_{C}\sigma_*\right]-\eps}{3\sqrt{\Tr\!\left[\Pi^{\overline{M}}_B\sigma_*\right]}+2\exp(-\xi_\calL(R+1))},
\end{equation}
with
\begin{equation}\label{eq:truncationRadius}
    R=\left\lceil\ell_1\left({\ell_M}\left(\frac{b-a}{4C_{\mathrm{latt}}\|O\|}\right)^{1/D}-1\right)\right\rceil-1,
\end{equation}
where $C_{\mathrm{latt}}$ is a constant depending only on the dimension $D$, and $R$ is to be replaced by $0$ if this expression is negative. In particular, $R=\Omega(\ell_1{\ell_M})$ as ${\ell_M}\to\infty$.
\end{lemma}
\begin{proof}
We choose orthogonal subspaces according to the spectral projections of $\overline{M}$.
Let $I_1=[a,a+(b-a)/2)$, $I_2=[a+(b-a)/2,b]$, and define orthogonal projectors
$P_A=\Pi^{\overline{M}}_{(-\infty,a)}$, $P_{B_1}=\Pi^{\overline{M}}_{I_1}$, $P_{B_2}=\Pi^{\overline{M}}_{I_2}$, $P_B=P_{B_1}+P_{B_2}$ and $P_C=\Pi^{\overline{M}}_{(b,\infty)}$. We denote the corresponding subspaces given by the supports of these projectors as $\calH_{A,B_1,B_2,C}$.

The main observation pertaining to locality is that there are no matrix elements for low-locality operators between $\calH_A$ and $\calH_{B_2}$/$\calH_C$ or between $\calH_A$/$\calH_{B_1}$ and $\calH_C$.
In particular, consider the Lindbladian $\sum_{s=1}^r\calL_{u,s}$ supported on $B_r(u)$.
Since the ${O_v}$ are translates of $O$ by multiples of $\ell_1>\diam(O)$, the support of the Lindbladian intersects the supports of at most
\begin{equation}\label{eq:sparsityCount}
    N(r)=C_{\mathrm{latt}}\left(\frac{r}{\ell_1}+1\right)^D
\end{equation}
of the operators ${O_v}$, where $C_{\mathrm{latt}}$ depends only on $D$: the centres ${\ell_2\vec1+\ell_1v}$ of the intersected translates lie within distance $r+\diam(O)<r+\ell_1$ of $u$ and have pairwise distance at least $\ell_1$, so their number is bounded by a volume comparison.
Now consider again the spectral decomposition of $\overline{M}$, which, due to the disjoint supports, can be expressed in terms of the spectral projections of ${O_v}$ as follows.
 \begin{equation}\label{eq:spectralProjM2}
        {\Pi^{\overline{M}}_I=\sum_{i\in A_I}\prod_{v\in[\ell_M]^D}\Pi^{O_v}_{\lambda_{i_v}},}
    \end{equation}
    {where $A_I=\left\{i\in[d_O]^{[\ell_M]^D}:\ell_M^{-D}\sum_{v\in[\ell_M]^D}\lambda_{i_v}\in I\right\}$.}

For any input state $\sigma$, the partial sum has the form

\begin{equation}\label{eq:genPartial}
\sum_{s=1}^r\calL_{u,s}[\sigma]=-i[G,\sigma]+\sum_\alpha\left(L_\alpha\sigma L_\alpha^\dagger-\tfrac12\{L_\alpha^\dagger L_\alpha,\sigma\}\right),
\end{equation}
where each of the terms $G$, $L_\alpha^\dagger$, $L_\alpha$, and $L_\alpha^\dagger L_\alpha$ is supported on the region $B_r(u)$. We show that, for each $X\in\{\idty,G, L_\alpha^\dagger, L_\alpha , L_\alpha^\dagger L_\alpha\}$,
\begin{equation}\label{eq:generatorOrtho}
    (\idty-P_{AB_1})X P_A=0,\qquad P_CXP_{AB_1}=0.
\end{equation}
We prove only the first equality, as the second one follows analogously.
For $X=\idty$, this is trivial.
Otherwise, consider a pair of terms resulting from the decomposition in Equation~\eqref{eq:spectralProjM2} for $P_A$ and $P_{B_2C}=\idty-P_{AB_1}$ with indices $i\in A_A$ and $j\in A_{B_2C}$, respectively:
\begin{equation}\label{eq:projectorLeakage}
    {\prod_{v\in[\ell_M]^D}\Pi^{O_v}_{\lambda_{j_v}} X\prod_{v\in[\ell_M]^D}\Pi^{O_v}_{\lambda_{i_v}}.}
\end{equation}
Recall that $\ell_M^{-D}\sum_v \lambda_{i_v}<a$ and $\ell_M^{-D}\sum_v\lambda_{j_v}\ge(a+b)/2$ by the decomposition of spectral projectors in Eq.~\eqref{eq:spectralProjM2}, which gives us a lower bound on their difference of $(b-a)/2$.
Eq.~\eqref{eq:projectorLeakage} contains orthogonal projectors, whose product $\Pi^{O_v}_{\lambda_{j_v}} X\Pi^{O_v}_{\lambda_{i_v}}$ is zero if $\lambda_{i_v}\neq\lambda_{j_v}$ and $X$ does not overlap with the support of $O_v$.
For the expression in Eq.~\eqref{eq:projectorLeakage} to be \emph{nonzero}, all projectors outside of the support of $X$ need to coincide, and so
\begin{equation}
{
    \begin{aligned}
    \frac{b-a}{2}
    &\le\frac1{\ell_M^D}\left|\sum_{v\in[\ell_M]^D}(\lambda_{i_v}-\lambda_{j_v})\right|\\
    &\le\frac1{\ell_M^D}\sum_{\substack{v\in[\ell_M]^D\\\supp(O_v)\cap\supp(X)\neq\emptyset}}2\|O_v\|
    \le\frac{2\|O\|N(r)}{\ell_M^D}.
    \end{aligned}
}
\end{equation}
Conversely, for ${\ell_M^D}(b-a)>4\|O\|N(r)$, \eqref{eq:projectorLeakage} vanishes, and \eqref{eq:generatorOrtho} follows by summing over the respective projectors.
Applying \eqref{eq:generatorOrtho} to the partial sums in~\eqref{eq:genPartial} for $r$ and $r-1$ and subtracting the two gives
\begin{equation}\label{eq:lindbladOrtho}
    \calL_{u,r}[P_A\sigma_* P_A]=P_{AB_1}\calL_{u,r}[P_A \sigma_* P_A]P_{AB_1}
\end{equation}
under the same condition on $r$.

We now collect all low-order terms in the Lindbladians for which the above relation holds as
\begin{equation}
\calL'=\sum_{u\in\Lambda}\sum_{r=1}^R \calL_{u,r},
\end{equation}
{where $R$ is given by \eqref{eq:truncationRadius}. By \eqref{eq:sparsityCount}, the condition $\ell_M^D(b-a)>4\|O\|N(r)$ is equivalent to
\begin{equation}
    r<\ell_1\left(\ell_M\left(\frac{b-a}{4C_{\mathrm{latt}}\|O\|}\right)^{1/D}-1\right).
\end{equation}
The radius $R$ is the largest integer satisfying this inequality.\par}
By the triangle inequality and quasi-locality, $\|\calL'\|_{1\to1}\le\sum_{u\in\Lambda}\sum_{r\le R}\|\calL_{u,r}\|_{1\to1}\le|\Lambda|J_\calL/(1-e^{-\xi_\calL})$ and $\|\calL-\calL'\|_{1\to1}\le|\Lambda|J_\calL e^{-\xi_\calL(R+1)}/(1-e^{-\xi_\calL})$.

The bottleneck strategy relies on demonstrating an initial state that is almost stationary and also far from the fixed point. Our candidate is 
\begin{equation}
    \sigma_A=\frac{P_A\sigma_* P_A}{\Tr[P_A\sigma_*]}.
\end{equation}
The intuition behind the approximate stationarity is that $\sigma_A$ is the normalized restriction of the fixed point to $A$. Little flow to $B$ is expected, as the fixed point has little weight in that space, and direct flow to $C$ is suppressed by quasi-locality.
The distance from the fixed point is immediate since the state is orthogonal to $P_C$, while the fixed point has large weight in $C$. We bound the rate of change in the initial state as follows (the normalization constant is $\calO(1)$):
\begin{align}
    \calL'[P_A\sigma_* P_A]&=\calL'[\sigma_*]-\calL'[P_{BC}\sigma_*]-\calL'[\sigma_* P_{BC}]+\calL'[P_{BC}\sigma_* P_{BC}]\\
    &=P_{AB_1}(\calL'[\sigma_*]-\calL'[P_{BC}\sigma_*]-\calL'[\sigma_* P_{BC}]+\calL'[P_{BC}\sigma_* P_{BC}])P_{AB_1}.
\end{align}
The first term can simply be handled using the exact stationarity ($\calL[\sigma_*]=0$).
\begin{align}
    \|P_{AB_1}\calL'[\sigma_*]P_{AB_1}\|_1=\|P_{AB_1}(\calL'-\calL)[\sigma_*]P_{AB_1}\|_1\le \|\calL-\calL'\|_{1\to1},
\end{align}
removing the projectors using Hölder's inequality.
For the remaining terms, we note that the $C$ component of the projectors can be removed using the same locality argument as above by the second part of Eq.~\eqref{eq:generatorOrtho}, e.g., $P_{AB_1}\calL'[P_C\sigma]=0\;\forall\sigma$.
The component involving $P_B$ can be bounded in terms of the trace norm of the argument.
\begin{align}
    \|P_{AB_1}\calL'[P_{BC}\sigma_*]P_{AB_1}\|_1=\|P_{AB_1}\calL'[P_{B}\sigma_*]P_{AB_1}\|_1\le \|\calL'\|_{1\to1} \|P_B\sigma_*\|_1,\\
    \|P_{AB_1}\calL'[\sigma_* P_{BC}]P_{AB_1}\|_1=\|P_{AB_1}\calL'[\sigma_* P_{B}]P_{AB_1}\|_1\le \|\calL'\|_{1\to1} \|\sigma_* P_B\|_1,\\
    \|P_{AB_1}\calL'[P_{BC}\sigma_* P_{BC}]P_{AB_1}\|_1=\|P_{AB_1}\calL'[P_B\sigma_* P_{B}]P_{AB_1}\|_1\le \|\calL'\|_{1\to1} \|P_B\sigma_* P_B\|_1.
\end{align}
By Hölder's inequality for Schatten norms,
\begin{equation}\label{eq:bottleneckTraceNorm}
    \|P_B\sigma_*P_B\|_1\le\|\sigma_*P_B\|_1=\|P_B\sigma_*\|_1
    \le \|P_B\sqrt{\sigma_*}\|_2\,\|\sqrt{\sigma_*}\|_2
    =\sqrt{\Tr[P_B\sigma_*]}.
\end{equation}
Thus,
\begin{align}
    \|\calL[\sigma_A]\|_1&=\left\|\frac{1}{\Tr[P_A\sigma_*]}\calL'[P_A \sigma_* P_A] +(\calL-\calL')[\sigma_A] \right\|_1\\
    &\le\frac{3}{\Tr[P_A\sigma_*]}\|\calL'\|_{1\to1}\sqrt{\Tr[P_B\sigma_*]}+\frac{2}{\Tr[P_A\sigma_*]}\left\|\calL-\calL'\right\|_{1\to1}.
\end{align}

It now remains to put together this quasi-stationarity with the standard strategy of the bottleneck theorem and the weights of the initial state in the respective subspaces.
Using a standard bound from Duhamel's integral formula, we can use the above bound to show that the dynamics does not leave the initial state $\sigma_A$ for a long time of the order $\|\calL[\sigma_A]\|_1^{-1}$.
\begin{equation}
    \left\|e^{t\calL}[\sigma_A]-\sigma_A\right\|_1=\left\|\int_0^te^{s\calL}[\calL[\sigma_A]]\,ds\right\|_1\le t\|\calL[\sigma_A]\|_1.
\end{equation}

Next, we can lower bound the distance between the initial state and the fixed point by the weight on $C$
\begin{equation}
\|\sigma_A-\sigma_*\|_1\ge\Tr[P_C \sigma_*]
\end{equation}
simply by the variational characterization of the trace distance and $\Tr[\sigma_A P_C]=0$.

Together, this lower bounds the distance between the evolved state and the fixed point
\begin{equation}
\|e^{t\calL}[\sigma_A]-\sigma_*\|_1\ge\|\sigma_A-\sigma_*\|_1-\|e^{t\calL}[\sigma_A]-\sigma_A\|_1\ge\Tr[P_C\sigma_*]-t\|\calL[\sigma_A]\|_1   \,,
\end{equation}
which translates to a mixing-time bound
\begin{equation}
    t_{\mathrm{mix},\eps}\ge\frac{1-e^{-\xi_\calL}}{|\Lambda|J_\calL}\,\Tr[P_A\sigma_*]\frac{\Tr[P_C\sigma_*]-\eps}{3\sqrt{\Tr[P_B\sigma_*]}+2\exp(-\xi_\calL (R+1))}\,,
\end{equation}
with $R$ as in \eqref{eq:truncationRadius}.
\end{proof}

We now simply combine the results from the sections on order parameter constructions with this bottleneck theorem to obtain our main theorem in the discrete case.
The local indistinguishability from a nontrivial convex combination of extremal KMS states with decay of correlations yields a superpolynomial lower bound on the mixing time of quasi-local Gibbs samplers.

\begin{restatement}{thm:discreteIntro}
Let $\Phi$ be a translation-invariant finite-range interaction. Let
$\Lambda=[L]^D$ with either open or periodic boundary conditions, and assume
\begin{itemize}
    \item \emph{Local indistinguishability:} There exists a KMS state $\omega$ such that for every $\ell\in\N$, every $A\subseteq[\ell,L-\ell]^D$ and every $X\in\mathcal A_A$,
    \begin{equation}
    \left|\Tr[\rho_\Lambda X]-\omega(X)\right|\le C_{\mathrm{LI}}\|X\|e^{\kappa_{\mathrm{LI}}|A|}e^{-\xi_{\mathrm{LI}}\ell},
    \end{equation}
    for some constants $C_{\mathrm{LI}},\xi_{\mathrm{LI}}>0$ and $\kappa_{\mathrm{LI}}\ge0$ independent of $L$, $\ell$, $A$ and $X$.
    \item \emph{Discrete finite-size phase coexistence:} There exist $N\ge2$ distinct translation-invariant infinite-volume KMS states $\omega_1,\ldots,\omega_N$ for $\Phi$ satisfying exponential decay of correlations (\cref{eqn:corr-decay}) such that
    \begin{align}
        \omega = \sum_{i=1}^Np_i\omega_i
    \end{align}
    for some positive numbers $p_i$.
\end{itemize}
Then, for any family of uniformly quasi-local Gibbs samplers $\calL_\Lambda$ for $\rho_\Lambda$, i.e., $\calL_\Lambda[\rho_\Lambda]=0$, and $\eps$ smaller than some constant, the mixing time is superpolynomial in the system size,
\begin{equation}\label{eq:mainBoundD}
    t_{\mathrm{mix},\eps}\ge\exp\left(\Omega\left(L^{\frac D{D+1}}\right)\right).
\end{equation}
\end{restatement}

\begin{proof}
    The assumptions are those of Lemma~\ref{lem:orderParameterD}. For $\ell_1,\ell_2\in\N$ to be chosen below, let ${\overline{M}=\ell_M^{-D}\sum_{v\in[\ell_M]^D}O_v}$ with ${\ell_M=\lfloor(L-2\ell_2)/\ell_1\rfloor}$ and $A=(-\infty,a)$, $B=[a,b]$, $C=(b,\infty)$ be the order parameter and intervals constructed there. Recall that $b-a$ and ${\|O_v\|=\|O\|}$ are constants independent of $L,\ell_1,\ell_2$, and that, using $p_i<1$,
    \begin{align}
        \Tr\!\left[\rho_\Lambda\Pi^{\overline{M}}_A\right]\ge p_1-\eta,\qquad\Tr\!\left[\rho_\Lambda\Pi^{\overline{M}}_C\right]\ge p_2-\eta,\qquad\Tr\!\left[\rho_\Lambda\Pi^{\overline{M}}_B\right]\le\eta,
        \end{align}
        \begin{align}
        \eta=\exp\left(-\Omega({\ell_M^D})\right)+{\ell_M^D}\exp\!\bigl(\kappa_{\mathrm{cor}}\mathcal O(\ell_M^D)-\Omega(\ell_1)\bigr)+C_{\mathrm{LI}}\exp\!\bigl(\kappa_{\mathrm{LI}}\mathcal O(\ell_M^D)-\Omega(\ell_2)\bigr).\label{eq:etaMain}
    \end{align}
    By construction, $\overline{M}$ is of the form \eqref{eq:sparsifiedM} with ${\ell_M=\lfloor(L-2\ell_2)/\ell_1\rfloor}$ and $\ell_1>\diam(O)$. Since $\calL_\Lambda$ is a quasi-local Gibbs sampler for $\rho_\Lambda$, Lemma~\ref{lem:bottleneck} applies with $\sigma_*=\rho_\Lambda$. It bounds the mixing time from below by the weights of $\rho_\Lambda$ on $A$ and $C$, divided by the square root of the weight on $B$ and the truncation error $\exp(-\xi_\calL(R+1))$, where
    \begin{equation}
        R=\left\lceil\ell_1\left({\ell_M}\left(\frac{b-a}{4C_{\mathrm{latt}}\|O\|}\right)^{1/D}-1\right)\right\rceil-1
    \end{equation}
    is the largest radius such that terms of the quasi-local decomposition supported on balls of radius at most $R$ cannot connect the spectral subspaces of $A$ and $C$. With $c_0=\left(\frac{b-a}{4C_{\mathrm{latt}}\|O\|}\right)^{1/D}$ and $\ell_1{\ell_M}\ge L-2\ell_2-\ell_1$, this radius satisfies
    \begin{equation}\label{eq:Rlinear}
        R\ge c_0\ell_1{\ell_M}-\ell_1-1\ge c_0(L-2\ell_2)-(1+c_0)\ell_1-1.
    \end{equation}
    In particular, $R=\Omega(L)$ as soon as $\ell_1,\ell_2=o(L)$, independently of the sparsification $\ell_1$. Lemma~\ref{lem:bottleneck} yields
    \begin{equation}\label{eq:mainBottleneck}
        t_{\mathrm{mix},\eps}\ge\frac{1-e^{-\xi_\calL}}{|\Lambda|J_\calL}\,(p_1-\eta)\frac{p_2-\eta-\eps}{3\sqrt\eta+2\exp(-\xi_\calL(R+1))}.
    \end{equation}
    We fix $\eps<p_2/4$. As soon as $\eta\le\min\{p_1,p_2\}/4$, the numerator in \eqref{eq:mainBottleneck} is at least $\frac{3p_1}{4}\cdot\frac{p_2}{2}=\Omega(1)$, and hence
    \begin{equation}
        t_{\mathrm{mix},\eps}\ge\frac{\Omega(1)}{L^D\left(\sqrt\eta+\exp(-\xi_\calL(R+1))\right)}.
    \end{equation}
    By \eqref{eq:Rlinear}, the truncation term is $\exp(-\Omega(L))$ for any choice $\ell_1,\ell_2=o(L)$, so it remains to choose $\ell_1,\ell_2$ such that $\eta$ is superpolynomially small. The requirements are $\ell_1,\ell_2\to\infty$ fast enough to control the second and third terms in \eqref{eq:etaMain}.

    We choose $\ell_1=\ell_2=\lceil c_1L^{D/(D+1)}\rceil$ with $c_1$ a sufficiently large constant. Then ${\ell_M^D}=\Theta(c_1^{-D}L^{D/(D+1)})$, so that $\exp(-\Omega({\ell_M^D}))=\exp(-\Omega(L^{D/(D+1)}))$, and
    \begin{equation}
        \begin{aligned}
        {\ell_M^D}\exp\!\bigl(\kappa_{\mathrm{cor}}\mathcal O(\ell_M^D)-\Omega(\ell_1)\bigr)
        &\le\exp\!\left(\mathcal O\!\left(c_1^{-D}L^{\frac D{D+1}}\right)
        -\Omega\!\left(c_1L^{\frac D{D+1}}\right)\right)\\
        &=\exp\!\left(-\Omega\!\left(L^{\frac D{D+1}}\right)\right)
        \end{aligned}
    \end{equation}
    for $c_1$ large enough, and likewise for $C_{\mathrm{LI}}\exp\!\bigl(\kappa_{\mathrm{LI}}\mathcal O(\ell_M^D)-\Omega(\ell_2)\bigr)$. Hence $\eta=\exp(-\Omega(L^{D/(D+1)}))$, and since $R=\Omega(L)$, the denominator is bounded by $L^D\exp(-\Omega(L^{D/(D+1)}))$, so that \eqref{eq:mainBoundD} follows.
\end{proof}

\subsection{Continuous finite-size phase coexistence}\label{sec:MixFromOrder-cts}
Let $\cL$ be a local Lindbladian on $\Lambda$ satisfying $\alpha$-detailed balance with respect to a unique and faithful stationary state $\sigma_*$. With $\langle X\rangle=\Tr(\sigma_*X)$, the spectral gap satisfies
\begin{align}\label{eqn:raleigh}
    \gap(\cL^\dagger) = \inf_{X\in \cB(\cH)\setminus\C\idty}\frac{-\langle X, \cL^\dagger[X]\rangle_{\alpha}}{\langle X,X\rangle_{\alpha} - |\langle X \rangle|^2}.
\end{align}
The right-hand side of (\ref{eqn:raleigh}) is referred to as the Rayleigh quotient, and we will bound its numerator and denominator separately.

We begin by obtaining a generic upper bound on the numerator of the Rayleigh quotient at $\overline M$ for any bounded-strength local observable $M$. The bound follows from quasi-locality and detailed balance for each $\calL_u$, with no further assumption on phase coexistence. The computation is analogous to the classical case in \cite{Alicki1985}.

\begin{lemma}\label{lem:locally-bounded}
Let $\calL=\sum_{u\in\Lambda}\calL_u$ be a quasi-local Lindbladian on $\Lambda$ such that each $\calL_u$ satisfies $\alpha$-detailed balance with respect to a faithful state $\sigma_*$.
Let $M$ be a local observable of bounded strength, with locality range and strength bound independent of $\Lambda$, and set $\overline{M}=M/|\Lambda|$.
Then
\begin{equation}\label{eq:dirichletBound}
    -\langle\overline{M},\calL^\dagger[\overline{M}]\rangle_\alpha
    =\mathcal O\left(|\Lambda|^{-1}\right).
\end{equation}
\end{lemma}
\begin{proof}
Using the site decomposition from the preliminaries and a fixed rescaling of $M$, we may assume $M=\sum_{i\in\Lambda}M_i$ with $\|M_i\|\le1$ and $\supp(M_i)\subset B_r(i)$ for a fixed $r>0$. This rescaling only changes the bound by a constant factor, since the left-hand side of \eqref{eq:dirichletBound} is quadratic in $M$.
Expanding $\overline{M}$ and $\calL$, we obtain
\begin{equation}
    \begin{aligned}
    -\langle \overline{M},\calL^\dagger[\overline{M}]\rangle_\alpha
    &=-\frac1{|\Lambda|^2}\sum_{u\in\Lambda}\sum_{i,j\in\Lambda}
        \langle M_i,\calL_u^\dagger[M_j]\rangle_\alpha\\
    &\le\frac1{|\Lambda|^2}\sum_{u\in\Lambda}\sum_{i,j\in\Lambda}
        \left|\langle M_i,\calL_u^\dagger[M_j]\rangle_\alpha\right|.
    \end{aligned}
\end{equation}
We consider a single term. Recall that $|\langle X,Y\rangle_\alpha|=|\Tr[X^\dagger\sigma_*^\alpha Y\sigma_*^{1-\alpha}]|\le\|X\|\|Y\|$ by Hölder's inequality and that $\|\calL_{u,s}^\dagger\|_{\infty\to\infty}=\|\calL_{u,s}\|_{1\to1}\le J_\calL e^{-\xi_\calL s}$ by duality of the trace norm and the operator norm.
In the case $d(u,i)\le d(u,j)$, we have, with $R=d(u,j)-r$,
\begin{align}
    \left|\langle M_i,\calL_u^\dagger[M_j]\rangle_\alpha\right|&=\left|\left\langle M_i,\sum_{s\ge R}\calL_{u,s}^\dagger[M_j]\right\rangle_\alpha\right|\\
    &\le\sum_{s\ge\max\{R,1\}}J_\calL e^{-\xi_\calL s}=:\tilde f(d(u,j)-r).
\end{align}
For $s<R$, the ball $B_s(u)$ is disjoint from $\supp(M_j)$, so $\calL_{u,s}^\dagger[M_j]=\calL_{u,s}^\dagger[\idty]M_j=0$, since each shell is a difference of Lindbladians. The inequality follows from $\|M_i\|,\|M_j\|\le1$ and the norm decay of $\calL_{u,s}$.

For $d(u,i)>d(u,j)$, by detailed balance of $\calL_u$ and the same argument, we have
\begin{equation}
    \left|\langle M_i,\calL_u^\dagger[M_j]\rangle_\alpha\right|=\left|\langle\calL_u^\dagger[M_i],M_j\rangle_\alpha\right|\le\tilde f(d(u,i)-r)\,.
\end{equation}
Combining the above two inequalities, we can truncate the sum over $s$ at $\max\{d(u,i),d(u,j)\}-r$,
\begin{equation}\label{eq:singleTermBound}
    \left|\langle M_i,\calL_u^\dagger[M_j]\rangle_\alpha\right|\le\tilde f\left(\max\{d(u,i),d(u,j)\}-r\right).
\end{equation}
We note that
\begin{equation}
    \tilde f(R)=\sum_{s\ge\max\{R,1\}}J_\calL e^{-\xi_\calL s}
\end{equation}
is monotonically decreasing and exponentially decaying, which also holds for the rescaled square root $\sqrt{\tilde f(\,\cdot\,/3-r)}$, so that
\begin{equation}
    C:=\sum_{y\in\Z^D}\sqrt{\tilde f\left(d(0,y)/3-r\right)}<\infty
\end{equation}
is finite and depends only on $J_\calL,\xi_\calL,D$ and $r$. Since $d(i,j)\le d(i,u)+d(u,j)$, we have $3\max\{d(u,i),d(u,j)\}\ge d(u,i)+d(i,j)$, and by monotonicity $\tilde f((a+b)/3-r)\le\tilde f(\max\{a,b\}/3-r)=\min\{\tilde f(a/3-r),\tilde f(b/3-r)\}\le\sqrt{\tilde f(a/3-r)\tilde f(b/3-r)}$ for $a,b\ge0$. Hence
\begin{align}
    -\langle \overline{M},\calL^\dagger[\overline{M}]\rangle_\alpha&\le\frac1{|\Lambda|^2}\sum_{i\in\Lambda}\sum_{u\in\Lambda}\sum_{j\in\Lambda}\tilde f\left(\max\{d(u,i),d(u,j)\}-r\right)\\
    &\le\frac1{|\Lambda|^2}\sum_{i\in\Lambda}\sum_{u\in\Lambda}\sum_{j\in\Lambda}\tilde f\left(\frac{d(u,i)+d(i,j)}3-r\right)\\
    &\le\frac1{|\Lambda|^2}\sum_{i\in\Lambda}\left(\sum_{u\in\Lambda}\sqrt{\tilde f\left(\frac{d(u,i)}3-r\right)}\right)\left(\sum_{j\in\Lambda}\sqrt{\tilde f\left(\frac{d(i,j)}3-r\right)}\right)\\
    &\le\frac1{|\Lambda|^2}\sum_{i\in\Lambda}C^2=\frac{C^2}{|\Lambda|},
\end{align}
where, in the last step, both inner sums run over distinct lattice sites. This proves \eqref{eq:dirichletBound}.
\end{proof}
The denominator of the Rayleigh quotient (\ref{eqn:raleigh}) belongs to a family of non-commutative versions of the variance of a random variable. Fix a finite volume $\Lambda$ and its corresponding Hamiltonian $H_\Lambda$. 
\begin{definition}
For $\alpha\in\R$, define the $\alpha$-variance of an operator $X$ in the Gibbs state $\rho_\Lambda$ by
\begin{align}
    \Var^{(\alpha)}(X) := \Tr[\rho_\Lambda X^\dagger\tau_{i\alpha\beta}^\Lambda(X)] - |\Tr[\rho_\Lambda X]|^2
\end{align}
and write $\Var(X) := \Var^{(0)}(X)$.
\end{definition}
It will be useful to prove a comparison theorem for the $\alpha$-variance and the ordinary variance. Begin by defining the following constants:
\begin{align}
    k &:= \max_{A:\Phi(A)\neq 0}|A|,\\
    g &:= {2J_\Phi}. \label{eqn:g-def}
\end{align}

\begin{proposition}\label{prop:alpha-variance-bound}
    {Let $M$ be a local observable of bounded strength $J_M>0$, and set $\overline{M}=M/|\Lambda|$.} Then, for any $\alpha\in[0,1]$, we have
    \begin{align}
        \frac{\gamma^{\gamma}}{(\gamma+1)^{\gamma+1}}{J_M^{-2\gamma}}{e^{-\gamma |B_{r_{\Phi^M}}(0)|/k}}\Var(\overline{M})^{1+\gamma} \le \Var^{(\alpha)}(\overline{M}) \le \Var(\overline{M}),
    \end{align}
where $\gamma = 2kg\alpha\beta$, with the prefactor at $\gamma=0$ understood by continuity.
\end{proposition}

We begin by introducing the central object in the proof. Let $H_\Lambda=\sum_i E_i|i\rangle\langle i|$ be its eigendecomposition.

\begin{definition}\label{defn:dmu}
    For $X \in \cB(\cH)$, define the \textbf{spectral measure} $d\mu_X$ as the sum of Dirac deltas:
    \begin{align}
        d\mu_{X}(s) := \sum_{i, j}\frac{e^{-\beta E_i}}{Z}\left|\angles*{j\middle|X-\Tr[\rho_\Lambda X]\idty\middle|i}\right|^2\delta(s - (E_j-E_i)).
    \end{align}
\end{definition}

For a Schwartz function $f\in\mathcal{S}(\R)$, we use the Fourier convention
\begin{align}
    \hat{f}(t) = \frac{1}{2\pi}\int_{-\infty}^\infty f(s)e^{-its}\,ds.
\end{align}

\begin{lemma}\label{lem:dmu-properties}
    Let $X\in \mathcal{A}_{\Lambda}$.
    \begin{enumerate}[label=(\roman*)]
        \item For every $f\in\mathcal{S}(\R)$, we have
        \begin{align}
            \int_{-\infty}^\infty f(s) d\mu_X(s) = \int_{-\infty}^\infty\hat{f}(t)\left(\Tr[\rho_\Lambda X^\dagger\tau_{t}^\Lambda(X)] - |\Tr[\rho_\Lambda X]|^2\right)\,dt.
        \end{align}
    
        \item For any $\alpha\in\R$, we have
        \begin{align}
            \Var^{(\alpha)}(X) = \int_{-\infty}^\infty e^{-\alpha\beta s}d\mu_X(s). \label{eqn:correlation-integral}
        \end{align}
    \end{enumerate}
\end{lemma}
\begin{proof}
\textit{(i)}
\begin{align}
\int f(s)\,\mathrm{d}\mu_X(s)
&= \sum_{i,j} \langle i|\rho_\Lambda|i\rangle
   \left|\langle j | (X-\Tr[\rho_\Lambda X]\idty) | i \rangle\right|^2
   f(E_j-E_i)
\\
&= \int \sum_{i,j} \langle i|\rho_\Lambda|i\rangle
   \widehat{f}(t)\,e^{it(E_j-E_i)}
   \left|\langle j | (X-\Tr[\rho_\Lambda X]\idty) | i \rangle\right|^2
   \,\mathrm{d}t
\\
&= \int \sum_{i,j}
   \left\langle i \middle| \left(X^\dagger-\overline{\Tr[\rho_\Lambda X]}\idty\right) \middle| j \right\rangle
   \left\langle j \middle| \tau_t^\Lambda\!\left(X-\Tr[\rho_\Lambda X]\idty\right)\rho_\Lambda \middle| i \right\rangle
   \widehat{f}(t)\,\mathrm{d}t
\\
&= \int \Tr\!\left[\rho_\Lambda (X^\dagger-\overline{\Tr[\rho_\Lambda X]}\idty)(\tau_t^\Lambda(X)-\Tr[\rho_\Lambda X]\idty)\right]\widehat{f}(t)\,\mathrm{d}t
\\
&= \int \left( 
   \Tr[\rho_\Lambda X^\dagger\tau_{t}^\Lambda(X)]-|\Tr[\rho_\Lambda X]|^2
   \right)\widehat{f}(t)\,\mathrm{d}t .
\end{align}

\textit{(ii)}
For any $\lambda > 0$, we have
\begin{align}
    \int_{-\infty}^\infty e^{-\alpha\beta s - \lambda^2s^2/2} d\mu_X &= \int_{-\infty}^\infty \phi_\lambda(t-i\alpha\beta)\!\left(\Tr[\rho_\Lambda X^\dagger\tau_{t}^\Lambda(X)] - |\Tr[\rho_\Lambda X]|^2\right)\,dt\\
    &= \int_{-\infty}^\infty \phi_\lambda(t)\!\left(\Tr[\rho_\Lambda X^\dagger\tau_{t+i\alpha\beta}^\Lambda(X)] - |\Tr[\rho_\Lambda X]|^2\right)\,dt,
\end{align}
where $\phi_\lambda(t) = \left(\sqrt{2\pi}\lambda\right)^{-1}e^{-t^2/2\lambda^2}$ is the Fourier transform of $e^{-\lambda^2s^2/2}$, and the second line follows from a contour integral argument. On the left, $d\mu_X$ has finite support. On the right, setting $t=\lambda u$ gives $\phi_\lambda(t)\,dt=\phi_1(u)\,du$, and the correlation is uniformly bounded since $\|\tau_{\lambda u+i\alpha\beta}^\Lambda(X)\|=\|\tau_{i\alpha\beta}^\Lambda(X)\|$. Dominated convergence as $\lambda\to0$ now gives \eqref{eqn:correlation-integral}.
\end{proof}
We begin with a proof of the upper bound in Proposition \ref{prop:alpha-variance-bound}, which holds quite generally:
\begin{lemma}\label{lem:upper-bound}
    Let $X$ be an operator. For every $\alpha\in[0,1]$, we have
    \begin{align}
        \Var^{(\alpha)}(X) \le \Var(X)^{1-\alpha}\Var(X^*)^\alpha. \label{eqn:logconvex}
    \end{align}
    In particular, if $X^* = X$, we have $\Var^{(\alpha)}(X) \le  \Var(X)$.
\end{lemma}
\begin{proof}
    By Lemma \ref{lem:dmu-properties} and H{\"o}lder's inequality with $f(s) = 1$ and $g(s) = e^{-\alpha\beta s}$ and conjugate exponents $(1-\alpha)^{-1}$ and $\alpha^{-1}$, we have
    \begin{align}
        \Var^{(\alpha)}(X)
        &= \int e^{-\alpha\beta s}d\mu_{X}(s)\\
        &\le \left( \int d\mu_{X}(s)\right)^{1-\alpha} \left( \int e^{-\beta s}d\mu_{X}(s)\right)^{\alpha}\\
        &= \Var(X)^{1-\alpha}\Var^{(1)}(X)^\alpha\\
        &= \Var(X)^{1-\alpha}\Var(X^*)^{\alpha},
    \end{align}
    where, in the last line, we used the KMS condition $\Var^{(1)}(X) = \Var(X^*)$.
\end{proof}

For the lower bound in Proposition \ref{prop:alpha-variance-bound}, we begin with a concentration bound on $d\mu_{\overline{M}}$:
\begin{lemma}\label{lem:concentration-bound}
{Let $M$ be a local observable of bounded strength $J_M>0$, with $\overline{M}$ as in Proposition~\ref{prop:alpha-variance-bound} and $r=|B_{r_{\Phi^M}}(0)|$.} Then, for every $c>gr$, we have
\begin{align}
        \int_c^\infty d\mu_{\overline{M}} &\le {J_M^2}\left(\frac{c}{gr}\right)^{r/k}\exp\left(-\frac{1}{gk}\left(c-gr   \right)\right) \label{eqn:concentration-1}\\
        &\le {J_M^2}\exp\left(-\frac{c}{2gk} + r/k\right). \label{eqn:concentration-2}
    \end{align}
\end{lemma}
\begin{proof}

Let $0<\lambda < 1/gk$ be arbitrary. By Lemma \ref{lem:dmu-properties}, for any $c \in \mathbb{R}$, we have
\begin{align}
    \int_c^\infty d\mu_{\overline{M}}(s) &\le e^{-\lambda c}\int_{c}^\infty e^{\lambda s}d\mu_{\overline{M}}(s)\\
    &\le e^{-\lambda c}(\Tr[\rho_\Lambda\overline{M}\,\tau_{-i\lambda}^\Lambda(\overline{M})] - \Tr[\rho_\Lambda \overline{M}]^2)\\
    &\le e^{-\lambda c}\|\overline{M}\|\|\tau_{-i\lambda}^\Lambda(\overline{M})\|.
\end{align}
{Using the decomposition $M=\sum_{i\in\Lambda}M_i$ from the preliminaries, we have $|\supp(M_i)|\le |B_{r_{\Phi^M}}(i)|=r$ and $\|M_i\|\le J_M$, and hence $\|\overline{M}\|\le |\Lambda|^{-1}\sum_{i\in\Lambda}\|M_i\|\le J_M$.} By \cite[Lemma 3.1]{arad2016}, we have\footnote{In \cite{arad2016}, it is assumed that the Hamiltonian terms are positive-semidefinite, so one must replace each Hamiltonian term $\Phi(A)$ with $\Phi(A) + \|\Phi(A)\|$. This is the reason for the factor of 2 in our definition of $g$ (eqn. (\ref{eqn:g-def})).}
\begin{align}
    \|\tau_{-i\lambda}^\Lambda(\overline{M})\| &\le {\frac{1}{|\Lambda|}\sum_{i\in\Lambda}\|\tau_{-i\lambda}^\Lambda(M_i)\|}\\
    &\le {J_M}(1-gk\lambda)^{-R/gk}\\
    &\le {J_M}(1-gk\lambda)^{-r/k},
\end{align} where $R := {\sup_{i\in\Lambda}2\sum_{A\cap\supp(M_i)\neq\emptyset}\|\Phi(A)\|} \le gr$.
Thus we get
\begin{align}
    \int_c^\infty d\mu_{\overline{M}}(s) &\le {J_M^2}e^{-\lambda c}(1-gk\lambda)^{-r/k}.
\end{align}
Optimizing $\lambda \in (0,1/gk)$ to minimize the bound yields $\lambda = (c-rg)/gkc$ if $c> gr$, which gives (\ref{eqn:concentration-1}). Then (\ref{eqn:concentration-2})
follows from the bound $x -\log(x) \ge x/2$ applied to $x = c/gr$.

\end{proof}

We are now ready to prove Proposition \ref{prop:alpha-variance-bound}. 
\begin{proof}[Proof of Proposition \ref{prop:alpha-variance-bound}]

{Write $M=\sum_{i\in\Lambda}M_i$ as in the preliminaries and set $r=|B_{r_{\Phi^M}}(0)|$, so that $|\supp(M_i)|\le r$ and $\|M_i\|\le J_M$.}
The upper bound follows from Lemma \ref{lem:upper-bound}. For the lower bound, by Lemma \ref{lem:concentration-bound}, we have, for any $c> gr$,
\begin{align}
    \Var^{(\alpha)}(\overline{M}) &= \int_{-\infty}^\infty e^{-\alpha\beta s}d\mu_{\overline{M}}(s)\\
    &\ge e^{-\alpha\beta c}\int_{-\infty}^c d\mu_{\overline{M}}\\
    &\ge e^{-\alpha\beta c}\left(\Var(\overline{M}) - {J_M^2}\exp(-c/2gk + r/k)\right).
\end{align}
For $\alpha=0$, the bound holds with equality, and for $\Var(\overline M)=0$, it is immediate. In the remaining case, optimizing this bound over $c$ gives
\begin{align}
    \Var^{(\alpha)}(\overline{M}) \ge \frac{\gamma^{\gamma}}{(\gamma+1)^{\gamma+1}}{J_M^{-2\gamma}}e^{-\gamma r/k}\Var(\overline{M})^{1 + \gamma}
\end{align}
with $\gamma := 2gk\alpha\beta$.
    
\end{proof}
Combining Lemma~\ref{lem:locally-bounded} and Proposition~\ref{prop:alpha-variance-bound} gives the following bound on the spectral gap.

\begin{proposition}\label{prop:varianceGap}
        Let $\calL_\Lambda=\sum_{u\in\Lambda}\calL_u$ be a family of quasi-local Lindbladians with unique stationary state and each $\calL_u$ satisfying $\alpha$-detailed balance for the Gibbs state $\rho_\Lambda$ of a local Hamiltonian $H_\Lambda$. For $\overline{M}=M/|\Lambda|$, where {$M$ is a local observable of bounded strength}, with
\begin{equation}
        \Var^{(\alpha')}(\overline{M})=\Omega(1)
\end{equation}
for some fixed $\alpha'\in[0,1]$ (including $\alpha'=0$, which gives the standard variance), we have
\begin{equation}
\gap(\calL_\Lambda^\dagger)=\calO(|\Lambda|^{-1}).
\end{equation}
\end{proposition}
\begin{proof}
        Apply Proposition~\ref{prop:alpha-variance-bound} twice to relate $\Var^{(\alpha)}(\overline{M})$ and $\Var^{(\alpha')}(\overline{M})$.
        Taking $X=\overline{M}$ in \eqref{eqn:raleigh} gives
 \begin{equation}
         \gap(\calL_\Lambda^\dagger)
         \le \frac{-\langle\overline{M},\calL_\Lambda^\dagger[\overline{M}]\rangle_\alpha}
                  {\langle\overline{M},\overline{M}\rangle_\alpha-|\Tr[\rho_\Lambda\overline{M}]|^2}
         =\frac{\calO(|\Lambda|^{-1})}{\Omega(1)}
         =\calO(|\Lambda|^{-1}),
 \end{equation}
 using Lemma~\ref{lem:locally-bounded} for the numerator.

\end{proof}
Applying \cref{prop:varianceGap} to the order parameter from \cref{lem:orderParameterCv2} proves our main slowdown theorem for the case of continuous finite-size phase coexistence.

\begin{restatement}{thm:coexistenceGapIntro}
    Let $\Phi$ be a translation-invariant finite-range interaction. Let $\Lambda=[L]^D$ with either open or closed periodic boundary conditions. Suppose
\begin{itemize}
    \item \emph{Local indistinguishability:} There exists a KMS state $\omega$ such that for every $A\subseteq[\ell,L-\ell]^D$ and every $X\in\mathcal A_A$,
    \begin{equation}
    \left|\Tr[\rho_\Lambda X]-\omega(X)\right|\le C_{\mathrm{LI}}\|X\|e^{\kappa_{\mathrm{LI}}|A|}f_{\mathrm{LI}}(\ell),
    \end{equation}
    for a nonincreasing function $f_{\mathrm{LI}}$ with $f_{\mathrm{LI}}(\ell)\to0$ as $\ell\to\infty$.
    \item \emph{Finite-size phase coexistence:} There exist translation-invariant KMS states $\omega_1\neq \omega_2$ such that $\omega = p\omega_1 + (1-p)\omega_2$ for some $0< p < 1$.

    \end{itemize}
    Then we have the following upper bound on the gap of any family of quasi-local Lindbladians $\calL_\Lambda=\sum_{u\in\Lambda}\calL_u$ with unique stationary state and each $\calL_u$ satisfying $\alpha$-detailed balance with respect to $\rho_\Lambda$:
\begin{equation}
    \gap(\calL_\Lambda^\dagger)=\calO(|\Lambda|^{-1}),
\end{equation}
and the mixing time scales as
\begin{equation}
    t_{\mathrm{mix},\eps}(\calL_\Lambda)\ge \frac{\log(1/\eps)}{\gap(\calL_\Lambda^\dagger)}
    =\Omega\!\left(|\Lambda|\log(1/\eps)\right).
\end{equation}
\end{restatement}

\section{Ballistic mixing without finite-size assumptions}\label{sec:noRapidMixing}
In this section, we present our final proof that phase coexistence implies slow mixing.
This comes with the weakest assumption on phase coexistence---only the \emph{existence} of several KMS states---with no assumptions on the decay of correlations in the extremal states and, importantly, no assumption corresponding to local indistinguishability.
Remarkably, the argument even works if the finite-size scaling of Gibbs states converges to an extremal KMS state.
The conclusion, however, is also the weakest and merely rules out rapid mixing. To the best of our knowledge, a constant gap of the Lindbladian is still possible under such a result.

As compared to the previous approaches, we do make more concrete assumptions on the form of the Lindbladian. In particular, we follow the approach of \cite{ding2025}, which fully characterizes the form of KMS detailed-balance generators in finite dimensions, and the paper then proceeds to define a suitable class of filter functions that ensures quasi-locality and/or an efficient implementation.

\subsection{Infinite-system KMS detailed-balance dynamics}

In this section, we start by extending the definitions in \cite{ding2025} to an infinite lattice.

Fix a finite index set $S$ and write $S^\Lambda=\Lambda\times S$ for $\Lambda\subseteq\Z^D$. The coupling at $x$ with label $s\in S$ has index $a=(x,s)$. Assume that $\supp(A_{(x,s)})\subseteq B_{r_0}(x)$ for a fixed $r_0$ and that $\sup_{x\in\Z^D}\sum_{s\in S}\|A_{(x,s)}\|^2<\infty$.
Fix $\beta>0$. For each self-adjoint local coupling $A_a$, choose a filter $f_a\in L^1(\R)$ whose Fourier transform has the form
\begin{equation}
    2\pi\widehat f_a(-\nu)=e^{-\beta\nu/4}q_a(\nu),
    \qquad q_a(-\nu)=\overline{q_a(\nu)}.
\end{equation}
The coherent filter is $g_\beta(t)=1/(\beta\sinh(2\pi t/\beta))$ for $t\ne0$.\footnote{Ding, Li, and Lin~\cite{ding2025} introduce this filter through its Fourier transform. One of their regularizations uses a compactly supported cutoff chosen to cover the finite-volume Bohr spectrum. To avoid a cutoff that depends on the system size, we use $g_\beta$ directly. Pairing positive and negative times makes the integral in \eqref{eq:infiniteCoherentOp} absolutely convergent.}
The jump operators and coherent term are
\begin{align}
        L_a &= \int_\R f_a(t)\,\tau_t(A_a)\,dt, \label{eq:infiniteJumpOp}\\
        G_a &= \int_0^\infty g_\beta(t)
    \bigl[\tau_t(L_a^\dagger L_a)-\tau_{-t}(L_a^\dagger L_a)\bigr]\,dt.
    \label{eq:infiniteCoherentOp}
\end{align}
Let $\delta$ be the generator of $\tau$. Since $A_a$ is local and $\Phi$ has finite range,
$A_a\in\operatorname{Dom}(\delta)$. Differentiating $\tau_s(L_a)$ at $s=0$ under the integral
in \eqref{eq:infiniteJumpOp} gives
\begin{equation}
    \delta L_a=\int_\R f_a(t)\,\tau_t(\delta A_a)\,dt,
    \qquad \|\delta L_a\|\le \|f_a\|_1\|\delta A_a\|.
\end{equation}
By the product rule, $L_a^\dagger L_a\in\operatorname{Dom}(\delta)$, so
\begin{equation}\label{eq:coherentTimeDifference}
        \tau_t(L_a^\dagger L_a)-\tau_{-t}(L_a^\dagger L_a)=\int_{-t}^t\tau_s(\delta(L_a^\dagger L_a))\,ds.
\end{equation}
The norm of this difference is bounded by $2t\|\delta(L_a^\dagger L_a)\|$ for $t\ge0$. Since $t g_\beta(t)$ is integrable on $\R^+$, the Bochner integral in \eqref{eq:infiniteCoherentOp} converges absolutely.

For a single coupling $a$ at $x$, the Heisenberg generator is
\begin{equation}\label{eq:infiniteSingleGenerator}
    \calL_x^\dagger(X)=i[G_a,X]+L_a^\dagger X L_a-\tfrac12\{L_a^\dagger L_a,X\}.
\end{equation}
\begin{definition}[KMS inner product]
    For $\omega\in\calG_\beta$ and $X,Y\in\calA$, let $F_{X,Y}$ be the bounded continuous function
    on $0\le\Im z\le\beta$, holomorphic in the interior, satisfying
    \begin{equation}
        F_{X,Y}(t)=\omega(X^\dagger\tau_t(Y))\qquad(t\in\R).
    \end{equation}
    The KMS inner product is $\langle X,Y\rangle_\omega:=F_{X,Y}(i\beta/2)$.
\end{definition}
The existence of the function $F_{X,Y}(t)$ in the definition above follows from \cite[Proposition~5.3.7]{bratteli2003}.
If $Y$ is entire analytic, then, for every $X\in\calA$, the function $F_{X,Y}$ extends to all of $\C$
as $F_{X,Y}(z)=\omega(X^\dagger\tau_z(Y))$.
\begin{proposition}\label{prop:infiniteSingleDB}
    For every $\omega\in\calG_\beta$ and all $X,Y\in\calA$, the generator \eqref{eq:infiniteSingleGenerator}
    satisfies KMS detailed balance,
    \begin{equation}\label{eq:infiniteSingleDB}
        \langle X,\calL_x^\dagger(Y)\rangle_\omega
        =\langle\calL_x^\dagger(X),Y\rangle_\omega.
    \end{equation}
\end{proposition}
\begin{proof}
Let $h_n(t)=n e^{-n^2t^2}/\sqrt{\pi}$ and $f_{a,n}=h_n*f_a$. Define $L_{a,n}$ by
\eqref{eq:infiniteJumpOp} using $f_{a,n}$. Since $\widehat f_{a,n}(\nu)=e^{-\nu^2/(4n^2)}\widehat f_a(\nu)$,
the real, even Gaussian factor preserves the filter symmetry.
For real $s$, a change of variables gives $\tau_s(L_{a,n})=\int_\R f_{a,n}(t-s)\,\tau_t(A_a)\,dt$.
Since $s\mapsto \tau_s(L_{a,n})$ is given as the convolution of a Gaussian and a bounded operator-valued function, a brief argument using Fubini's and Morera's theorems shows that this map extends uniquely to an operator-valued holomorphic function $z\mapsto \tau_z(L_{a,n})$. We may then compute

\begin{equation}\label{eq:infiniteJumpHalfShift}
    \begin{aligned}
        \tau_{i\beta/2}(L_{a,n}^\dagger)
        &=\int_\R \overline{f_{a,n}(t+i\beta/2)}\,\tau_t(A_a)\,dt\\
        &=\int_\R f_{a,n}(t)\,\tau_t(A_a)\,dt=L_{a,n}.
    \end{aligned}
\end{equation}
The two kernels agree because the Fourier transform of the shifted kernel is
$e^{\beta\nu/2}\overline{\widehat f_{a,n}(-\nu)}=\widehat f_{a,n}(\nu)$.
Define
\begin{equation}
    G_{a,n}=\int_0^\infty g_\beta(t)
    \bigl[\tau_t(L_{a,n}^\dagger L_{a,n})-\tau_{-t}(L_{a,n}^\dagger L_{a,n})\bigr]\,dt
\end{equation}
and let $\calL_{x,n}^\dagger$ be given by \eqref{eq:infiniteSingleGenerator} with $L_{a,n}$ and $G_{a,n}$.
Fix $n$ and take $X,Y$ to be entire analytic.
Replacing $L_{a,n}^\dagger L_{a,n}$ by $\tau_z(L_{a,n}^\dagger L_{a,n})$ in the paired integral for $G_{a,n}$
gives an entire continuation of its orbit, since the integrand is bounded in norm by
$2t g_\beta(t)\|\tau_z(\delta(L_{a,n}^\dagger L_{a,n}))\|$, locally uniformly in $z$.
The Heisenberg jump map $X\mapsto L_{a,n}^\dagger X L_{a,n}$ satisfies the KMS detailed-balance identity
\begin{equation}\label{eq:infiniteJumpDB}
    \begin{aligned}
        &\omega\!\left(X^\dagger\tau_{i\beta/2}(L_{a,n}^\dagger Y L_{a,n})\right)\\
        &= \omega\!\left(X^\dagger\tau_{i\beta/2}(L_{a,n}^\dagger)\,
            \tau_{i\beta/2}(Y)\,\tau_{i\beta/2}(L_{a,n})\right)\\
        &= \omega\!\left(X^\dagger L_{a,n}\,\tau_{i\beta/2}(Y)\,
            \tau_{i\beta}(L_{a,n}^\dagger)\right)\\
        &\overset{\mathrm{KMS}}{=} \omega\!\left(L_{a,n}^\dagger X^\dagger L_{a,n}\,
            \tau_{i\beta/2}(Y)\right)\\
        &= \omega\!\left((L_{a,n}^\dagger X L_{a,n})^\dagger\tau_{i\beta/2}(Y)\right).
    \end{aligned}
\end{equation}

Set $K_{a,n}=-\tfrac12 L_{a,n}^\dagger L_{a,n}-iG_{a,n}$. The remaining Heisenberg terms are
\begin{equation}
    R_{a,n}^\dagger(Y):=i[G_{a,n},Y]-\tfrac12\{L_{a,n}^\dagger L_{a,n},Y\}=K_{a,n}^\dagger Y+YK_{a,n}.
\end{equation}
Write $F_{a,n}(z)=g_\beta(z)\tau_z(L_{a,n}^\dagger L_{a,n})$. Since $g_\beta$ is odd, \eqref{eq:infiniteCoherentOp} gives
\begin{equation}
    G_{a,n}=\lim_{\varepsilon\downarrow0}\int_{|t|>\varepsilon}F_{a,n}(t)\,dt
       =\operatorname{PV}\!\int_\R F_{a,n}(t)\,dt.
\end{equation}
For $0<\varepsilon<\beta/4$,
let $\gamma_\varepsilon$ be the upper semicircle from $-\varepsilon$ to $\varepsilon$ and let
$\Gamma_\varepsilon$ follow the real line from $-\infty$ to $+\infty$ with this detour around zero.
On $\gamma_\varepsilon$, write $z=\varepsilon e^{i(\pi-\theta)}$ with $0\le\theta\le\pi$, so $dz=-iz\,d\theta$.
Since $zg_\beta(z)\to 1/(2\pi)$ and $\tau_z(L_{a,n}^\dagger L_{a,n})\to L_{a,n}^\dagger L_{a,n}$ in norm as $z\to0$,
\begin{equation}
    \lim_{\varepsilon\downarrow0}\int_{\gamma_\varepsilon}F_{a,n}(z)\,dz
    =-i\lim_{\varepsilon\downarrow0}\int_0^\pi
        \varepsilon e^{i(\pi-\theta)}F_{a,n}(\varepsilon e^{i(\pi-\theta)})\,d\theta
    =-\int_0^\pi\frac{i}{2\pi}L_{a,n}^\dagger L_{a,n}\,d\theta
    =-\frac{i}{2}L_{a,n}^\dagger L_{a,n}.
\end{equation}
Adding and subtracting the semicircle integral in this principal value gives
\begin{align}
    G_{a,n}
    &=\lim_{\varepsilon\downarrow0}
      \left(\int_{\Gamma_\varepsilon}F_{a,n}(z)\,dz-\int_{\gamma_\varepsilon}F_{a,n}(z)\,dz\right)
      =\lim_{\varepsilon\downarrow0}\int_{\Gamma_\varepsilon}F_{a,n}(z)\,dz
       +\frac{i}{2}L_{a,n}^\dagger L_{a,n},\\
    K_{a,n}
    &=-\tfrac12 L_{a,n}^\dagger L_{a,n}-iG_{a,n}
      =-i\lim_{\varepsilon\downarrow0}\int_{\Gamma_\varepsilon}F_{a,n}(z)\,dz.
\end{align}
The poles of $g_\beta$ lie at $i\beta k/2$, $k\in\Z$, so $\Gamma_\varepsilon$ can be moved to
$\R+i\beta/4$ without crossing a pole. The vertical end integrals vanish because $g_\beta$ decays
exponentially there and $\|\tau_{t+iy}(L_{a,n}^\dagger L_{a,n})\|=\|\tau_{iy}(L_{a,n}^\dagger L_{a,n})\|$
is uniformly bounded for $0\le y\le\beta/4$. Using $g_\beta(t+i\beta/4)=1/(i\beta\cosh(2\pi t/\beta))$ gives
\begin{align}
    K_{a,n}&=-i\int_\R F_{a,n}(t+i\beta/4)\,dt
       =-\int_\R\frac{\tau_{t+i\beta/4}(L_{a,n}^\dagger L_{a,n})}{\beta\cosh(2\pi t/\beta)}\,dt,\\
    \tau_{i\beta/2}(K_{a,n}^\dagger)
    &=-\int_\R\frac{\tau_{i\beta/2}\bigl(\tau_{t-i\beta/4}(L_{a,n}^\dagger L_{a,n})\bigr)}
                       {\beta\cosh(2\pi t/\beta)}\,dt=K_{a,n}.
\end{align}
Applying $\tau_{i\beta/2}$ once more gives $\tau_{i\beta/2}(K_{a,n})=\tau_{i\beta}(K_{a,n}^\dagger)$. Hence
\begin{equation}\label{eq:infiniteRemainderDB}
    \begin{aligned}
        &\omega\!\left(X^\dagger\tau_{i\beta/2}(R_{a,n}^\dagger(Y))\right)\\
        &=\omega\!\left(X^\dagger\tau_{i\beta/2}(K_{a,n}^\dagger Y+YK_{a,n})\right)\\
        &=\omega\!\left(X^\dagger\tau_{i\beta/2}(K_{a,n}^\dagger)\tau_{i\beta/2}(Y)
            +X^\dagger\tau_{i\beta/2}(Y)\tau_{i\beta/2}(K_{a,n})\right)\\
        &=\omega\!\left(X^\dagger K_{a,n}\tau_{i\beta/2}(Y)
            +X^\dagger\tau_{i\beta/2}(Y)\tau_{i\beta}(K_{a,n}^\dagger)\right)\\
        &\overset{\mathrm{KMS}}{=}\omega\!\left((K_{a,n}^\dagger X+XK_{a,n})^\dagger\tau_{i\beta/2}(Y)\right)\\
        &=\omega\!\left((R_{a,n}^\dagger(X))^\dagger\tau_{i\beta/2}(Y)\right).
    \end{aligned}
\end{equation}

Adding \eqref{eq:infiniteJumpDB} and \eqref{eq:infiniteRemainderDB} gives KMS detailed balance
for $\calL_{x,n}^\dagger$ on all entire analytic $X,Y$,
\begin{equation}
    \langle X,\calL_{x,n}^\dagger(Y)\rangle_\omega
    =\langle\calL_{x,n}^\dagger(X),Y\rangle_\omega.
\end{equation}

For arbitrary $X,Y\in\calA$, the KMS boundary condition gives
$F_{X,Y}(t+i\beta)=\omega(\tau_t(Y)X^\dagger)$~\cite[Proposition~5.3.7]{bratteli2003}.
Both boundary values of $F_{X,Y}$ are therefore bounded in modulus by $\|X\|\|Y\|$.
The three-lines theorem gives the same bound throughout the strip. By sesquilinearity,
\begin{equation}
    \sup_{0\le\Im z\le\beta}|F_{X,Y}(z)-F_{X',Y'}(z)|
    \le \|X-X'\|\|Y\|+\|X'\|\|Y-Y'\|.
\end{equation}
Thus, $F_{X,Y}$ depends continuously on $X,Y$ in norm, in particular at $z=i\beta/2$.

For each $n$, boundedness of $\calL_{x,n}^\dagger$ and norm density of the entire analytic elements
now extend the detailed-balance identity by continuity to all $X,Y\in\calA$.
To pass to the limit in $n$, observe that $f_{a,n}\to f_a$ in $L^1(\R)$, so the integral formulas give
$L_{a,n}\to L_a$ and $\delta L_{a,n}\to\delta L_a$ in norm.
The product rule and \eqref{eq:coherentTimeDifference} then give
\begin{equation}
    \begin{aligned}
        \|G_{a,n}-G_a\|
        &\le \int_0^\infty g_\beta(t)\int_{-t}^t
            \big\|\tau_s\bigl(\delta(L_{a,n}^\dagger L_{a,n}-L_a^\dagger L_a)\bigr)\big\|\,ds\,dt\\
        &= \big\|\delta(L_{a,n}^\dagger L_{a,n}-L_a^\dagger L_a)\big\|
            \int_0^\infty 2t g_\beta(t)\,dt\\
        &= \frac{\beta}{8}\big\|\delta(L_{a,n}^\dagger L_{a,n}-L_a^\dagger L_a)\big\|
            \longrightarrow 0.
    \end{aligned}
\end{equation}
Hence $\calL_{x,n}^\dagger\to\calL_x^\dagger$ in operator norm.
Continuity of the KMS inner product then gives \eqref{eq:infiniteSingleDB} for all $X,Y\in\calA$.
\end{proof}

Since $\langle\idty,X\rangle_\omega=\omega(X)$, taking the first observable to be $\idty$ in
\eqref{eq:infiniteSingleDB} gives, for all $X\in\calA$,
\begin{equation}
    \omega(\calL_x^\dagger(X))=\langle\calL_x^\dagger(\idty),X\rangle_\omega=0
    \quad\Longrightarrow\quad \omega(e^{t\calL_x^\dagger}(X))=\omega(X)\qquad(t\ge0).
\end{equation}

Note that the existence of generators defined in terms of bounded $L_a$, $G_a$, together with their quasi-locality that leads to Lieb--Robinson bounds recalled in the next subsection, directly implies a well-defined dynamics on the quasi-local algebra $\calA$ following \cite{nachtergaele2019quasi,roon2024}.

\subsection{Finite-size mixing times}
As opposed to the approaches in the previous section, we will not assume a local indistinguishability result (i.e., we assume no connection between finite-size Gibbs states and KMS states at all).
Instead, our connection between the thermodynamic limit and finite-size scaling of mixing times happens at the level of generators:
For sites far away from the boundary of a finite $\Lambda\subset\Z^D$, the generators for the restricted dynamics are almost identical to the ones above, as we show using Lieb--Robinson bounds and the rapid decay of the filter functions above.
For $\supp(A_a)\subseteq\Lambda$, define
\begin{align}
    L_a^\Lambda &= \int_\R f_a(t)\,\tau_t^\Lambda(A_a)\,dt, \label{eq:finiteJumpOp}\\
    G_a^\Lambda &= \int_0^\infty g_\beta(t)
    \bigl[\tau_t^\Lambda((L_a^\Lambda)^\dagger L_a^\Lambda)
         -\tau_{-t}^\Lambda((L_a^\Lambda)^\dagger L_a^\Lambda)\bigr]\,dt.
    \label{eq:finiteCoherentOp}
\end{align}
For $a\in S^\Lambda$ with $\supp(A_a)\not\subseteq\Lambda$, set $L_a^\Lambda=G_a^\Lambda=0$.

We first recall the following dissipative Lieb--Robinson bound, which includes coherent terms and thereby applies to $\tau$ and $\tau^\Lambda$. We will later apply it to the constructed Lindbladian as well.

\begin{theorem}[\cite{roon2024}, see also \cite{nachtergaele2011}]\label{thm:volumeLR}
For a quasi-local $\calL$ as in Definition \ref{def:quasiLocal}, there are system-size-independent constants $C, \mu, v_{\rm{LR}}$ such that, for $A\subset V\subset\Lambda$ and $O\in\calA_A$, we have
\begin{equation}\label{eq:volumeLR}
    \|e^{t\calL_\Lambda^\dagger}(O)-e^{t\calL_V^\dagger}(O)\|
    \le C|A|\|O\|\,e^{-\mu(d(A,V^c)-v_{\rm LR}t)}.
\end{equation}
The estimate extends to $\Lambda=\Z^D$ for a fixed interaction by the thermodynamic limit.

In the same setting except for a weaker locality estimate, $\|\calL_{u,r}^\dagger\|_{\rm cb}\le J_m(1+r)^{-m}$ for every $m\in\N$, uniformly in $u$ and $\Lambda$, write $d=d(A,V^c)$. For every $0<\eta<1$ and $N\in\N$, there are volume-independent constants $c_{\eta,N},C_{\eta,N}>0$ such that
\begin{equation}\label{eq:volumeLRRapid}
    \|e^{t\calL_\Lambda^\dagger}(O)-e^{t\calL_V^\dagger}(O)\|
    \le C_{\eta,N}|A|\|O\|(1+d)^{-N},
    \qquad 0\le t\le c_{\eta,N}d^{1-\eta}.
\end{equation}
\end{theorem}
\begin{proof}
The bounds follow from the proofs of Theorems~2.8 and~2.9 of Roon and Sims~\cite{roon2024}, respectively. They assume each $\calL_{u,r}$ is a Lindbladian. We require this only for the sums $\sum_{r=1}^R\calL_{u,r}$. Since the balls are nested, the cutoffs in their Eq.~(2.19) keep such sums, so the maps $T_t^{\Lambda,R}$ are unital contractions. Subtracting consecutive sums gives $\calL_{u,r}^\dagger(\idty)=0$, as used after their Eq.~(2.25).

Their restriction keeps terms supported in $V$, while ours keeps all terms centered in $V$. For $d=d(A,V^c)$, let $W=\{z\in\Lambda:d(z,A)\le d-1\}\subseteq V$. Apply their bound to each evolution, $\exp\!\left(t\sum_{u\in\Lambda}\calL_u^\dagger\right)(O)$ and $\exp\!\left(t\sum_{u\in V}\calL_u^\dagger\right)(O)$, comparing each with $\exp\bigl(t\sum_{\substack{u\in\Lambda,\,r\\ B_r(u)\cap\Lambda\subseteq W}}\calL_{u,r}^\dagger\bigr)(O)$. This last evolution follows their truncation convention. Both keep exactly the same terms there because every such ball has its center in $V$.
\end{proof}

Despite implementing the strategy described above, the following lemma serves a second purpose: It gives a uniform locality estimate on the generators when choosing the region $\Lambda$ in the lemma below to be a ball around a site $x\in\supp(A_a)$. This ensures Lieb--Robinson bounds for our Lindblad dynamics as well (while the proof uses Lieb--Robinson bounds only for the strictly local Hamiltonian in our work).
\begin{lemma}\label{lem:finiteJumpApproximation}
    Let $B_a=\supp(A_a)\subseteq\Lambda$ and write $d=d(a,\Lambda^c):=d(B_a,\Lambda^c)$. Then
    \begin{equation}\label{eq:finiteJumpApproximation}
        \|L_a-L_a^\Lambda\|
        \le \|A_a\|\left(C|B_a|\|f_a\|_1 e^{-\mu d/2}
            +2\int_{|t|>d/(2v_{\rm LR})}|f_a(t)|\,dt\right).
    \end{equation}
    The coherent term satisfies
    \begin{equation}\label{eq:finiteCoherentApproximation}
        \|G_a-G_a^\Lambda\|
        \le C'\|A_a\|^2\|f_a\|_1
        \left(\|f_a\|_1 e^{-c_0d}+\int_{|t|>d/(4v_{\rm LR})}|f_a(t)|\,dt\right),
    \end{equation}
    where $c_0$ and $C'$ are positive constants independent of $\Lambda$.
\end{lemma}
\begin{proof}
    Subtracting \eqref{eq:finiteJumpOp} from \eqref{eq:infiniteJumpOp} gives
    \begin{equation}
        \|L_a-L_a^\Lambda\|
        \le \int_\R |f_a(t)|\,\|\tau_t(A_a)-\tau_t^\Lambda(A_a)\|\,dt.
    \end{equation}
    For $|t|\le d/(2v_{\rm LR})$, \eqref{eq:volumeLR} bounds the norm in the integrand by
    $C|B_a|\|A_a\|e^{-\mu d/2}$. For the remaining times, it is at most $2\|A_a\|$ since both evolutions are isometric.
    Integrating the two bounds gives \eqref{eq:finiteJumpApproximation}.

    For the coherent term, we use \eqref{eq:coherentTimeDifference} in both volumes to preserve the cancellation at $t=0$.
    After applying the product rule, we add and subtract
    $\tau_s^\Lambda(L_a^\Lambda)^\dagger\frac{d}{ds}\tau_s(L_a)$ and its adjoint to obtain
    \begin{equation}\label{eq:coherentErrorSplit}
        \begin{aligned}
            \|G_a-G_a^\Lambda\|
            &\le \int_0^\infty g_\beta(t)\int_{-t}^t
                \left\|\frac{d}{ds}\Bigl[\tau_s(L_a^\dagger L_a)
                -\tau_s^\Lambda((L_a^\Lambda)^\dagger L_a^\Lambda)\Bigr]\right\|\,ds\,dt\\
            &\le 2\int_0^\infty g_\beta(t)\int_{-t}^t
                \Biggl(\left\|\frac{d}{ds}\tau_s(L_a)\right\|
                \,\|\tau_s(L_a)-\tau_s^\Lambda(L_a^\Lambda)\|\\
            &\hphantom{\le 2\int_0^\infty g_\beta(t)\int_{-t}^t\Biggl(}
                {}+\|\tau_s^\Lambda(L_a^\Lambda)\|
                \,\left\|\frac{d}{ds}\bigl[\tau_s(L_a)-\tau_s^\Lambda(L_a^\Lambda)\bigr]\right\|\Biggr)\,ds\,dt.
        \end{aligned}
    \end{equation}
    For all $s\in\R$, we have
    $\left\|\frac{d}{ds}\tau_s(L_a)\right\|\le 2J_\Phi|B_a|\|A_a\|\|f_a\|_1$
    and $\|\tau_s^\Lambda(L_a^\Lambda)\|\le\|A_a\|\|f_a\|_1$.
    The same bounds hold with the two volumes interchanged.
    We estimate the two differences in \eqref{eq:coherentErrorSplit} by the argument for \eqref{eq:finiteJumpApproximation}.
    Indeed, with $\delta_\Lambda=i[H_\Lambda,\cdot]$, we have
    \begin{equation}
        \begin{aligned}
            \tau_s(L_a)-\tau_s^\Lambda(L_a^\Lambda)
            &= \int_\R f_a(u)\bigl[\tau_{s+u}(A_a)-\tau_{s+u}^\Lambda(A_a)\bigr]\,du,\\
            \frac{d}{ds}\bigl[\tau_s(L_a)-\tau_s^\Lambda(L_a^\Lambda)\bigr]
            &= \int_\R f_a(u)\bigl[\tau_{s+u}(\delta A_a)-\tau_{s+u}^\Lambda(\delta_\Lambda A_a)\bigr]\,du.
        \end{aligned}
    \end{equation}
    Set $T=d/(4v_{\rm LR})$ and fix $|s|\le T$. For $|u|\le T$, the total evolution time satisfies
    $|s+u|\le d/(2v_{\rm LR})$, just as in the first part of the proof.
    If $d>r_\Phi$, then $\delta A_a=\delta_\Lambda A_a$ and its support lies within distance $r_\Phi$ of $B_a$.
    Thus \eqref{eq:volumeLR} applies to both differences in brackets, with
    $d-r_\Phi-v_{\rm LR}|s+u|\ge d/2-r_\Phi$.
    For $|u|>T$, we use isometry and the bound
    $\|\delta A_a\|,\|\delta_\Lambda A_a\|\le 2J_\Phi|B_a|\|A_a\|$.
    Integrating over the two time ranges gives
    \begin{align}
        \|\tau_s(L_a)-\tau_s^\Lambda(L_a^\Lambda)\|
        &\le K\|A_a\|\left(\|f_a\|_1 e^{-\mu d/2}+\int_{|u|>T}|f_a(u)|\,du\right),\label{eq:evolvedJumpError}\\
        \left\|\frac{d}{ds}\bigl[\tau_s(L_a)-\tau_s^\Lambda(L_a^\Lambda)\bigr]\right\|
        &\le K\|A_a\|\left(\|f_a\|_1 e^{-\mu d/2}+\int_{|u|>T}|f_a(u)|\,du\right),\label{eq:evolvedJumpDerivativeError}
    \end{align}
    where $K$ depends only on $\Phi$ and $|B_a|$. For $d\le r_\Phi$, both bounds follow
    by using the tail estimate for all $u$ and increasing $K$, since $e^{-\mu d/2}\ge e^{-\mu r_\Phi/2}$.

    For $t\le T$, we combine the uniform bounds above with \eqref{eq:evolvedJumpError} and \eqref{eq:evolvedJumpDerivativeError}
    throughout the inner integral in \eqref{eq:coherentErrorSplit}.
    For $t>T$, we apply the triangle inequality to both differences and use only the uniform bounds.
    In both cases, the inner integral contributes a factor $2t$. Since $t g_\beta(t)\le C_\beta e^{-\pi t/\beta}$,
    the integral over $t>T$ gains a factor $e^{-\pi T/\beta}=e^{-\pi d/(4\beta v_{\rm LR})}$.
    Combining this with the factor $e^{-\mu d/2}$ in both bounds gives \eqref{eq:finiteCoherentApproximation}.
\end{proof}

\cref{prop:infiniteSingleDB} and \cref{lem:finiteJumpApproximation} establish that any restricted KMS state is almost stationary under the bulk terms of the Lindbladian.
The proof idea is to consider an observable that distinguishes the KMS states far from the boundary.
By dissipative Lieb--Robinson bounds, its evolution can be restricted to a neighbourhood of its support, i.e., to the generators which leave the KMS states invariant.
Simply restricting the different KMS states then yields different initial states for which the given observable's expectations stay constant until the light cone reaches the boundary.
For exponentially decaying filters, an interpretation is that ballistic transport is necessary for mixing.

We define two types of truncations of Lindbladians from the generators introduced above. The superscript gives the domain for the automorphism group used within the definition of the coherent and jump operators.
The subscript defines the set of sites from which we pick the self-adjoint $A_a$.
Write $\calL_a$ for the single-coupling generator in \eqref{eq:infiniteSingleGenerator} and omit the superscript when $\Lambda_2=\Z^D$.

\begin{equation}\label{eq:restrictedGenerator}
    \calL_{\Lambda_1}^{\Lambda_2}:=\sum_{a\in S^{\Lambda_1}}\calL_a^{\Lambda_2},
    \qquad \calL_{\Lambda_1}:=\sum_{a\in S^{\Lambda_1}}\calL_a,
    \qquad \Lambda_1\subseteq\Lambda_2\subseteq\Z^D.
\end{equation}
\begin{equation}\label{eq:localFilteredGenerator}
    \begin{aligned}
        \calL_x^{\Lambda_2}&:=\sum_{s\in S}\calL_{(x,s)}^{\Lambda_2},\\
        (\calL_a^{\Lambda_2})^\dagger[O]&:=i[G_a^{\Lambda_2},O]+(L_a^{\Lambda_2})^\dagger O L_a^{\Lambda_2}
        -\tfrac12\{(L_a^{\Lambda_2})^\dagger L_a^{\Lambda_2},O\}.
    \end{aligned}
\end{equation}

\noindent\begin{minipage}{\linewidth}
\begin{theorem}\label{thm:linearMixingKMS}
    Let $\Phi$ be a translation-invariant finite-range interaction on $\Z^D$ admitting at least two distinct $\beta$-KMS states at some $\beta>0$.
    For $\Lambda=[-L,L]^D$, let $\calL_\Lambda^\Lambda$ be the Gibbs sampler constructed above, with a unique stationary state $\rho_\Lambda$.
    There is an $\eps\in(0,1)$, independent of $L$, for which the following bounds hold for all sufficiently large $L$.
    \begin{itemize}
        \item If $\sup_a|f_a(t)|\le M e^{-\kappa|t|}$ for some $M,\kappa>0$, then there is a $C>0$ such that
        \begin{equation}\label{eq:linearMixingBound}
            t_{\mathrm{mix},\eps}(\calL_\Lambda^\Lambda)\ge C L.
        \end{equation}
        \item If $\sup_a|f_a(t)|\le M_m(1+|t|)^{-m}$ for every $m\in\N$, then, for every $0<\eta<1$, there is a $C_\eta>0$ such that
        \begin{equation}\label{eq:almostLinearMixingBound}
            t_{\mathrm{mix},\eps}(\calL_\Lambda^\Lambda)\ge C_\eta L^{1-\eta}.
        \end{equation}
    \end{itemize}
\end{theorem}
\end{minipage}\par
\begin{remark}
   The above decay assumptions cover the filter choices considered for efficiently implementable Gibbs samplers satisfying KMS detailed balance in \cite{ding2025}. Gaussian weighting functions without a frequency cutoff satisfy the first assumption, whereas compactly supported Gevrey weighting functions yield stretched-exponential decay and hence satisfy the second assumption.
\end{remark}
\begin{proof}
        Denote by $\omega_1$ and $\omega_2$ two distinct KMS states and fix a local observable $O$ with $\|O\|=1$ and $\omega_1(O)\ne\omega_2(O)$. Take $L$ sufficiently large that $\supp(O)\subset\Lambda$.
For $j=1,2$, let $\sigma_{j,\Lambda}$ be the density matrix representing the restriction of $\omega_j$ to $\cA_\Lambda$.

We start by removing a boundary from the system.
\begin{equation}\label{eq:halfBoxNotation}
    \begin{gathered}
        \Lambda_{L/2}:=[-L/2,L/2]^D,\qquad A:=\supp(O)\subseteq\Lambda_{L/2},\qquad t\ge0,\\
        \calL_{L/2}^\Lambda:=\calL_{\Lambda_{L/2}}^\Lambda,\qquad
        \calL_{L/2}:=\calL_{\Lambda_{L/2}}.
    \end{gathered}
\end{equation}
Within this restricted region, the dynamics generated by the Lindbladians defined in terms of $\tau^\Lambda$ and $\tau$ are almost identical:
\begin{equation}\label{eq:halfBoxFilterError}
    \begin{aligned}
        &\left\|e^{t(\calL_{L/2}^\Lambda)^\dagger}[O]
               -e^{t\calL_{L/2}^\dagger}[O]\right\|\\
        &\quad\le t\|O\|\sum_{x\in\Lambda_{L/2}}
            \left\|(\calL_x^\Lambda)^\dagger-\calL_x^\dagger\right\|_{\rm cb}\\
        &\quad\le 2t\|O\|\sum_{a\in S^{\Lambda_{L/2}}}
            \left(\|G_a^\Lambda-G_a\|
            +(\|L_a^\Lambda\|+\|L_a\|)\|L_a^\Lambda-L_a\|\right)\\
        &\quad\overset{\mathrm{Lem.}\,\ref{lem:finiteJumpApproximation}}{\le}
            C_N t\|O\|\,|\Lambda_{L/2}|\,(1+L)^{-N},\qquad N\in\mathbb N.
    \end{aligned}
\end{equation}

By Lemma~\ref{lem:finiteJumpApproximation}, the generators $\calL_\Lambda^\Lambda$ are quasi-local with exponential or superpolynomial decay, so the corresponding Lieb--Robinson bound in Theorem~\ref{thm:volumeLR} with $d(A,\Lambda_{L/2}^c)=L/2-O(1)$ gives, for every $N\in\N$,
\begin{equation}\label{eq:halfBoxLR}
    \begin{aligned}
        E_L(t)&:=\left\|e^{t(\calL_{L/2}^\Lambda)^\dagger}[O]
              -e^{t(\calL_\Lambda^\Lambda)^\dagger}[O]\right\|\\
        &\le\begin{cases}
            C_O e^{-\mu(L/2-v_{\rm LR}t)}, & \text{exponential decay},\\
            C_{\eta,N,O}(1+L)^{-N}, & \text{superpolynomial decay},\quad t\le c_{\eta,N} L^{1-\eta},\quad 0<\eta<1.
        \end{cases}
    \end{aligned}
\end{equation}

We combine these bounds using the stationarity of $\omega_1$ and $\omega_2$ under the infinite-system dynamics.
\begin{equation}\label{eq:kmsTraceDistance}
    \begin{aligned}
        &\|e^{t\calL_\Lambda^\Lambda}[\sigma_{1,\Lambda}]-e^{t\calL_\Lambda^\Lambda}[\sigma_{2,\Lambda}]\|_1\\
        &\quad\ge
        \left|\Tr\!\left[(\sigma_{1,\Lambda}-\sigma_{2,\Lambda})e^{t(\calL_\Lambda^\Lambda)^\dagger}[O]\right]\right|\\
        &\quad=\left|(\omega_1-\omega_2)\!\left(e^{t(\calL_\Lambda^\Lambda)^\dagger}[O]\right)\right|\\
        &\quad\overset{\eqref{eq:halfBoxLR}}{\ge}
        \left|(\omega_1-\omega_2)\!\left(e^{t(\calL_{L/2}^\Lambda)^\dagger}[O]\right)\right|
        -2E_L(t)\\
        &\quad\overset{\eqref{eq:halfBoxFilterError}}{\ge}
        \left|(\omega_1-\omega_2)\!\left(e^{t\calL_{L/2}^\dagger}[O]\right)\right|
        -2E_L(t)-2C_N t|\Lambda_{L/2}|(1+L)^{-N}\\
        &\quad\overset{\mathrm{Prop.}\,\ref{prop:infiniteSingleDB}}{=}
        \left|\omega_1(O)-\omega_2(O)\right|
        -2E_L(t)-2C_N t|\Lambda_{L/2}|(1+L)^{-N}.
    \end{aligned}
\end{equation}
Set $\eps=|\omega_1(O)-\omega_2(O)|/3$ and fix $N>D+1$. In the first case, take $t=CL$ with $0<C<(2v_{\rm LR})^{-1}$, and in the second, take $t=c_{\eta,N} L^{1-\eta}$ for $0<\eta<1$. In both cases, $E_L(t)=o(1)$ and $t|\Lambda_{L/2}|(1+L)^{-N}=o(1)$. Thus \eqref{eq:kmsTraceDistance} gives
\begin{equation}
    \|e^{t\calL_\Lambda^\Lambda}[\sigma_{1,\Lambda}]-e^{t\calL_\Lambda^\Lambda}[\sigma_{2,\Lambda}]\|_1
    \ge 3\eps-o(1)>2\eps
\end{equation}
for all sufficiently large $L$. By the triangle inequality, at least one of the two states is still more than $\eps$ from $\rho_\Lambda$ in trace norm, proving both bounds.
\end{proof}

\section*{Acknowledgments}
We would like to thank Joao Basso, Thiago Bergamaschi, Bobak Kiani, Isaac Kim, Bruno Nachtergaele, Pablo Sala, and Alexander Zlokapa
for helpful discussions. 
We would also like to thank IPAM for the New Frontiers in Quantum Algorithms for Open Quantum Systems workshop, where this project was initially conceived, and the Simons Institute Quantum Summer Cluster program for providing opportunities to further develop this work.
SOS would like to thank the Isaac Newton Institute for Mathematical Sciences, Cambridge, for support and hospitality during the programme Mathematics of many-body entanglement, where work on this paper was undertaken. This work was supported by EPSRC grant EP/Z000580/1. SOS acknowledges support from NSF under award number PHY-2337931.

\section*{AI statement}
The main ideas and full proof strategy of this paper have been developed by the authors before obtaining significant help of AI, and the exposition has been written by the authors. Appendix A is fully AI-generated and was reviewed for correctness by the authors. LLMs including Claude Fable 5.2 and ChatGPT Astra 6-6.3 were used for editing and proofs or improvements of minor Lemmas.
\printbibliography

\appendix

\clearpage
\section{Clustering in extremal states at low temperature---Details of the example}\label{app:BKU}
\begingroup
\def\cY{\mathcal Y}
\def\cS{\mathcal S}
\def\cC{\mathcal C}
\def\CC{\mathfrak C}
\def\YY{\mathfrak Y}
\def\TT{\mathbb T}
\def\bt{\widetilde\beta}
\def\Int{\operatorname{Int}}
\def\dist{\operatorname{dist}}

Borgs, Koteck\'y and Ueltschi (BKU) prove in Theorem~2.1(iii)
\cite[(2.27)]{BKU} that correlations decay exponentially
with an unspecified observable-dependent constant. A direct inspection of the proof easily yields an exponential prefactor in the size of the support. However, throughout their paper, the authors assume connectedness of said support.
A trivial solution is to add artificial sites to the support to make it connected, which is insufficient for our application, as we consider supports with distant support components. In this appendix, we explain the necessary modifications to overcome this assumption.

Note also that we provide additional details on the cancellation arguments needed for the decay of correlations. While \cite{BKU} provides all the necessary setup for the cluster expansion and proves bounds on the weights, which are the main technical advance needed for results such as decay of correlations, the actual (then standard) argument that proves the decay of correlations is omitted.
We include the details of this argument.

Note that this appendix is not self-contained, and we refer to \cite{BKU} for an explanation of the techniques. We consider their setup and definitions assumed and only provide the modifications needed.

After recalling the statement in Section~\ref{sec:bku-statement}, in Section~\ref{sec:bku-setup} we provide the setup and modified definitions, including expressions for expectations of observables whose support splits into multiple components. In Section~\ref{sec:bku-proof}, we prove the statement by identifying cancellations in the correlation functions and bounding the weights in the remainder.

\subsection{Quantitative clustering in stable phases}\label{sec:bku-statement}

The goal is a prefactor depending on the operator norms and the numbers
of support sites, without dependence on the separations between
components of either support. We use
\begin{equation}
 a_q=\bt(\operatorname{Re}f_q-f_0),\qquad
 f_0=\min_m\operatorname{Re}f_m,
 \qquad\text{\cite[(5.14)--(5.15)]{BKU}}.
\end{equation}
Thus a \emph{stable phase} $q$ means $a_q=0$. The free energies $f_q$
here are those of BKU's truncated models. Stability identifies the
truncated and untruncated quantities by Lemma~5.1(ii) and (iii) \cite[p.~431]{BKU}.

Here $d$ is the spatial dimension, $r$ the number of periodic reference
ground states, $R_0$ the classical interaction radius, and $S$ the finite
set of one-site spin values. The constant $\gamma$ is a common lower
bound on the Peierls exponent derived in Lemma~\ref{lem:activities}.
Proposition~\ref{prop:parameters} relates it to temperature and quantum decay.

\begin{proposition}[Quantitative clustering]\label{prop:claim}
Assume the classical hypotheses of Theorem~2.1 in \cite[p.~417]{BKU}. Let the thresholds
$\beta_0,\gamma_Q$ satisfy the BKU requirements and the positivity
condition of Proposition~\ref{prop:parameters}. Such finite choices exist.
For every
quantum perturbation satisfying BKU's hypotheses with the weighted norm
evaluated at this $\gamma_Q$, every $\beta\ge\beta_0$, and every coupling
$\lambda\in\mathbb R$ satisfying
\cite[(2.23)]{BKU}, fix a stable phase $q$, with $a_q=0$.
Then there are $b>0$, $c<\infty$ and $K<\infty$, independent of the
observables, such that
\begin{equation}\label{eq:claim}
 \left|\langle\Psi\Phi\rangle_q-
             \langle\Psi\rangle_q\langle\Phi\rangle_q\right|
 \le K\|\Psi\|\|\Phi\|
 e^{c(|\supp\Psi|+|\supp\Phi|)}
 e^{-b\dist_\infty(\supp\Psi,\supp\Phi)}.
\end{equation}
The bounded local operators $\Psi,\Phi$ may have disconnected supports
and need not factor across their components. The finite-volume estimate
is uniform in rectangular boxes containing the two supports.
The constants may depend on $d,r,R_0,|S|$ and the chosen
$\gamma$ and are uniform for $\beta\ge\beta_0$.
\end{proposition}

Empty support means a scalar operator, whose covariance is zero; we
exclude that trivial case below. We first prove the estimate for
\emph{product observables}
\begin{equation}
 \Psi=\bigotimes_{x\in\supp\Psi}\Psi_x,\qquad
 \Phi=\bigotimes_{x\in\supp\Phi}\Phi_x,
\end{equation}
where $\Psi_x,\Phi_x$ are one-site operators, initially with disjoint
supports. This lets us assign the inserted factors to individual
marked contours and use BKU's reduced-trace factorization.
Lemma~\ref{lem:general} removes the product assumption by a matrix-unit
expansion. Prescribed support sets and
their marks are retained even when some one-site factors are identities.
No translation invariance of the selected phase is assumed.

\subsection{Modified contours and source activities}\label{sec:bku-setup}

\subsubsection{Observable insertions and marked cubes}\label{sec:marks}

We need to identify precisely which part of a microscopic configuration
is forced into the contour support by an observable. The unchanged
starting point is
\begin{equation}\label{eq:trace}
 Z_{q,\Lambda}^{O}
 =\sum_{\Sigma_1,\ldots,\Sigma_M}
 \Tr_{\mathcal H_\Lambda}\!\left[O\prod_{t=1}^M K(\Sigma_t)\right],
 \qquad\text{\cite[(6.2)--(6.3)]{BKU}}.
\end{equation}
The product is in the paper's time order. Here
$\Sigma_t=(B^{(t)},s^{(t)}_{\Lambda\setminus B^{(t)}})$ is the slice
configuration in \cite[(3.22)--(3.23)]{BKU}. Its operator is
\begin{equation}\label{eq:slice}
 \begin{aligned}
 K(\Sigma_t)={}&
 \exp\!\left[-\bt\sum_{x\in\Lambda\setminus\overline B^{(t)}}
                \Phi_x(s^{(t)}_{U(x)})\right]\\
 &\times\left(
 |s^{(t)}_{\Lambda\setminus B^{(t)}}\rangle
 \langle s^{(t)}_{\Lambda\setminus B^{(t)}}|
 \otimes T_{B^{(t)}}(s^{(t)}_{\partial B^{(t)}})\right).
 \end{aligned}
\end{equation}
The operator $T_B(s_{\partial B})$ is the resummed Duhamel operator
in \cite[(3.19)--(3.20)]{BKU}. It need not be diagonal. The rank-one factor fixes
the classical sites of that slice; the sets $B^{(t)}$ can change with $t$.
For the inherited neighborhood notation, $U(x)$ is defined after
\cite[(2.1)]{BKU}. In the physical box $\Lambda$, the energy
centres in $\overline B$ are $\{x\in\Lambda:U(x)\cap B\ne\varnothing\}$
by \cite[(2.14)--(2.17), (3.13)]{BKU}.
Each $\Phi_x$ uses the full $U(x)$, with exterior spins fixed by the
boundary condition. Likewise, $\partial B$ is the outside
$2R_0$-neighborhood of $B$ in \cite[(3.21)]{BKU}.
Also $\bt=\beta/M$ by \cite[(3.4)]{BKU}.
We use the paper's periodic cube slab
$\TT_\Lambda=\bigcup_{x\in\Lambda,\,1\le t\le M}C(x,t)$ and its
infinite-spatial counterpart $\TT$, from
\cite[(3.27)--(3.29), (3.34)--(3.35)]{BKU}.

BKU's prescribed set is
\begin{equation}\label{eq:original-mark}
 \cS(O)=\bigcup_{x\in\supp O}C(x,1),
 \qquad\text{\cite[(6.4)]{BKU}}.
\end{equation}
We explicitly use a bounded spatial enlargement to protect the
ground-state labels at the trace boundary where $O$ is inserted. Set
\begin{equation}\label{eq:marks}
 A_O^+=\{y\in\Lambda:\dist_\infty(y,\supp O)\le R_0\},
 \qquad \cS_O^+=\bigcup_{y\in A_O^+}C(y,1).
\end{equation}
The unit cubes $C(y,1)\subset\cS_O^+$ are the \emph{marked cubes} for
$O$. A mark forces inclusion in the contour support; it does not assert
that the cube is genuinely excited. This replaces the set in \cite[(6.4)]{BKU} by
$\cS_O^+$, not by a connected hull. In particular,
\begin{equation}\label{eq:mark-cost}
 |\cS_O^+|\le (2R_0+1)^d|\supp O|.
\end{equation}
We fix a rectangular lattice box $\Lambda$ containing the
observable supports. For each $x\in\supp O$, its marking neighbourhood
is the intersection of two boxes and hence is connected and contains $x$.

The purpose of this enlargement is local. Across the insertion, the
trace identifies the two spin configurations outside $\supp O$.
If $C(y,1)$ is unmarked, then $U(y)\cap\supp O=\varnothing$.
Consequently, when both neighboring cubes at the periodic time boundary
are unexcited, their entire classical neighborhoods agree, and they
carry the same phase label under BKU's neighborhood-label rule.

At the spatial boundary, we use the finite-volume contour representation
\cite[(3.36)]{BKU}, in which the spatially unbounded complementary
region carries the imposed boundary phase $q$, as specified just before
\cite[(5.1)]{BKU}.
For an unmarked, unexcited boundary cube $C(y,t)$,
copy its classical patch on $U(y)\cap\Lambda$ into a static
configuration with $B^{(s)}=\varnothing$ at every time $s$ and
$g^{(q)}$ everywhere else. This ordinary configuration has positive
classical weight and preserves the full patch on $U(y)$. An outward
ray from the cube centre puts it in the unbounded component. Exterior
matching gives it label $q$, so the original patch on $U(y)$ agrees
with $g^{(q)}$.

For a microscopic configuration $\sigma$, retain the paper's notation
\begin{equation}
 D(\sigma)=\bigcup_{\substack{x\in\Lambda,\ 1\le t\le M\\
                        C(x,t)\text{ genuinely excited}}}C(x,t).
\end{equation}
Thus $D(\sigma)$ is the \emph{excited region}, using the neighborhood
test following \cite[(3.29)]{BKU}. Define
\begin{equation}\label{eq:components}
 \cC_{\Psi,\Phi}(\sigma)
 =\operatorname{Comp}\bigl(D(\sigma)\cup\cS_\Psi^+\cup\cS_\Phi^+\bigr).
\end{equation}
The elements $C\in\cC_{\Psi,\Phi}(\sigma)$ are its \emph{connected
components}, in the topology of the closed cubes with periodic time.
For a single insertion, use $D(\sigma)\cup\cS_O^+$ in the same definition.
Each pair $Y=(C,\alpha_C)$ is a \emph{contour}, with support $C$ and
the face labels $\alpha_C$ determined by $\sigma$, as in
\cite[p.~423]{BKU}. For $O\in\{\Psi,\Phi\}$, define
\begin{equation}
 \mathcal M_O(\sigma)=
 \{(C,\alpha_C):C\in\cC_{\Psi,\Phi}(\sigma),\quad
                  C\cap\cS_O^+\text{ contains a marked cube}\}.
\end{equation}
The members $Y\in\mathcal M_O(\sigma)$ are the \emph{marked contours}
of $O$. There can be several marked contours for one observable, and a
marked contour can contain marks of both observables.

\subsubsection{Contour sums and source collections}

Our next goal is to sum all configurations with prescribed marked contours
while retaining every contour that separates an insertion from the
exterior. First, recall exactly what is being changed. With BKU's
connected-support convention, the sums in \cite[(6.5)--(6.7)]{BKU} read
\begin{equation}\label{eq:old-physical}
 \begin{aligned}
 Z_q^O(V)&=\sum_{\substack{\{Y_O,Y_1,\ldots,Y_k\}\text{ compatible, matching}\\
                       \text{external labels }q,\ \supp Y_O\supset\cS(O)}}
 \rho_O(Y_O)\prod_{i=1}^k\rho(Y_i)
 \prod_{a=1}^r e^{-\bt e_a|W_a|},\\
 \rho_O(Y_O)&=\sum_{\sigma\to Y_O}\omega_O(\sigma,\alpha).
 \end{aligned}
\end{equation}
Here $W_a$ is the union of complementary cubes in phase $a$.
The second formula is the reduced weight defined in \cite[(6.6)]{BKU}.

For an individual contour $Y$ and a contour collection $\cY$, put
\begin{equation}\label{eq:filled}
 V(Y)=\supp Y\cup\Int Y,\qquad
 V(\cY)=\bigcup_{Y\in\cY}V(Y),\qquad
 \supp\cY=\bigcup_{Y\in\cY}\supp Y.
\end{equation}
These are the \emph{filled regions} $V(Y)$ and $V(\cY)$ and the
\emph{collection support} $\supp\cY$. The interiors $\Int Y$ are the
spatially bounded complementary components, as in Section~5 of \cite[p.~429]{BKU}.

For comparison, the original collection defined before \cite[(6.9)]{BKU} is
\begin{equation}\label{eq:old-collection}
 \cY_O^{\mathrm{BKU}}
 =\{Y_O\}\cup\{Y:\Int Y\supset\cS(O)\}.
\end{equation}
Every enclosing contour in \eqref{eq:old-collection} encloses the whole
connected marked set. With several marked contours, this would omit contours
surrounding only some of them. For a fixed configuration $\sigma$, let
$Y$ range over the contours $(C,\alpha_C)$ with
$C\in\cC_{\Psi,\Phi}(\sigma)$, and define instead
\begin{equation}\label{eq:collections}
 \cY_\Psi=\{Y:\exists C\subset\cS_\Psi^+\text{ with }C\subset V(Y)\},
 \qquad
 \cY_\Phi=\{Y:\exists C\subset\cS_\Phi^+\text{ with }C\subset V(Y)\}.
\end{equation}
The cubes $C$ in \eqref{eq:collections} are elementary marked cubes.
We call $\cY_\Psi,\cY_\Phi$ the \emph{source collections}. Each contains
all its marked contours and every contour enclosing at least one marked contour.

The next fact is the geometric reason that separate source collections
can be assigned separate weights.
\begin{lemma}[Separation of source collections]\label{lem:separate}
For a fixed configuration $\sigma$, let $\cY_\Psi,\cY_\Phi$ be the
resulting source collections in \eqref{eq:collections}. Then
\begin{equation}
 \cY_\Psi\cap\cY_\Phi=\varnothing
 \quad\Longrightarrow\quad
 V(\cY_\Psi)\cap V(\cY_\Phi)=\varnothing.
\end{equation}
\end{lemma}
\begin{proof}
Distinct contours of $\sigma$ have disjoint connected supports by
\eqref{eq:components}. In dimension $d\ge2$, their filled regions are
disjoint, or one contour is inside the other
(the nesting used in Section~5 of \cite[p.~429]{BKU}). If
$Y\in\cY_\Psi$, $Y'\in\cY_\Phi$, and their filled regions meet, suppose,
for example, that $\supp Y\subset\Int Y'$. Then $V(Y)\subset\Int Y'$.
The marked cube of $\Psi$ in $V(Y)$ is therefore also in $V(Y')$,
so $Y'\in\cY_\Psi\cap\cY_\Phi$, a contradiction. The reverse nesting
is identical. This uses connectedness of individual contour supports,
not connectedness of the observable supports.
\end{proof}
\subsubsection{Reduced source activities}

We now assign the one-site factors of $O$ to their marked contours,
define each contour's reduced weight as in \cite[(6.6)]{BKU}, and multiply
these weights as in \cite[(6.9)]{BKU}. This will give the source activity used in
the partition-function resummation.
Fix a source collection $\cY$ as in \eqref{eq:collections}, or the
union $\cY_\Psi\cup\cY_\Phi$ for a joint insertion. To extend
configurations outside $\supp\cY$, the contour labels must specify
one reference state in each complementary region. We impose the
conditions stated before \cite[(5.1)]{BKU}, also used in
\cite[(6.7)]{BKU}. First, require
\begin{equation}
 \supp Y\cap\supp Y'=\varnothing
 \qquad(Y,Y'\in\cY,\ Y\ne Y').
\end{equation}
This is \emph{pairwise compatibility} of the contours in $\cY$.
For each connected component $W$ of $\TT\setminus\supp\cY$, require
a common label $a(W)\in\{1,\ldots,r\}$ on every contour face bounding
$W$. This is the \emph{matching} condition on $\cY$. Write $W_\infty$
for the unique spatially unbounded component; the requirement
$a(W_\infty)=q$ specifies the \emph{external phase} $q$.

For a product observable $O=\bigotimes_{x\in A}O_x$ on its prescribed
spatial support $A$, use the corresponding marked set $\cS^+$:
\begin{equation}
 (O,\cS^+)=(\Psi,\cS_\Psi^+),\quad
 (\Phi,\cS_\Phi^+),\quad
 (\Psi\Phi,\cS_\Psi^+\cup\cS_\Phi^+).
\end{equation}
For each $Y\in\cY$, set
\begin{equation}\label{eq:assigned-insertion}
 \begin{aligned}
 A_Y&=\{x\in A:C(x,1)\subset\supp Y\},
 & O_Y&=\bigotimes_{x\in A_Y}O_x,\\
 \cS_Y^+&=\cS^+\cap\supp Y,
 & \mathcal M&=\{Y\in\cY:\cS_Y^+\ne\varnothing\}.
 \end{aligned}
\end{equation}
Here $A_Y$ is the set of assigned sites, $O_Y$ their assigned insertion,
and $\cS_Y^+$ the assigned marked cubes. The marked contours are
$Y\in\mathcal M$. The sets $A_Y$ partition $A$; the connected marking
neighborhood of each assigned site belongs to the same contour.
If $A_Y=\varnothing$, take $O_Y=\one$. All cubes in $\cS_Y^+$ remain
marked, including those where the insertion acts as the identity.
This prescribed marking is implicit in the activity notation.

For a marked contour $Y$, let $m$ be its exterior label. Extend a
field $\sigma_Y$ on $\supp Y$ to each complementary region by its
prescribed reference state, using $g^{(m)}$ outside $\Lambda$.
Denote the extended field by $\sigma$ and set
\begin{equation}
 \mathcal A_\Lambda(Y;\cS_Y^+)=
 \{\sigma_Y:D(\sigma)\cup\cS_Y^+=\supp Y,\
                   \text{complementary labels as prescribed by }Y\}.
\end{equation}
These are the \emph{admissible configurations}
$\sigma_Y\in\mathcal A_\Lambda(Y;\cS_Y^+)$, following the explanation after
\cite[(4.2)]{BKU}, with the marked cubes exempted from the
excitation requirement. As in \cite[(3.28)]{BKU}, reconstruct
$\Sigma_t[\sigma]$ by $B^{(t)}=\{x:\sigma(x,t)=0\}$ and
$s_x^{(t)}=\sigma(x,t)$ for $x\notin B^{(t)}$.

Let $W_a(Y)$ be the complementary cubes in $\TT_\Lambda\setminus\supp Y$
labelled $a$. Write $K_{m,\Lambda}$ for the slice operator
\eqref{eq:slice} with exterior spins $g^{(m)}$. The single-contour
version of \cite[(6.6)]{BKU} in the physical box is
\begin{equation}\label{eq:rho-explicit}
 \begin{aligned}
 \omega_{O_Y}(\sigma_Y;Y)
 &:=e^{\bt\sum_a e_a|W_a(Y)|}
       \Tr_{\mathcal H_\Lambda}\!\left[(O_Y\otimes\one)
                      \prod_{t=1}^M K_{m,\Lambda}(\Sigma_t[\sigma])\right],\\
 \rho_{O_Y}(Y)
 &:=\sum_{\sigma_Y\in\mathcal A_\Lambda(Y;\cS_Y^+)}
                                  \omega_{O_Y}(\sigma_Y;Y).
 \end{aligned}
\end{equation}
The prefactor removes the ground-state factors of these complementary
cubes by \cite[(3.31)]{BKU}. For an unmarked contour, the same
prescription with empty marks and the identity insertion gives
$\rho(Y)$ of \cite[(4.2)]{BKU}. We suppress the fixed $\Lambda$ in both
activities. A contour meeting the wall can have a box-dependent weight.

The original product \cite[(6.9)]{BKU} and its replacement are
\begin{align}
 \rho_O^{\mathrm{BKU}}(\cY_O^{\mathrm{BKU}})
 &=\rho_O(Y_O)
   \prod_{Y\in\cY_O^{\mathrm{BKU}}\setminus\{Y_O\}}\rho(Y),
   \label{eq:old-rho-product}\\
 \rho_O(\cY)
 &:=\prod_{Y\in\mathcal M}\rho_{O_Y}(Y)
       \prod_{Y\in\cY\setminus\mathcal M}\rho(Y).
   \label{eq:rho-product}
\end{align}
The product assumption makes this the actual reduced weight of the source
collection: the slice factorization \cite[(3.24)]{BKU} and
the reduced-trace factorization \cite[(3.33)]{BKU} apply with
the assigned insertions $O_Y$. Summing the independent admissible
fields $\sigma_Y$ then gives \eqref{eq:rho-product}. Moreover,
\begin{equation}\label{eq:assigned-norms}
 \prod_{Y\in\mathcal M}\|O_Y\|=\prod_{x\in A}\|O_x\|=\|O\|.
\end{equation}

For completeness, the replacement of \cite[(6.5)--(6.7)]{BKU} is therefore
\begin{equation}\label{eq:new-physical}
 Z_q^O(V)=
 \sum_{\substack{\mathcal F\text{ compatible, matching; external phase }q\\
                  V(\mathcal F)\subset V,\ \cS^+\subset\supp\mathcal F}}
 \left[\prod_{Y\in\mathcal M}\rho_{O_Y}(Y)\right]
 \left[\prod_{Y\in\mathcal F\setminus\mathcal M}\rho(Y)\right]
 \prod_a e^{-\bt e_a|W_a|}.
\end{equation}
$V\subset\TT_\Lambda$ restricts the allowed filled regions, as in
\cite[(5.1)]{BKU}. The physical trace is the case $V=\TT_\Lambda$.
Here $\mathcal F$ is the full contour family, $\mathcal M$ and $O_Y$
are defined by \eqref{eq:assigned-insertion} with $\mathcal F$ in
place of $\cY$, and $W_a$ is its complementary region in phase $a$.
Thus every marked contour has its own insertion weight, while the
unmarked weights and complementary ground-state factors are unchanged.

If $\cY=\cY_\Psi\cup\cY_\Phi$ and their filled regions are disjoint,
\begin{equation}\label{eq:rho-factor}
 \rho_{\Psi\Phi}(\cY)=\rho_\Psi(\cY_\Psi)\rho_\Phi(\cY_\Phi).
\end{equation}
Indeed, \eqref{eq:rho-product} splits into the two products: no contour
belongs to both collections, and each assigned insertion belongs to
the corresponding observable.

To sum contours inside the source collection, set
\begin{equation}
 \Int_a\cY=\text{the union of finite components of }
             \TT\setminus\supp\cY\text{ labelled }a.
\end{equation}
These are the \emph{labelled collection interiors} $\Int_a\cY$ of
\cite[(6.10)]{BKU}. They contain no marked cube, since all marks belong to
$\supp\cY$. The original and replacement formulas are
\begin{align}
 K_{q,O}^{\mathrm{BKU}}(\cY_O^{\mathrm{BKU}})
 &=\rho_O^{\mathrm{BKU}}(\cY_O^{\mathrm{BKU}})e^{\bt e_q|\supp\cY_O^{\mathrm{BKU}}|}
   \prod_a\frac{Z_a(\Int_a\cY_O^{\mathrm{BKU}})}
                  {Z_q(\Int_a\cY_O^{\mathrm{BKU}})},\label{eq:old-K}\\
 K_{q,O}(\cY)
 &:=\rho_O(\cY)e^{\bt e_q|\supp\cY|}
   \prod_a\frac{Z_a(\Int_a\cY)}{Z_q(\Int_a\cY)}.
   \label{eq:new-K}
\end{align}
Equation~\eqref{eq:old-K} reproduces the activity in \cite[(6.10)]{BKU}.
Equation~\eqref{eq:new-K} changes its source collection and reduced
weight, but not the interior partition-function ratios. The ordinary
activity remains
\begin{equation}\label{eq:ordinary-K}
 K_q(Y)=\rho(Y)e^{\bt e_q|Y|}
           \prod_a\frac{Z_a(\Int_aY)}{Z_q(\Int_aY)},
 \qquad\text{\cite[(5.3)]{BKU}}.
\end{equation}
The activities $\rho_O,\rho$ are the reduced microscopic weights;
$K_{q,O},K_q$ additionally include the interior resummation relative
to phase $q$.

\subsubsection{Rooted Mayer expansions}

We write the rooted Mayer expansions for the joint expectation
$\langle\Psi\Phi\rangle_{q,\Lambda}$ and for the individual expectations
$\langle\Psi\rangle_{q,\Lambda}$ and $\langle\Phi\rangle_{q,\Lambda}$.

An \emph{ordinary contour} $Y$ is a contour of BKU's unmodified
construction from $D(\sigma)$, without prescribed marked cubes,
with reduced weight $\rho(Y)$ from \cite[(4.2)]{BKU}.
It is a \emph{$q$-contour} if its exterior faces have label $q$.
Write
\begin{equation}
 \CC_q=\{Y:Y\text{ is an ordinary }q\text{-contour},\quad
                         V(Y)\subset\TT_\Lambda\}.
\end{equation}
Membership in $\CC_q$ is independent of the observable locations.
Avoidance of an insertion will be imposed when an ordinary contour
$Y$ is summed together with a source collection $\cY$.

For $O\in\{\Psi,\Phi,\Psi\Phi\}$, use the prescribed marked set
$\cS_O^+$, with $\cS_{\Psi\Phi}^+:=\cS_\Psi^+\cup\cS_\Phi^+$.
Let $\YY_O$ be the set of compatible, matching source collections
$\cY$ with external phase $q$, $V(\cY)\subset\TT_\Lambda$, and
\begin{equation}
 \cS_O^+\subset\supp\cY,
 \qquad
 \forall Y\in\cY\ \exists C\subset\cS_O^+:
                         C\subset V(Y).
\end{equation}
The cubes $C$ in this definition are elementary marked cubes.
These are precisely the requirements in \eqref{eq:collections}:
each constituent contour contains or encloses at least one mark.
Unmarked enclosing contours have weights $\rho(Y)$ in
\eqref{eq:rho-product}; their individual exterior labels need not
be $q$. For $O=\Psi\Phi$, the collection includes the source
contours of both observables, whether or not the two collections
in \eqref{eq:collections} share a contour. Set
\begin{equation}
 |\cY|:=|\supp\cY|=\sum_{Y\in\cY}|Y|.
\end{equation}
Thus $|\cY|$ counts support cubes, not contours.

The replacement of \cite[(6.11)]{BKU} is
\begin{equation}\label{eq:one-gas}
 Z^O_{q,\Lambda}=e^{-\bt e_q|\TT_\Lambda|}
 \sum_{\cY\in\YY_O}K_{q,O}(\cY)
 \sum_{\substack{\mathcal F\subset\CC_q\text{ pairwise compatible}\\
                 V(Y)\cap\supp\cY=\varnothing\ \forall Y\in\mathcal F}}
                 \prod_{Y\in\mathcal F}K_q(Y).
\end{equation}
The inner sum is over families $\mathcal F$ of pairwise
support-disjoint ordinary contours, including the empty family.
To obtain it, fix $\cY$ in \eqref{eq:new-physical}. Sum the
remaining physical contours in its labelled interiors into
$Z_a(\Int_a\cY)$ and rewrite the exterior sum by
\cite[(5.4)]{BKU}. Division by $Z_q(\Int_a\cY)$ gives
\eqref{eq:new-K}; the compensating ordinary $q$-contour sums
combine with the exterior sum to give \eqref{eq:one-gas}.
There are no insertions in those interiors. Ordinary contours in
the resummed gas can lie inside $\cY$, provided their filled
regions avoid $\supp\cY$, as the displayed restriction requires.
Matching remains a condition within $\cY$ but is no longer
required between the ordinary contours of $\mathcal F$.

Dividing by $Z_{q,\Lambda}$ gives BKU's rooted Mayer expansion.
To fix its combinatorial convention, for an ordered tuple
$\mathbf Y=(Y_1,\ldots,Y_n)\in\CC_q^n$, let
$G(\cY,\mathbf Y)$ be the graph with vertices $0,1,\ldots,n$.
The \emph{root} $0$ represents the entire source collection $\cY$.
Its edges are
\begin{equation}
 \begin{aligned}
 \{i,j\}\in E(G)&\ \Longleftrightarrow\
       \supp Y_i\cap\supp Y_j\ne\varnothing\quad(1\le i<j\le n),\\
 \{0,i\}\in E(G)&\ \Longleftrightarrow\
       V(Y_i)\cap\supp\cY\ne\varnothing\quad(1\le i\le n).
 \end{aligned}
\end{equation}
The \emph{connected Mayer coefficient} is
\begin{equation}\label{eq:phi}
 \phi_c(\cY,\mathbf Y)
 =\sum_{\substack{F\subset E(G(\cY,\mathbf Y))\\
                   (\{0,\ldots,n\},F)\text{ connected}}}
                  (-1)^{|F|},
 \qquad \phi_c(\cY)=1.
\end{equation}
It contains no factorial. Tuples may repeat a contour, with each
occurrence represented by a distinct vertex.

Just as in \cite[(6.12)]{BKU}, we now express the observable
expectation using the standard rooted Mayer expansion.
Our source collections $\YY_O$ and activities \eqref{eq:new-K}
replace the paper's connected-support sources; the ordinary
contour gas and Mayer coefficient are unchanged.
For $O\in\{\Psi,\Phi,\Psi\Phi\}$, this gives
\begin{equation}\label{eq:mayer}
 \langle O\rangle_{q,\Lambda}
 =\sum_{\cY\in\YY_O}K_{q,O}(\cY)
   \sum_{n\ge0}\frac1{n!}\sum_{\mathbf Y\in\CC_q^n}
           \phi_c(\cY,\mathbf Y)\prod_{i=1}^nK_q(Y_i).
\end{equation}
In particular, the product of the two one-observable expansions is
\begin{equation}\label{eq:product-mayer}
 \begin{aligned}
 &\langle\Psi\rangle_{q,\Lambda}\langle\Phi\rangle_{q,\Lambda}\\
 &=\sum_{\substack{\cY\in\YY_\Psi\\\mathcal Z\in\YY_\Phi}}
       K_{q,\Psi}(\cY)K_{q,\Phi}(\mathcal Z)
   \sum_{m,n\ge0}\frac1{m!n!}
   \sum_{\substack{\mathbf Y\in\CC_q^m\\\mathbf Z\in\CC_q^n}}
       \phi_c(\cY,\mathbf Y)\phi_c(\mathcal Z,\mathbf Z)
       \prod_{i=1}^mK_q(Y_i)\prod_{j=1}^nK_q(Z_j).
 \end{aligned}
\end{equation}
The absolute convergence needed for these expansions and the
subsequent rearrangements is established in
Proposition~\ref{prop:kp}.

\subsection{Proof of Proposition~\ref{prop:claim}}\label{sec:bku-proof}

We first match the terms that cancel when we subtract the product
expansion \eqref{eq:product-mayer} from the joint expansion
\eqref{eq:mayer} with $O=\Psi\Phi$. Each surviving term contains a
chain of contours spanning the separation of the enlarged supports.
The resulting lower bound on total contour size lets us extract
exponential decay in that separation from the weighted Mayer sum.

\subsubsection{Cancellation of separated terms}\label{sec:cancellation}

The root $0$ of \eqref{eq:mayer} combines all source contours into
one formal vertex. Its graph can therefore be connected even
when the contributions near $\Psi$ and $\Phi$ are independent.
Our goal is to identify those terms and match them with
\eqref{eq:product-mayer}.

To refer to the summands explicitly, define
\begin{equation}
 \mathcal T_O:=\bigsqcup_{n\ge0}(\YY_O\times\CC_q^n),
 \qquad T=(\cY,\mathbf Y)\in\mathcal T_O,
\end{equation}
and assign each \emph{rooted Mayer term} $T$ its weight and size
\begin{equation}\label{eq:term}
 w_O(T):=\frac{K_{q,O}(\cY)}{n!}
             \phi_c(\cY,\mathbf Y)\prod_{i=1}^nK_q(Y_i),
 \qquad
 L(T):=|\cY|+\sum_{i=1}^n|Y_i|.
\end{equation}
Repeated contour occurrences are counted repeatedly in $L(T)$.
In this notation, \eqref{eq:mayer} reads
\begin{equation}
 \langle O\rangle_{q,\Lambda}=\sum_{T\in\mathcal T_O}w_O(T).
\end{equation}

To distinguish the two sums being compared, write
\begin{equation}
 \begin{aligned}
 T_{\Psi\Phi}&=(\mathcal W,\mathbf U)\in\mathcal T_{\Psi\Phi}
       &&\text{for one term of }\langle\Psi\Phi\rangle_{q,\Lambda},\\
 (T_\Psi,T_\Phi)&=((\cY,\mathbf Y),(\mathcal Z,\mathbf Z))
       \in\mathcal T_\Psi\times\mathcal T_\Phi
       &&\text{for one term of }
          \langle\Psi\rangle_{q,\Lambda}\langle\Phi\rangle_{q,\Lambda}.
 \end{aligned}
\end{equation}
Thus a product term is a pair of complete rooted terms, each
with its own source collection and ordinary tuple.

We now test connections without identifying the two observable
sources. Define the \emph{geometric comparison graphs}
$H(T_{\Psi\Phi})$ and $H(T_\Psi,T_\Phi)$ by the same rule.
In either graph, the vertices are the individual source contours, the ordinary
contour occurrences, and two additional vertices $v_\Psi,v_\Phi$.
Two contour vertices $Y,Y'$ are joined when
$V(Y)\cap V(Y')\ne\varnothing$. A contour vertex $Y$ is joined
to $v_O$, for $O=\Psi,\Phi$, when
\begin{equation}
 \exists C\subset\cS_O^+:\quad C\subset V(Y),
\end{equation}
where $C$ is an elementary marked cube. Occurrences from different
factors of a product term remain distinct vertices. This graph
$H$ is only a geometric test; \eqref{eq:phi} still uses BKU's
graph $G$ and its original edges.

Let $\mathcal N\subset\mathcal T_{\Psi\Phi}$ be the joint terms
for which $H(T_{\Psi\Phi})$ has no path from $v_\Psi$ to $v_\Phi$,
and let $\mathcal N_\times\subset\mathcal T_\Psi\times\mathcal T_\Phi$
be the pairs for which $H(T_\Psi,T_\Phi)$ has no such path.
We call these the \emph{separated terms}. Write
\begin{equation}
 \mathcal R:=\mathcal T_{\Psi\Phi}\setminus\mathcal N,
 \qquad
 \mathcal R_\times:=(\mathcal T_\Psi\times\mathcal T_\Phi)
                                      \setminus\mathcal N_\times
\end{equation}
for the \emph{retained terms}, whose comparison graph does have
such a path.

\begin{lemma}[Cancellation of separated terms]\label{lem:cancel}
The separated contributions agree:
\begin{equation}\label{eq:cancel}
 \sum_{T_{\Psi\Phi}\in\mathcal N}w_{\Psi\Phi}(T_{\Psi\Phi})
 =\sum_{(T_\Psi,T_\Phi)\in\mathcal N_\times}
                  w_\Psi(T_\Psi)w_\Phi(T_\Phi).
\end{equation}
Consequently, the covariance is exactly
\begin{equation}\label{eq:connected-cov}
 \begin{aligned}
 &\langle\Psi\Phi\rangle_{q,\Lambda}
      -\langle\Psi\rangle_{q,\Lambda}\langle\Phi\rangle_{q,\Lambda}\\
 &=\sum_{T_{\Psi\Phi}\in\mathcal R}w_{\Psi\Phi}(T_{\Psi\Phi})
   -\sum_{(T_\Psi,T_\Phi)\in\mathcal R_\times}
                  w_\Psi(T_\Psi)w_\Phi(T_\Phi).
 \end{aligned}
\end{equation}
\end{lemma}
\begin{proof}
Terms with zero Mayer coefficient can be omitted. Start with a
single separated joint term
$T_{\Psi\Phi}=(\mathcal W,\mathbf U)\in\mathcal N$.
Each contour vertex of $H(T_{\Psi\Phi})$ is connected to at least
one of $v_\Psi,v_\Phi$: each source contour in $\mathcal W$
contains or encloses a mark, and each ordinary component of
$G(\mathcal W,\mathbf U)\setminus\{0\}$ meets the root. Such an
attachment is also a filled-region intersection with an individual
source contour. Since $T_{\Psi\Phi}$ is separated, these observations
split its contour occurrences uniquely into the two components of
$H(T_{\Psi\Phi})$ containing $v_\Psi$ and $v_\Phi$.

Split the source collection $\mathcal W$ accordingly into
$\cY,\mathcal Z$, and split the ordinary tuple $\mathbf U$ into
$\mathbf Y,\mathbf Z$, preserving their internal orders. The result is
\begin{equation}
 \mathcal W=\cY\sqcup\mathcal Z,\qquad
 T_\Psi=(\cY,\mathbf Y),\qquad T_\Phi=(\mathcal Z,\mathbf Z).
\end{equation}
The two groups have disjoint filled regions. Thus
$\cY\in\YY_\Psi$ and $\mathcal Z\in\YY_\Phi$: compatibility
and matching are inherited from $\mathcal W$, and neither group
can be enclosed by a contour of the other, so both exterior
labels are $q$. We have obtained a separated pair
$(T_\Psi,T_\Phi)\in\mathcal N_\times$ in the product expansion.
By \eqref{eq:rho-factor} and the separate interior partition-function
ratios, the source weight factors as
\begin{equation}\label{eq:source-factor}
 K_{q,\Psi\Phi}(\mathcal W)
                  =K_{q,\Psi}(\cY)K_{q,\Phi}(\mathcal Z).
\end{equation}

There are no ordinary incompatibility edges or root attachments
between the two groups. The joint Mayer graph $G(\mathcal W,\mathbf U)$ is obtained
from $G(\cY,\mathbf Y)$ and $G(\mathcal Z,\mathbf Z)$ by identifying
their root vertices, with no other identification or edge.
A spanning subgraph of this graph is connected if and only if
its restriction to each of the two graphs is connected.
The edge sets are disjoint, so the joint coefficient factors as
\begin{equation}\label{eq:phi-factor}
 \phi_c(\mathcal W,\mathbf U)
       =\phi_c(\cY,\mathbf Y)\phi_c(\mathcal Z,\mathbf Z).
\end{equation}

It remains to match the multiplicities and factorial prefactors
in the two sums. To do so, reverse the splitting: start with a separated product pair
$(T_\Psi,T_\Phi)\in\mathcal N_\times$.
Its source collections unite to form $\mathcal W=\cY\cup\mathcal Z\in\YY_{\Psi\Phi}$.
Each interleaving $\mathbf U$ of $\mathbf Y,\mathbf Z$, preserving
the order within each tuple, produces a joint term
$T_{\Psi\Phi}=(\mathcal W,\mathbf U)\in\mathcal N$.
Splitting recovers the original pair. Interleaving only relabels
the joint Mayer graph, so \eqref{eq:source-factor} and
\eqref{eq:phi-factor} hold for every interleaving.

For tuple lengths $m,n$, the $\binom{m+n}{m}$ interleavings
convert the joint factorial into the product factorials:
\begin{equation}\label{eq:factorials}
 \frac1{(m+n)!}\binom{m+n}{m}=\frac1{m!n!}.
\end{equation}
Repeated occurrences within either tuple cause no change: they
retain their ordered positions, and a contour occurring in both
factors would join the groups in $H(T_\Psi,T_\Phi)$ and so could
not belong to a separated pair.
Together, \eqref{eq:source-factor}, \eqref{eq:phi-factor}, and
\eqref{eq:factorials} prove \eqref{eq:cancel}. Subtracting the two
full expansions gives \eqref{eq:connected-cov}.
\end{proof}

\subsubsection{Support separation and the size of surviving terms}

After the exact cancellation, both remaining sums can be bounded
separately. We need only show that each retained contribution
contains enough contour support to span the observable separation.
Each point of $A_O^+$ lies within $R_0$ of a site of $\supp O$.
The triangle inequality therefore gives
\begin{equation}\label{eq:distance-cost}
 d_+:=\dist_\infty(A_\Psi^+,A_\Phi^+)
       \ge\dist_\infty(\supp\Psi,\supp\Phi)-2R_0.
\end{equation}

\begin{lemma}[Size of retained contributions]\label{lem:geometry}
For every retained joint term $T\in\mathcal R$ and retained
product term $(T_\Psi,T_\Phi)\in\mathcal R_\times$,
\begin{equation}\label{eq:length}
 2L(T)\ge d_+,
 \qquad 2\bigl[L(T_\Psi)+L(T_\Phi)\bigr]\ge d_+,
\end{equation}
respectively.
\end{lemma}
\begin{proof}
For an individual contour $Y$, let
\begin{equation}
 \pi(Y):=\{x\in\mathbb Z^d:C(x,t)\subset V(Y)
                                     \text{ for some }t\}
\end{equation}
be the spatial projection of its filled-region cube centres.
The centres of the $|Y|$ support cubes form a connected vertex set in the
graph joining centres whose cubes meet (including diagonal
neighbours, with time read periodically). Any two such centres
can therefore be joined by a simple path of at most $|Y|-1$ edges,
each changing every spatial coordinate by at most one.
Filling the interior does not enlarge these spatial coordinate
ranges: a cube centre beyond them has a straight ray to spatial infinity
avoiding the support. Consequently,
\begin{equation}\label{eq:diameter}
 \diam_\infty\pi(Y)\le |Y|.
\end{equation}
A shortest path in $H$ from $v_\Psi$ to $v_\Phi$ has the form
$v_\Psi,Y_1,\ldots,Y_k,v_\Phi$, with distinct contour occurrences.
The endpoints contain marked cubes centred at some
$u\in A_\Psi^+$ and $v\in A_\Phi^+$, respectively.
Consecutive filled regions meet, so the centres of two intersecting
cubes differ spatially by at most one. By \eqref{eq:diameter},
\begin{equation}
 d_+\le |u-v|_\infty
       \le\sum_{i=1}^k|Y_i|+(k-1)
       \le2\sum_{i=1}^k|Y_i|.
\end{equation}
The last sum is at most $L(T)$, or $L(T_\Psi)+L(T_\Phi)$ in
the product case. The path uses individual contours throughout;
it never jumps between disconnected pieces of one source collection.
This proves \eqref{eq:length}.
\end{proof}

Our goal is to bound each remaining sum in \eqref{eq:connected-cov}
by $e^{-bd_+}$ times a prefactor controlled by the observable
norms and support sizes. Lemma~\ref{lem:geometry} supplies the
size cutoff $L(T)\ge d_+/2$. To extract the desired distance
factor, write, for $b>0$ and $T\in\mathcal R$,
\begin{equation}
 |w_{\Psi\Phi}(T)|
 =e^{-2bL(T)}\bigl(|w_{\Psi\Phi}(T)|e^{2bL(T)}\bigr)
 \le e^{-bd_+}|w_{\Psi\Phi}(T)|e^{2bL(T)}.
\end{equation}
Summing and then dropping the restriction to retained terms gives
\begin{equation}\label{eq:tail-principle}
 \sum_{T\in\mathcal R}|w_{\Psi\Phi}(T)|
 \le e^{-bd_+}\sum_{T\in\mathcal T_{\Psi\Phi}}
                         |w_{\Psi\Phi}(T)|e^{2bL(T)}.
\end{equation}
The remaining sum is useful because $L(T)$ is additive over
the source collection and the ordinary contour occurrences.
The factor $e^{2bL(T)}$ therefore just multiplies the source
activity by $e^{2b|\cY|}$ and each ordinary activity by
$e^{2b|Y_i|}$. This leaves the Mayer sum in its usual form,
with the activity decay rate reduced by $2b$.
In the next section, we choose $b>0$ so that the remaining decay
still ensures convergence, and bound the weighted sum by the
observable norm times an exponential in its support size.
That bound is uniform in the separation, so \eqref{eq:tail-principle}
then gives the desired exponential tail.

For the product sum, the same argument uses
$L(T_\Psi)+L(T_\Phi)\ge d_+/2$. Dropping the restriction to
retained pairs leaves the product of the two corresponding
weighted absolute sums.

\subsubsection{Bounds on the weighted Mayer sum}

\paragraph{Stable contour activities}

We now bound the two activities in the Mayer sum \eqref{eq:tail-principle},
following \cite[(5.5)]{BKU} for an ordinary contour $Y$ and
adapting \cite[(6.17)]{BKU} to a source collection $\cY\in\YY_O$.

\begin{lemma}[Stable effective activities]\label{lem:activities}
Fix a stable phase $q$, a classical gap $\gamma_0$ and a quantum decay
parameter $\gamma_Q$ under the BKU hypotheses. There is a threshold
$\gamma_*=\gamma_*(d,r)$ such that, whenever
\begin{equation}
 \gamma_*\le\gamma\le
 \min\!\left\{\bt\gamma_0,\frac{\gamma_Q-1}{(2R_0+1)^d}\right\}
 -\log(2|S|),
\end{equation}
all $Y\in\CC_q$ and $\cY\in\YY_O$ satisfy
\begin{align}
 |K_q(Y)|&\le e^{-(\gamma-1)|Y|},\label{eq:ordinary-bound}\\
 |K_{q,O}(\cY)|&\le
 \|O\|e^{[\gamma+\log(1+e^{-\gamma})]|\cS_O^+|}
                       e^{-(\gamma-1)|\cY|}.\label{eq:source-bound}
\end{align}
\end{lemma}
\begin{proof}
To obtain the quantum decay per affected cube, recall that
$\overline B=\Lambda\cap\bigcup_{y\in B}U(y)$ in each time slice.
For $x\in U(y)$, each coordinate $x_i$ lies in $[y_i-R_0,y_i+R_0]$,
which contains at most $2R_0+1$ integers. Hence
\begin{equation}
 |\overline B|\le (2R_0+1)^d|B|,\qquad
 e^{-(\gamma_Q-1)|B|}
 \le \exp\!\left[-\frac{\gamma_Q-1}{(2R_0+1)^d}|\overline B|\right].
\end{equation}
Using this inequality in \cite[(4.17)--(4.20)]{BKU} gives the
stated exponent in place of \cite[(4.5)]{BKU}.

For each marked contour $Y$, use \cite[(6.22)]{BKU} with the
assigned insertion $O_Y$ and prescribed marks $\cS_Y^+$ from
\eqref{eq:assigned-insertion}. All the assigned marks belong to the same
connected contour $Y$, even when $\cS_Y^+$ is disconnected.
The local estimate reads
\begin{equation}\label{eq:local-contour}
 |\rho_{O_Y}(Y)|\le\|O_Y\|e^{-\bt e_0|Y|}
 e^{-\gamma(|Y|-|\cS_Y^+|)}(1+e^{-\gamma})^{|\cS_Y^+|}.
\end{equation}
The product in \cite[(6.9)]{BKU} has one marked contour. In \eqref{eq:rho-product},
we multiply \eqref{eq:local-contour} over all marked contours and use
\cite[(4.4)]{BKU} for the unmarked ones. The sets $\cS_Y^+$
partition $\cS_O^+$, and the norms multiply to $\|O\|$ by \eqref{eq:assigned-norms},
giving
\begin{equation}\label{eq:local}
 |\rho_O(\cY)|\le\|O\|e^{-\bt e_0|\cY|}
       e^{-\gamma(|\cY|-|\cS_O^+|)}(1+e^{-\gamma})^{|\cS_O^+|}.
\end{equation}
The remaining factors in $K_{q,O}(\cY)$ in \eqref{eq:new-K} are those
in \cite[(6.10)]{BKU}. To apply the bulk ratio estimate even
when $\cY$ meets the wall, consider a bounded complementary component
$W$ of $\supp\cY$ in $\TT$. A physical boundary cube outside $\supp\cY$
has an outward ray to infinity. Thus a contour $Y'$ with $V(Y')\subset W$
contains no boundary cube. In its single-contour extension, every
boundary cube has the exterior label $m$ of $Y'$. For $z\notin\Lambda$,
clamp each coordinate of $z$ to the corresponding interval of $\Lambda$,
giving a boundary centre $x$. Then $U(z)\cap\Lambda\subset U(x)$.
Hence $U(z)$ sees the pure $m$ configuration and no quantum event.
Every omitted energy centre contributes only its ground-state factor,
which cancels in the reduced weight. The quantum terms have support
in the prescribed $B^{(t)}\subset\Lambda$. Conversely, restriction of the
bulk extension gives the same admissible field in $\Lambda$.
Consequently, $Z_a(W)$ and $Z_q(W)$ are the ordinary contour sums
of \cite[(5.1)]{BKU}. Since $a_q=0$,
\cite[(6.24)--(6.25)]{BKU} gives, with \eqref{eq:local},
\begin{equation}\label{eq:stable-source-step}
 |K_{q,O}(\cY)|\le\|O\|(1+e^{-\gamma})^{|\cS_O^+|}
 e^{-\gamma(|\cY|-|\cS_O^+|)+C\varepsilon|\cY|},
 \qquad \varepsilon=e^{2-\gamma/2}.
\end{equation}
Each support cube contributes at most $2(d+1)$ interior boundary faces,
so $C$ depends only
on $d,r$ by Remark~(i) after Lemma~5.1 in \cite[p.~431]{BKU}.
Choose $\gamma_*$ large enough that $Ce^{2-\gamma_*/2}\le1$.
This proves \eqref{eq:source-bound}. Applying the same estimates to
\eqref{eq:ordinary-K} with \cite[(4.4)]{BKU} gives \eqref{eq:ordinary-bound}.
\end{proof}

\paragraph{Contour and source counting}

To sum over $\YY_O$, we count each contour by a marked cube that
its filled region meets. This gives a bound in terms of the number
of marks even for a disconnected prescribed set. Set
\begin{equation}\label{eq:count-constants}
 D_d=3^{d+1}-1,\qquad
 C_{\mathrm{lab}}=r^{2(d+1)},\qquad
 C_{\mathrm{cnt}}=C_{\mathrm{lab}}(D_d+1)^2.
\end{equation}
These constants bound the possible touching neighbors of a cube,
its face-label choices, and the resulting labelled-support count.

\begin{lemma}[Contour and source counts]\label{lem:count}
For any elementary cube $C$ and $n\ge1$,
\begin{equation}\label{eq:count}
 \#\{Y:|Y|=n,\ V(Y)\cap C\ne\varnothing\}
 \le(4n+5)^{d+1}C_{\mathrm{cnt}}^n,
\end{equation}
uniformly in the time height $M$. Summing over $n$ gives, for
$s>\log C_{\mathrm{cnt}}$,
\begin{equation}\label{eq:h}
 \sum_{Y:\,V(Y)\cap C\ne\varnothing}e^{-s|Y|}
 \le h(s):=\sum_{n\ge1}(4n+5)^{d+1}(C_{\mathrm{cnt}}e^{-s})^n.
\end{equation}
Here $h(s)\to0$ as $s\to\infty$. For each prescribed
source set $\cS_O^+$,
\begin{equation}\label{eq:source-count}
 \sum_{\cY\in\YY_O}e^{-s|\cY|}\le e^{|\cS_O^+|h(s)}.
\end{equation}
\end{lemma}
\begin{proof}
Through a fixed cube, record a connected $n$-cube support by a
deterministically chosen spanning tree and its depth-first walk.
There are at most $2(n-1)$ steps, each in at most $D_d$ directions.
Padding this record gives at most $(D_d+1)^{2n}$ choices.
The record determines the support. Labels on its at most
$2(d+1)n$ boundary faces contribute at most $C_{\mathrm{lab}}^n$.

If $V(Y)$ meets $C$, the coordinate-hull argument in
Lemma~\ref{lem:geometry} places a support cube within $n+1$
spatial units of $C$. A support not wrapping the time cylinder
occupies a connected interval of at most $n$ layers. Its filled
region cannot extend into a layer containing no support cube,
since that whole layer connects to spatial infinity. A wrapping
support has $M\le n$. Hence at most $(4n+5)^{d+1}$ anchor
positions suffice in either case. This proves \eqref{eq:count}
and its consequence \eqref{eq:h}.

For \eqref{eq:source-count}, each contour $Y$ in a source collection
$\cY\in\YY_O$ has $V(Y)\cap\cS_O^+\ne\varnothing$.
Expanding the product below chooses a subset of all such contours
(including their face labels). Every admissible $\cY$ occurs with weight
$e^{-s|\cY|}=\prod_{Y\in\cY}e^{-s|Y|}$. Dropping compatibility,
matching, and coverage thus gives the first inequality.
\begin{equation}
 \begin{aligned}
 \sum_{\cY\in\YY_O}e^{-s|\cY|}
 &\le\prod_{Y:\,V(Y)\cap\cS_O^+\ne\varnothing}(1+e^{-s|Y|})\\
 &\le\exp\!\left[
       \sum_{x\in A_O^+}\sum_{Y:\,V(Y)\cap C(x,1)\ne\varnothing}
                                      e^{-s|Y|}\right]
 \le e^{|\cS_O^+|h(s)}.
 \end{aligned}
\end{equation}
The second line uses $1+u\le e^u$ and counts $Y$ once for each
marked cube $C(x,1)$ that $V(Y)$ meets. There are
$|A_O^+|=|\cS_O^+|$ choices of $x$, and \eqref{eq:h} bounds each
inner sum by $h(s)$.
\end{proof}

\paragraph{Weighted rooted sums}

The rooted sum in \cite[(6.19)]{BKU} is unweighted. For
\eqref{eq:tail-principle}, we must also absorb $e^{2bL(T)}$ and sum
over $\YY_O$. We first hold $\cY$ fixed in the rooted cluster bound
and then apply \eqref{eq:source-count}.

Choose $s_0=s_0(d,r)$ so that
\begin{equation}\label{eq:s0}
 s_0\ge\max\{1,\gamma_*\},\qquad h(s_0)\le1,
\end{equation}
where $\gamma_*$ is from Lemma~\ref{lem:activities}.
For a positive decay rate, we need $\gamma>2+s_0$, subject to the
upper bound in Lemma~\ref{lem:activities}. Since BKU chooses the time
slices so that $\bt=\beta/M>\beta_0/2$ for every $\beta\ge\beta_0$,
it suffices to have
\begin{equation}
 2+s_0<\gamma\le
 \min\!\left\{\tfrac12\beta_0\gamma_0,\frac{\gamma_Q-1}{(2R_0+1)^d}\right\}
       -\log(2|S|).
\end{equation}
To ensure this interval is nonempty, fix a target $\gamma>2+s_0$
and increase $\beta_0$ and $\gamma_Q$ as needed to satisfy
\eqref{eq:thresholds}. BKU's weighted norm at this $\gamma_Q$ must
be finite, and its coupling bound \cite[(2.23)]{BKU} applies
with these thresholds. With this choice, set
\begin{equation}\label{eq:b}
 b:=\tfrac12(\gamma-2-s_0)>0,\qquad
 \widehat K_q(Y):=|K_q(Y)|e^{2b|Y|}.
\end{equation}

\begin{proposition}[Weighted Mayer bounds]\label{prop:kp}
Fix $O\in\{\Psi,\Phi,\Psi\Phi\}$. For every source collection $\cY\in\YY_O$,
\begin{equation}\label{eq:root-bound}
 \sum_{n\ge0}\frac1{n!}\sum_{\mathbf Y\in\CC_q^n}
       |\phi_c(\cY,\mathbf Y)|\prod_{i=1}^n\widehat K_q(Y_i)
       \le e^{|\cY|}.
\end{equation}
Consequently, the weighted absolute Mayer sum satisfies
\begin{equation}\label{eq:majorant}
 B_O:=\sum_{T\in\mathcal T_O}|w_O(T)|e^{2bL(T)}
 \le\|O\|e^{[\gamma+\log(1+e^{-\gamma})+1]|\cS_O^+|}.
\end{equation}
In particular, all Mayer sums used above converge absolutely.
\end{proposition}
\begin{proof}
By \eqref{eq:ordinary-bound} and \eqref{eq:b},
$\widehat K_q(Y)e^{|Y|}\le e^{-s_0|Y|}$.
For an ordinary contour $Y$, the Koteck\'y--Preiss criterion is
therefore
\begin{equation}\label{eq:kp}
 \sum_{\substack{Y'\in\CC_q\\
                  \supp Y'\cap\supp Y\ne\varnothing}}
       \widehat K_q(Y')e^{|Y'|}
 \le |Y|h(s_0)\le |Y|.
\end{equation}
For the fixed source collection $\cY$, the corresponding bound is
\begin{equation}\label{eq:root-criterion}
 \sum_{\substack{Y\in\CC_q\\V(Y)\cap\supp\cY\ne\varnothing}}
       \widehat K_q(Y)e^{|Y|}
 \le |\cY|h(s_0)\le |\cY|.
\end{equation}
Both inequalities follow by summing \eqref{eq:h} over the
support cubes of the fixed object.

Apply Ueltschi's Theorem~1 \cite[(3)--(4)]{U}
with the first argument $A_1=\cY$, the source
collection represented by vertex $0$ of $G(\cY,\mathbf Y)$ in
\eqref{eq:phi}. On the polymer space $\CC_q\sqcup\{\cY\}$, take
$\mu(\{Y\})=\widehat K_q(Y)$ and $\mu(\{\cY\})=0$, so integration
over the remaining arguments sums only over ordinary contours.
Use $\zeta=-1$ on the incompatible pairs specified before
\eqref{eq:phi} and $\zeta=0$ otherwise. With $a(Y)=|Y|$ and
$a(\cY)=|\cY|$, the criterion in \cite[(3)]{U} is \eqref{eq:kp}
for $Y$ and \eqref{eq:root-criterion} for $\cY$. Integrability
holds in finite volume. The rooted bound in \cite[(4)]{U} gives \eqref{eq:root-bound},
since on $n+1$ vertices the rooting factor $n+1$ changes the
coefficient $1/(n+1)!$ to $1/n!$.

Using \eqref{eq:source-bound} and \eqref{eq:root-bound} now gives
\begin{equation}
 \begin{aligned}
 B_O
 &\le\sum_{\cY\in\YY_O}|K_{q,O}(\cY)|e^{2b|\cY|}e^{|\cY|}\\
 &\le\|O\|e^{[\gamma+\log(1+e^{-\gamma})]|\cS_O^+|}
                         \sum_{\cY\in\YY_O}e^{-s_0|\cY|}\\
 &\le\|O\|e^{[\gamma+\log(1+e^{-\gamma})+1]|\cS_O^+|},
 \end{aligned}
\end{equation}
by \eqref{eq:source-count} and $h(s_0)\le1$.
This proves \eqref{eq:majorant} and justifies the earlier
products, rearrangements, and cancellation.
\end{proof}

\subsubsection{Covariance bound and thermodynamic limit}

To make the prefactor in \cite[(2.27)]{BKU} explicit, we apply
the weighted estimate \eqref{eq:majorant} to both tails in
\eqref{eq:connected-cov}.
\begin{proposition}[Covariance tail bound]\label{prop:tail}
Under the conditions of Proposition~\ref{prop:kp},
\begin{equation}\label{eq:finite-final}
 \begin{aligned}
 &\left|\langle\Psi\Phi\rangle_{q,\Lambda}
       -\langle\Psi\rangle_{q,\Lambda}\langle\Phi\rangle_{q,\Lambda}\right|\\
 &\qquad\le2\|\Psi\|\|\Phi\|
       e^{[\gamma+\log(1+e^{-\gamma})+1](|\cS_\Psi^+|+|\cS_\Phi^+|)}e^{-bd_+}.
 \end{aligned}
\end{equation}
\end{proposition}
\begin{proof}
By Lemma~\ref{lem:cancel}, contributions with no path from $v_\Psi$ to
$v_\Phi$ in $H$ cancel between the joint and product expansions.
For the remaining terms, Lemma~\ref{lem:geometry} gives
$2L(T)\ge d_+$ in the joint sum and
$2\bigl[L(T_\Psi)+L(T_\Phi)\bigr]\ge d_+$ in the product sum.
Apply the triangle inequality to \eqref{eq:connected-cov}. Then use
\eqref{eq:tail-principle} and its product analogue to obtain
\begin{equation}
 \begin{aligned}
 \left|\langle\Psi\Phi\rangle_{q,\Lambda}
       -\langle\Psi\rangle_{q,\Lambda}\langle\Phi\rangle_{q,\Lambda}\right|
 &\le \sum_{T\in\mathcal R}|w_{\Psi\Phi}(T)|
       +\sum_{(T_\Psi,T_\Phi)\in\mathcal R_\times}|w_\Psi(T_\Psi)|\,|w_\Phi(T_\Phi)|\\
 &\le e^{-bd_+}\bigl[B_{\Psi\Phi}+B_\Psi B_\Phi\bigr]\\
 &\le2\|\Psi\|\|\Phi\|
       e^{[\gamma+\log(1+e^{-\gamma})+1](|\cS_\Psi^+|+|\cS_\Phi^+|)}e^{-bd_+}.
 \end{aligned}
\end{equation}
The last inequality uses \eqref{eq:majorant},
$|\cS_{\Psi\Phi}^+|\le |\cS_\Psi^+|+|\cS_\Phi^+|$, and
$\|\Psi\Phi\|\le\|\Psi\|\|\Phi\|$.
\end{proof}

The cluster argument has so far concerned product observables. We
now remove that restriction without changing their prescribed supports
or the decay rate. The only extra cost will be a fixed exponential
factor in the number of support sites.
\begin{lemma}[Extension to general observables]\label{lem:general}
Under the conditions of Proposition~\ref{prop:kp}, set
\begin{equation}
 c_{\mathrm{prod}}=(2R_0+1)^d[\gamma+\log(1+e^{-\gamma})+1],\qquad K=2e^{2bR_0}.
\end{equation}
For arbitrary bounded local operators $\Psi,\Phi$,
\begin{equation}\label{eq:general-finite}
 \begin{aligned}
 &\left|\langle\Psi\Phi\rangle_{q,\Lambda}
       -\langle\Psi\rangle_{q,\Lambda}\langle\Phi\rangle_{q,\Lambda}\right|\\
 &\quad\le K\|\Psi\|\|\Phi\|
   e^{(c_{\mathrm{prod}}+2\log|S|)(|\supp\Psi|+|\supp\Phi|)}
   e^{-b\dist_\infty(\supp\Psi,\supp\Phi)}.
 \end{aligned}
\end{equation}
\end{lemma}
\begin{proof}
For disjoint product observables, \eqref{eq:mark-cost} and
\eqref{eq:distance-cost} turn \eqref{eq:finite-final} into
\eqref{eq:general-finite} with $c_{\mathrm{prod}}$ in place of
$c_{\mathrm{prod}}+2\log|S|$.

For a general operator $O$ on a prescribed support $A$, define the
\emph{product matrix units} and their coefficients by
\begin{equation}\label{eq:matrix-units}
 E_{\mathbf s,\mathbf t}
   =\bigotimes_{x\in A}|s_x\rangle\langle t_x|,\qquad
 O_{\mathbf s,\mathbf t}=\langle\mathbf s|O|\mathbf t\rangle,
 \qquad \mathbf s,\mathbf t\in S^A.
\end{equation}
They satisfy $\|E_{\mathbf s,\mathbf t}\|=1$, and
\begin{equation}\label{eq:matrix-unit-cost}
 O=\sum_{\mathbf s,\mathbf t\in S^A}
             O_{\mathbf s,\mathbf t}E_{\mathbf s,\mathbf t},
 \qquad
 \sum_{\mathbf s,\mathbf t\in S^A}|O_{\mathbf s,\mathbf t}|
 \le |S|^{2|A|}\|O\|.
\end{equation}
The inequality uses $|O_{\mathbf s,\mathbf t}|\le\|O\|$ and the
$|S|^{2|A|}$ matrix entries. Keep the original prescribed support $A$
and its marks in every summand. Thus the product estimate uses the
same support sizes and separation for all summands.

Expand $\Psi$ and $\Phi$ by \eqref{eq:matrix-unit-cost}. Bilinearity
of the covariance and the product bound give a coefficient sum of at most
\begin{equation}
 |S|^{2(|\supp\Psi|+|\supp\Phi|)}\|\Psi\|\|\Phi\|.
\end{equation}
This adds $2\log|S|$ to $c_{\mathrm{prod}}$ and proves
\eqref{eq:general-finite}. No change to $b$ or $K$ is needed.
\end{proof}

It remains to show that finite temperature and quantum-decay thresholds
ensure a positive decay rate and to identify the resulting constants.
\begin{proposition}[Parameter regime and uniformity]\label{prop:parameters}
Choose $\gamma$ satisfying the bound in Lemma~\ref{lem:activities}
for every $\bt\in(\beta_0/2,\beta_0]$ and throughout the chosen model
regime. In addition
to the original BKU smallness hypotheses, require
\begin{equation}
 \gamma>2+s_0,
\end{equation}
where $s_0$ satisfies \eqref{eq:s0}. Then Proposition~\ref{prop:claim}
holds with
\begin{equation}\label{eq:constants}
 \begin{aligned}
 b&=\tfrac12(\gamma-2-s_0),\\
 c&=(2R_0+1)^d\,[\gamma+\log(1+e^{-\gamma})+1]+2\log|S|,\\
 K&=2e^{2bR_0}.
 \end{aligned}
\end{equation}
These constants do not depend on the observables or on $M$.
The estimate holds for every admissible parameter choice satisfying the
stated positivity condition, and finite thresholds $\beta_0,\gamma_Q$
ensuring this condition exist.
\end{proposition}
\begin{proof}
Following the proof of Theorem~2.1 in \cite[p.~436]{BKU}, choose a finite target
$\gamma>2+s_0$ large enough for the BKU smallness conditions. Then
choose thresholds satisfying
\begin{equation}\label{eq:thresholds}
 \beta_0\ge\frac{2}{\gamma_0}\,[\gamma+\log(2|S|)],
 \qquad
 \gamma_Q\ge1+(2R_0+1)^d[\gamma+\log(2|S|)],
\end{equation}
increasing them if needed for the original BKU hypotheses.
For every $\beta\ge\beta_0$, take
$M=\lceil\beta/\beta_0\rceil$. Then
$\bt=\beta/M\in(\beta_0/2,\beta_0]$, and \eqref{eq:thresholds} gives
\begin{equation}
 \min\!\left\{\bt\gamma_0,\frac{\gamma_Q-1}{(2R_0+1)^d}\right\}-\log(2|S|)
 \ge\gamma.
\end{equation}
Thus the same $\gamma$ is available for the entire regime, and
\eqref{eq:b} gives $b>0$.

Finally, impose the coupling bound in \cite[(2.23)]{BKU} with these thresholds.
For a nonzero perturbation whose required weighted norm at the chosen
$\gamma_Q$ is finite, that bound allows a positive interval of coupling
magnitudes. In particular, finite-range perturbations give a nonempty
class of examples.

Lemma~\ref{lem:general} gives the finite-volume version of \eqref{eq:claim} with
\eqref{eq:constants}.
All counting bounds were uniform in $M$, and
the dependence on $\bt$ enters only through its common lower bound.
The state parameter may vary within the uniform model regime,
provided the selected phase remains stable.
\end{proof}

Taking the three thermodynamic limits in
\cite[(2.26)]{BKU} proves the infinite-volume statement.
\endgroup

\end{document}

%% file: preamble.tex
\usepackage{booktabs}
\usepackage{graphicx}
\usepackage{caption}
\usepackage{subcaption}
\usepackage{amsmath, amsthm, amssymb, amsfonts}
\usepackage{setspace}
\usepackage{commath, mathtools, enumerate, dsfont,tikz-cd, hyperref, tikz, pgf, ytableau}
\usepackage{mathrsfs}
\usepackage{mathtools}
\usepackage{float}
\usepackage{makecell}
\usepackage{indentfirst}
\usepackage{calc}
\usepackage[capitalize]{cleveref}
\usepackage{aliascnt}
\usepackage{comment}
\usepackage[normalem]{ulem}
\usepackage{multicol}
\usepackage[edges]{forest}
\usepackage{tikz}
\usetikzlibrary{arrows.meta, positioning, calc, patterns}

\tikzset{
  box/.style={
    rectangle, draw, rounded corners,
    align=center, minimum width=2.8cm, minimum height=1cm
  },
  arrow/.style={
    -{Stealth[length=3mm]}, thick
  }
}

\usepackage[
   includehead,
   includefoot,
     left = 1in, 
      top = 1in, 
    right = 1in,
   bottom = 1in
]{geometry}

\makeatletter
\newcommand*{\toccontents}{\@starttoc{toc}}
\makeatother

\usepackage{bm}

\usepackage{color}

\usepackage{enumitem}
\usepackage{mathtools}

\usepackage{hyperref}
\hypersetup{
    colorlinks=true,
    linkcolor=blue,
    filecolor=magenta,      
    urlcolor=teal,
    citecolor=cyan,
}

\newtheorem{theorem}{Theorem}[section]

\newtheorem*{restatementbody}{\restatedresult}
\newenvironment{restatement}[1]
    {\def\restatedresult{\cref*{#1}}\begin{restatementbody}[Restatement]}
    {\end{restatementbody}}

\newaliascnt{proposition}{theorem}
\newtheorem{proposition}[proposition]{Proposition}
\aliascntresetthe{proposition}

\newaliascnt{corollary}{theorem}
\newtheorem{corollary}[corollary]{Corollary}
\aliascntresetthe{corollary}

\newaliascnt{lemma}{theorem}
\newtheorem{lemma}[lemma]{Lemma}
\aliascntresetthe{lemma}

\newaliascnt{definition}{theorem}
\newtheorem{definition}[definition]{Definition}
\aliascntresetthe{definition}

\newaliascnt{observation}{theorem}

\aliascntresetthe{observation}

\newaliascnt{exercise}{theorem}

\aliascntresetthe{exercise}

\newaliascnt{problem}{theorem}

\aliascntresetthe{problem}

\newaliascnt{note}{theorem}

\aliascntresetthe{note}

\newaliascnt{question}{theorem}

\aliascntresetthe{question}

\newaliascnt{conjecture}{theorem}

\aliascntresetthe{conjecture}

\newaliascnt{fact}{theorem}

\aliascntresetthe{fact}

\theoremstyle{definition}
\newaliascnt{example}{theorem}
\newtheorem{example}[example]{Example}
\aliascntresetthe{example}

\newaliascnt{remark}{theorem}
\newtheorem{remark}[remark]{Remark}
\aliascntresetthe{remark}

\numberwithin{equation}{section}

\crefname{theorem}{Theorem}{Theorems}
\Crefname{theorem}{Theorem}{Theorems}
\crefname{proposition}{Proposition}{Propositions}
\Crefname{proposition}{Proposition}{Propositions}
\crefname{corollary}{Corollary}{Corollaries}
\Crefname{corollary}{Corollary}{Corollaries}
\crefname{lemma}{Lemma}{Lemmas}
\Crefname{lemma}{Lemma}{Lemmas}
\crefname{definition}{Definition}{Definitions}
\Crefname{definition}{Definition}{Definitions}
\crefname{observation}{Observation}{Observations}
\Crefname{observation}{Observation}{Observations}
\crefname{exercise}{Exercise}{Exercises}
\Crefname{exercise}{Exercise}{Exercises}
\crefname{problem}{Problem}{Problems}
\Crefname{problem}{Problem}{Problems}
\crefname{note}{Note}{Notes}
\Crefname{note}{Note}{Notes}
\crefname{question}{Question}{Questions}
\Crefname{question}{Question}{Questions}
\crefname{conjecture}{Conjecture}{Conjectures}
\Crefname{conjecture}{Conjecture}{Conjectures}
\crefname{fact}{Fact}{Facts}
\Crefname{fact}{Fact}{Facts}
\crefname{example}{Example}{Examples}
\Crefname{example}{Example}{Examples}
\crefname{remark}{Remark}{Remarks}
\Crefname{remark}{Remark}{Remarks}

\usepackage{algorithm}
\usepackage[noend]{algpseudocode}
\algnewcommand\algorithmicinput{\textbf{Input:}}
\algnewcommand\algorithmicoutput{\textbf{Output:}}
\algnewcommand\Input{\item[\algorithmicinput]}%
\algnewcommand\Output{\item[\algorithmicoutput]}

\tikzstyle{tensor}=[rectangle,draw=blue!70,fill=blue!20,thick]
\tikzstyle{phys_sym}=[circle,draw=green!30,fill=green!20,thick]
\tikzstyle{bond_sym}=[circle,draw=purple!50,fill=purple!20,thick]

\def\C{\mathbb{C}}

\def\u{\mathfrak{u}}

\def\N{\mathbb{N}}

\def\R{\mathbb{R}}

\def\Z{\mathbb{Z}}

\def\idty{\mathds{1}}
\def\one{\mathbf{1}}

\renewcommand{\Im}{\operatorname{Im}}

\DeclareMathOperator{\supp}{supp}
\DeclareMathOperator{\spec}{spec}

\def\eps{\varepsilon}
\def\gap{\mathrm{gap}}

\def\calA{\mathcal{A}}
\def\calB{\mathcal{B}}

\def\calG{\mathcal{G}}
\def\calH{\mathcal{H}}

\def\calL{\mathcal{L}}

\def\calO{\mathcal{O}}
\def\calP{\mathcal{P}}

\def\calT{\mathcal{T}}
\def\calU{\mathcal{U}}

\def\cL{\mathcal{L}}
\def\cA{\mathcal{A}}
\def\cB{\mathcal{B}}
\def\cH{\mathcal{H}}

\newcommand{\paran}[1]{\left( #1 \right)}

\newcommand{\Var}{\mathrm{Var}}
\newcommand{\Cov}{\mathrm{Cov}}
\newcommand{\Tr}{\mathrm{Tr}}

\newcommand{\loc}{{\mathrm{loc}}}

\newcommand{\diam}{{\mathrm{diam}}}

\definecolor{gray}{rgb}{0.93,0.93,0.93}
\definecolor{light-gold}{rgb}{0.96,0.8,0}
\definecolor{light-red}{rgb}{1,0.4,0.4}
\definecolor{light-green}{rgb}{0.5,1,0.5}
\definecolor{light-blue}{rgb}{0.4,0.4,1}

\DeclarePairedDelimiter{\angles}{\langle}{\rangle}

%% file: figures/results-summary-flowchart.tex
\begin{tikzpicture}[
    font=\small,
    line cap=round,
    line join=round,
    assumption/.style={draw=black!45, fill=black!2, rounded corners=2pt,
        line width=0.6pt, align=center, inner sep=7pt, outer sep=0pt},
    conclusion/.style={rounded corners=2pt, line width=0.75pt,
        text width=4.35cm, minimum height=2.30cm,
        align=center, inner sep=6pt, outer sep=0pt},
    implication/.style={-{Stealth[length=1.8mm]}, line width=0.7pt,
        draw=black!65, shorten <=2pt, shorten >=2pt}
]
    \definecolor{summarydiscrete}{RGB}{181,66,58}
    \definecolor{summarycoexistence}{RGB}{58,121,112}
    \definecolor{summaryballistic}{RGB}{48,107,160}

    \node[assumption, text width=5.2cm, minimum height=0.8cm]
        (states) at (7.9,0) {\textbf{At least two KMS states}};
    \node[assumption, text width=9.65cm, minimum height=0.8cm]
        (coexistence) at (5.25,-1.55) {$+$ finite-size phase coexistence};

    \node[assumption, text width=4.35cm, minimum height=1.70cm]
        (discrete) at (2.6,-3.25)
        {$+$ finite extremal-state set\\[4pt]
         $+$ exponential decay\\of correlations};
    \node[assumption, text width=4.35cm, minimum height=1.70cm]
        (general) at (7.9,-3.25)
        {$+$ detailed-balance local terms};
    \node[assumption, text width=4.35cm, minimum height=1.70cm]
        (localgenerator) at (13.2,-3.25)
        {$+$ locally defined generator};

    \draw[implication] (states.south) -- (7.9,-0.78)
        -- (5.25,-0.78) -- (coexistence.north);
    \draw[implication] (states.east) -- (13.2,0) -- (localgenerator.north);
    \draw[implication] (coexistence.south -| discrete.north) -- (discrete.north);
    \draw[implication] (coexistence.south -| general.north) -- (general.north);

    \node[conclusion, draw=summarydiscrete, fill=summarydiscrete!5]
        (discreteresult) at (2.6,-5.75)
        {\textcolor{summarydiscrete}{\textbf{Discrete coexistence}}\\[4pt]
         $t_{\mathrm{mix}}\ge\exp\!\left[\Omega(N^\alpha)\right]$\\[5pt]
         {\footnotesize \hyperref[thm:discreteIntro]{Theorem~\ref*{thm:discreteIntro}}}};
    \node[conclusion, draw=summarycoexistence, fill=summarycoexistence!5]
        (generalresult) at (7.9,-5.75)
        {\textcolor{summarycoexistence}{\textbf{Continuous coexistence}}\\[4pt]
         $\operatorname{gap}(\mathcal L^\dagger)=\calO(N^{-1})$\\[3pt]
         $t_{\mathrm{mix}}=\Omega(N)$\\[5pt]
         {\footnotesize \hyperref[thm:coexistenceGapIntro]{Theorem~\ref*{thm:coexistenceGapIntro}}}};
    \node[conclusion, draw=summaryballistic, fill=summaryballistic!5]
        (ballisticresult) at (13.2,-5.75)
        {\textcolor{summaryballistic}{\textbf{Ballistic mixing}}\\[4pt]
         $t_{\mathrm{mix}}=\Omega(L)=\Omega(N^{1/D})$\\[5pt]
         {\footnotesize \hyperref[thm:linearMixingKMS]{Theorem~\ref*{thm:linearMixingKMS}}}};

    \draw[implication, draw=summarydiscrete] (discrete.south) -- (discreteresult.north);
    \draw[implication, draw=summarycoexistence] (general.south) -- (generalresult.north);
    \draw[implication, draw=summaryballistic] (localgenerator.south) -- (ballisticresult.north);

\end{tikzpicture}

%% file: figures/order-parameter-states.tex
\begin{tikzpicture}[
    font=\small,
    line cap=round,
    line join=round,
    state/.style={circle, inner sep=0pt, minimum size=4.8pt},
    axis/.style={-{Stealth[length=1.8mm]}, line width=0.65pt},
    spin/.style={-{Stealth[length=1.4mm,width=1.05mm]}, line width=0.8pt},
    pics/spins/.style args={#1/#2/#3/#4/#5}{code={
        \draw[draw=#1!35, fill=#1!3, line width=0.45pt]
            (-0.48,-0.48) rectangle (0.48,0.48);
        \foreach \sx/\sy/\direction in
            {-0.22/0.22/#2, 0.22/0.22/#3,
             -0.22/-0.22/#4, 0.22/-0.22/#5} {
            \draw[spin, #1]
                (\sx,{\sy-0.17*\direction}) --
                (\sx,{\sy+0.17*\direction});
        }
    }},
    pics/aligned spins/.style args={#1/#2}{code={
        \draw[draw=#1!35, fill=#1!3, line width=0.45pt]
            (-0.48,-0.48) rectangle (0.48,0.48);
        \foreach \sx in {-0.22,0.22} {
            \foreach \sy in {-0.22,0.22} {
                \draw[spin, #1]
                    ({\sx-0.17*cos(#2)},{\sy-0.17*sin(#2)}) --
                    ({\sx+0.17*cos(#2)},{\sy+0.17*sin(#2)});
            }
        }
    }},
    declare function={
        phaseweight(\t)=1+2*\rhooffset*sin(\t);
        opmean(\t)=11.35+0.70*(cos(\t)/sqrt(3)-sin(\t))+0.80*cos(3*\t);
        opkernel(\u)=exp(-0.5*(\u/0.48)^2);
    }
]
    \definecolor{phaseone}{RGB}{48,107,160}
    \definecolor{phasetwo}{RGB}{181,66,58}
    \definecolor{phasethree}{RGB}{168,121,38}
    \colorlet{minorblend}{phasetwo!50!phasethree}
    \colorlet{continuous}{phaseone!50!minorblend}

    \coordinate (omega1) at (2.9,3.2);
    \coordinate (omega2) at (0.95,0.75);
    \coordinate (omega3) at (4.95,0.75);
    \draw[black!55, fill=black!2, line width=0.75pt]
        (omega1) -- (omega2) -- (omega3) -- cycle;

    \node[state, fill=phaseone] at (omega1) {};
    \node[state, fill=phasetwo] at (omega2) {};
    \node[state, fill=phasethree] at (omega3) {};
    \node[above left=3pt, text=phaseone] at (omega1) {$\omega_1$};
    \node[below=5pt, text=phasetwo] at (omega2) {$\omega_2$};
    \node[below=5pt, text=phasethree] at (omega3) {$\omega_3$};

    \pic at (1.55,3.2) {spins={phaseone/1/1/1/1}};
    \pic at (-0.02,0.75) {spins={phasetwo/-1/-1/-1/-1}};
    \pic at (5.92,0.75) {spins={phasethree/1/-1/-1/1}};

    \node[state, fill=black, minimum size=4pt, label={[label distance=2pt]left:$\rho$}]
        at ($(3.15,2.15)+1/12*(omega3)-1/12*(omega1)$) {};

    \coordinate (origin) at (8.1,0.75);
    \draw[axis] (origin) -- (14.65,0.75) node[right] {$\lambda$};
    \draw[axis] (origin) -- (8.1,3.65);
    \node[rotate=90] at (7.62,2.2)
        {$\Pr(\overline{M}=\lambda)$};

    \foreach \centre/\height/\phase/\index/\labelshift in
        {9.25/2.30/phaseone/1/0.25, 11.25/1.10/phasetwo/2/0,
         13.25/2.05/phasethree/3/0} {
        \draw[\phase, fill=continuous!14, line width=1pt]
            plot[domain=-0.65:0.65, samples=81]
                ({\centre+\x},{0.75+\height*exp(-0.5*(\x/0.115)^2)});
        \node[above=1pt, xshift=\labelshift cm, text=\phase]
            at (\centre,{0.75+\height}) {$\omega_{\index}$};
    }

    \draw[-{Stealth[length=2mm]}, phaseone!80, line width=0.75pt,
          shorten <=4pt, shorten >=3pt]
        (omega1) .. controls (4.6,4.35) and (8.45,4.3) .. (9.25,3.05);

    \begin{scope}[yshift=-4.75cm]
        \def\rhooffset{0.25}
        \coordinate (circlecentre) at (2.95,1.65);
        \fill[black!2] (circlecentre) circle[radius=1.6];
        \definecolor{rimviolet}{RGB}{137,75,163}
        \definecolor{rimjade}{RGB}{38,151,116}
        \definecolor{rimorange}{RGB}{213,108,43}
        \foreach \startangle/\firstcolour/\lastcolour in {
            90/phaseone/rimviolet, 150/rimviolet/phasetwo,
            210/phasetwo/rimorange, 270/rimorange/phasethree,
            330/phasethree/rimjade, 30/rimjade/phaseone} {
            \foreach \stepangle in {0,...,59} {
                \pgfmathsetmacro{\blend}{100*\stepangle/60}
                \draw[\lastcolour!\blend!\firstcolour, line width=1.1pt]
                    (circlecentre) ++({\startangle+\stepangle}:1.6)
                    arc[start angle=\startangle+\stepangle, delta angle=1, radius=1.6];
            }
        }
        \coordinate (theta1) at ($(circlecentre)+(90:1.6)$);
        \coordinate (theta2) at ($(circlecentre)+(210:1.6)$);
        \coordinate (theta3) at ($(circlecentre)+(330:1.6)$);

        \node[state, fill=phaseone] at (theta1) {};
        \node[state, fill=phasetwo] at (theta2) {};
        \node[state, fill=phasethree] at (theta3) {};
        \node[above left=3pt, text=phaseone] at (theta1) {$\omega_{\Theta_1}$};
        \node[below left=3pt, text=phasetwo] at (theta2) {$\omega_{\Theta_2}$};
        \node[below right=3pt, text=phasethree] at (theta3) {$\omega_{\Theta_3}$};

        \pic at (1.35,3.4) {aligned spins={phaseone/90}};
        \pic at (0.15,0.75) {aligned spins={phasetwo/210}};
        \pic at (5.75,0.75) {aligned spins={phasethree/330}};
        \node[state, fill=black, minimum size=4pt,
              label={[label distance=2pt]right:$\rho$}]
            at ($(circlecentre)!\rhooffset!(theta1)$) {};

        \draw[axis] (8.1,0.75) -- (14.65,0.75) node[right] {$\lambda$};
        \draw[axis] (8.1,0.75) -- (8.1,3.65);
        \node[rotate=90] at (7.62,2.2)
            {$\Pr(\overline{M}=\lambda)$};

        \def\nangles{36}
        \def\mixture{0}
        \pgfmathloop
            \pgfmathsetmacro{\azimuth}{360*\pgfmathcounter/\nangles}
            \pgfmathsetmacro{\weight}{phaseweight(\azimuth)}
            \pgfmathsetmacro{\centre}{opmean(\azimuth)}
            \edef\mixture{\unexpanded\expandafter{\mixture}+\weight*opkernel(\noexpand\x-\centre)}
        \ifnum\pgfmathcounter<\nangles
        \repeatpgfmathloop
        \draw[continuous, fill=continuous!14, line width=1pt]
            plot[domain=8.45:14.25, samples=65, smooth]
                (\x,{0.75+4.55*(\mixture)/\nangles});
        \node[above right=3pt, text=continuous] at (12.65,1.44) {$\rho$};

        \foreach \azimuth/\phase/\index/\labelshift in
            {90/phaseone/1/0.35, 210/phasetwo/2/0.16, 330/phasethree/3/0.10} {
            \pgfmathsetmacro{\centre}{opmean(\azimuth)}
            \pgfmathsetmacro{\peakheight}{phaseweight(\azimuth)}
            \draw[\phase, line width=1pt]
                plot[domain=-1.70:1.70, samples=101]
                    ({\centre+\x},{0.75+\peakheight*opkernel(\x)});
            \coordinate (peak\index) at (\centre,{0.75+\peakheight});
            \node[above=1pt, xshift=\labelshift cm, text=\phase] at (peak\index)
                {$\omega_{\Theta_\index}$};
        }
        \draw[-{Stealth[length=2mm]}, phaseone!80, line width=0.75pt,
              shorten <=4pt, shorten >=3pt]
            (theta1) .. controls (4.6,4.35) and (10.15,4.55) .. (peak1);
    \end{scope}
\end{tikzpicture}

%% file: figures/locality-stationarity.tex
\begin{tikzpicture}[
    font=\small,
    line cap=round,
    line join=round,
    axis/.style={-{Stealth[length=1.8mm]}, line width=0.65pt},
    transition/.style={-{Stealth[length=2mm]}, black!70, line width=0.85pt},
    region/.style={black!60, line width=0.65pt},
    pics/blocked/.style={code={
        \draw[white, line width=3.6pt]
            (-0.13,-0.13) -- (0.13,0.13)
            (-0.13,0.13) -- (0.13,-0.13);
        \draw[blockedred, line width=1.35pt]
            (-0.13,-0.13) -- (0.13,0.13)
            (-0.13,0.13) -- (0.13,-0.13);
    }}
]
    \definecolor{leftpeak}{RGB}{181,66,58}
    \definecolor{rightpeak}{RGB}{48,107,160}
    \definecolor{blockedred}{RGB}{196,42,42}

    \node[anchor=north east, align=left, inner sep=0pt] at (11.85,4.05) {
        $\sigma_0\approx{\color{leftpeak}\omega_1}$\\[4pt]
        $\rho_\beta\approx p_1 {\color{leftpeak}\omega_1}+p_2{\color{rightpeak}\omega_2}$
    };

    \draw[axis] (0.7,0) -- (12.0,0) node[right] {$\lambda$};
    \draw[axis] (0.7,0) -- (0.7,3.75);
    \node[rotate=90] at (0.15,1.85)
        {$\operatorname{Tr}[\rho\,\Pi^{\overline{M}}_\lambda]$};

    \foreach \centre/\height/\phase/\index in
        {2.8/3.05/leftpeak/1, 9.3/2.45/rightpeak/2} {
        \path[fill=\phase!14]
            ({\centre-1.25},0)
            -- plot[domain=-1.25:1.25, samples=101]
                ({\centre+\x},{\height*exp(-0.5*(\x/0.28)^2)})
            -- ({\centre+1.25},0) -- cycle;
        \draw[\phase!65, densely dotted, line width=0.55pt]
            (\centre,0) -- (\centre,\height);
        \draw[\phase, line width=1pt]
            plot[domain=-1.25:1.25, samples=101]
                ({\centre+\x},{\height*exp(-0.5*(\x/0.28)^2)});
        \draw[black!65, line width=0.55pt] (\centre,0) -- (\centre,-0.11);
        \node[below=5pt, text=black] at (\centre,-0.11)
            {$\omega_{\index}(O)$};
    }

    \draw[transition, shorten <=3pt, shorten >=3pt]
        (2.8,3.05) .. controls (4.0,4.45) and (7.9,4.45) .. (9.3,2.45)
        coordinate[pos=0.5] (localityblock);
    \pic at (localityblock) {blocked};
    \node[above=7pt] at (localityblock) {locality};

    \begin{scope}[yshift=-0.35cm]
        \draw[region] (1.55,-0.53) -- (1.55,-0.68) -- (4.05,-0.68) -- (4.05,-0.53);
        \node at (2.8,-0.94) {$A$};
        \draw[region] (4.9,-0.53) -- (4.9,-0.68) -- (7.1,-0.68) -- (7.1,-0.53);
        \node at (6.0,-0.94) {$B$};
        \draw[region] (8.05,-0.53) -- (8.05,-0.68) -- (10.55,-0.68) -- (10.55,-0.53);
        \node at (9.3,-0.94) {$C$};

        \draw[transition]
            (2.8,-1.20) .. controls (3.25,-1.85) and (5.35,-1.85) .. (5.8,-1.20)
            coordinate[pos=0.5] (stationarityblock);
        \pic at (stationarityblock) {blocked};
        \node[below=6pt] at (stationarityblock) {stationarity};
        \draw[transition]
            (6.2,-1.20) .. controls (6.65,-1.85) and (8.85,-1.85) .. (9.3,-1.20);
    \end{scope}
\end{tikzpicture}

%% file: figures/ballistic-mixing.tex
\begin{tikzpicture}[line cap=round, line join=round, font=\small,
    >={Stealth[length=1.8mm,width=1.4mm]}]
    \definecolor{ballisticblue}{RGB}{48,107,160}
    \definecolor{supportred}{RGB}{181,66,58}
    \def\lightRadius{1.53cm}
    \def\regionRadius{1.88cm}
    \coordinate (observable) at (0,0);
    \coordinate (corner) at (3.60,2.78);

    \draw[black!80, line width=0.8pt] ($-1*(corner)$) rectangle (corner);
    \node[below right=4pt] at (-3.60,2.78) {$\Lambda$};

    \coordinate (term) at (0.84,-1.08);
    \shade[inner color=supportred!85, outer color=white]
        (term) circle[radius=0.98cm];
    \draw[ballisticblue, fill=ballisticblue, fill opacity=0.05, line width=0.9pt]
        (observable) circle[radius=\regionRadius];

    \draw[black!60, line width=0.5pt] (term) -- (1.73,-1.48)
        node[right=1pt, text=black] {$\mathcal L_a^\Lambda\approx\mathcal L_a^{\mathbb Z^D}$};
    \fill (term) circle[radius=1.8pt];

    \draw[ballisticblue!85!black, line width=0.75pt, dash pattern=on 3pt off 2.5pt]
        (233:\lightRadius) arc[start angle=233, end angle=567, radius=\lightRadius];
    \node[ballisticblue] at (220:\lightRadius) {$\Lambda_1$};

    \draw[->, line width=0.65pt] (observable) -- (32:\lightRadius)
        node[midway, above left=0pt] {$t\,v_{\mathrm{LR}}$};
    \fill (observable) circle[radius=2pt] node[below left=1pt] {$O$};

    \draw[<->, line width=0.65pt] (90:\regionRadius) -- (observable |- corner)
        node[midway, right=3pt] {$d(\Lambda_1,\Lambda^c)$};
\end{tikzpicture}

%% file: figures/bku-phase-diagram.tex
\begin{tikzpicture}[line cap=round, line join=round, font=\small,
    >={Stealth[length=1.8mm,width=1.4mm]},
    phase/.style={font=\large},
    classical/.style={black, line width=0.8pt},
    quantum/.style={bkugreen, line width=1.1pt},
    callout/.style={->, line width=0.55pt, shorten >=1.5pt}]
    \definecolor{bkugreen}{RGB}{12,132,76}
    \coordinate (classical) at (0,0);
    \coordinate (quantum) at (0.42,0.02);

    \draw[classical] (-5.1,2.55) -- (classical) -- (5.1,2.55)
        coordinate[pos=0.58] (classical-boundary);
    \draw[classical] (classical) -- (0,-2.15);
    \fill (classical) circle[radius=1.8pt] node[below left=3pt] {$\mu_0$};

    \draw[quantum, preaction={draw=white, line width=2.4pt}]
        (quantum) .. controls (-1.35,0.80) and (-3.00,2.40) .. (-5.1,2.76)
        coordinate[pos=0.63] (quantum-boundary);
    \draw[quantum] (quantum) .. controls (1.95,0.67) and (3.75,1.05) .. (5.1,2.26);
    \draw[quantum] (quantum) .. controls (0.46,-0.83) and (0.15,-1.27) .. (0.27,-2.15);
    \fill[bkugreen] (quantum) circle[radius=2.2pt];

    \foreach \q/\x/\y in {1/0/1.38, 2/-2.65/-0.83, 3/2.65/-0.83} {
        \begin{scope}[shift={(\x,\y)}]
            \node[phase, anchor=base east] at (-0.30,-0.10) {$g^{\q}$};
            \draw[->, black!50, line width=0.85pt] (-0.30,0) -- (0.30,0);
            \node[phase, bkugreen, anchor=base west] at (0.30,-0.10) {$\omega_{\q}$};
        \end{scope}
    }

    \node[bkugreen] (quantum-label) at (-2.18,2.94) {quantum phase boundaries};
    \draw[callout, bkugreen] (quantum-label) -- (quantum-boundary);
    \node (classical-label) at (2.18,2.94) {classical phase boundaries};
    \draw[callout] (classical-label) -- (classical-boundary);
    \node[bkugreen, anchor=west] (point) at (1.55,-0.17) {coexistence point};
    \draw[callout, bkugreen, shorten >=3pt] (point.west) -- (quantum);

    \draw[->, thin] (-5.1,-2.15) -- (5.55,-2.15) node[right] {$\mu_1$};
    \draw[->, thin] (-5.1,-2.15) -- (-5.1,3.19) node[above] {$\mu_2$};
\end{tikzpicture}

%% file: figures/sparsified-order-parameter.tex
\begin{tikzpicture}[x=2.15mm, y=-2.15mm, font=\small,
    >={Stealth[length=1.4mm,width=1.15mm]}]
    \definecolor{sparseNavy}{HTML}{17324D}
    \definecolor{sparseTeal}{HTML}{187F78}
    \fill[sparseNavy!6, even odd rule]
        (0.5,0.5) rectangle (16.5,16.5) (2.5,2.5) rectangle (14.5,14.5);
    \draw[sparseNavy!55, line width=0.5pt] (0.5,0.5) rectangle (16.5,16.5);

    \foreach \x in {4,8,12}
        \foreach \y in {4,8,12}
            \fill[sparseTeal!36, rounded corners=1.25pt, shift={(\x,\y)}]
                (-0.5,-0.5) -- (1.5,-0.5) -- (1.5,1.5) -- (0.5,1.5)
                -- (0.5,0.5) -- (-0.5,0.5) -- cycle;
    \foreach \x in {1,...,16}
        \foreach \y in {1,...,16}
            \fill[sparseNavy, opacity=0.35] (\x,\y) circle[radius=0.6pt];
    \node[sparseNavy, fill=sparseNavy!6, inner sep=0.6pt] at (1.5,1.5) {$\Lambda$};

    \node[sparseTeal, anchor=west] (copy) at (20,8.5)
        {$\mathcal{T}_{\ell_1v+\ell_2\vec 1}(O)$};
    \draw[->, sparseTeal, line width=0.55pt] (copy.west) -- (13.7,8.5);

    \foreach \y in {4,8}
        \draw[sparseNavy!55, densely dotted] (3.5,\y) -- (-2,\y);
    \foreach \y in {14.5,16.5}
        \draw[sparseNavy!55, densely dotted] (2.5,\y) -- (-2,\y);
    \draw[<->, sparseTeal, line width=0.55pt]
        (-1.85,4) -- node[left] {$\ell_1$} (-1.85,8);
    \draw[<->, sparseNavy, line width=0.55pt]
        (-1.85,14.5) -- node[left] {$\ell_2$} (-1.85,16.5);
\end{tikzpicture}